\documentclass[aps,prx,twocolumn,superscriptaddress,nofootinbib]{revtex4-2}

\usepackage{amsfonts, amsmath, amssymb, mathrsfs, mathtools, amsthm, bbm, bm}
\usepackage{tikz}
\definecolor{csX}{rgb}{0.373,0.074,0.432}
\definecolor{csY}{rgb}{0.225,0.036,0.388}
\definecolor{csZ}{rgb}{0.077,0.042,0.206}

\usepackage{graphicx}
\usepackage{booktabs}
\usepackage{multirow}
\usepackage{braket}
\usepackage{adjustbox}
\usepackage{comment}
\usepackage{subcaption}
\DeclareCaptionJustification{revtexjustified}{\leftskip=0pt \rightskip=0pt \parfillskip=0pt plus 1fil\relax}
\usepackage[colorlinks=true,allcolors=blue]{hyperref}
\DeclareMathOperator{\kcal}{{\rm kcal} \, {\rm mol}^{-1}}
\DeclareMathOperator{\syn}{syn}

\usepackage[dvipsnames]{xcolor}
\usepackage{cleveref}
\usepackage{quantikz}
\usepackage[splitrule,bottom]{footmisc}

\begin{document}

\title{Fault-Tolerant Quantum Chemistry in Contextual Subspaces}

\begin{abstract}
Accurate ground-state energies of strongly correlated molecules are often out of reach for classical methods and remain costly for fault-tolerant quantum algorithms. Reducing these costs is therefore essential for practical applications. The contextual subspace (CS) method projects a Hamiltonian onto a smaller subspace, lowering the resources needed to solve it on both classical and quantum hardware. The method has so far been developed for near-term quantum hardware. Here we extend it to the fault-tolerant setting, where it reduces the cost of block encodings and complements existing resource-reduction techniques. Cytochrome P450 is a natural application testbed, having been broadly adopted for assessing the circuit costs of quantum algorithms on future fault-tolerant hardware, with a sequence of works optimizing its resource estimates through low-rank Hamiltonian factorization and symmetry shifting that provide published figures against which to compare. We show that the CS method is compatible with heatbath CI and CCSD, and use these solvers to benchmark the quality of CS energies for active spaces of up to 101 spatial orbitals; we find the energy within a target active space can be matched by compressing a larger parent space below the size of the target, reducing the number of qubits needed. We apply block-invariant symmetry shifting to the CS Hamiltonians to further reduce the $\ell_1$-norm, with an analysis of CS spectral ranges. Finally, we introduce contextual subspace double factorization (CS-DF), which exploits the block structure that stabilizers impose on the electron repulsion integrals. We estimate the resources required for qubitized phase estimation and show that, at matched energy, CS-DF requires fewer Toffoli gates and logical qubits than comparable double factorizations of the 58 spatial orbital model.
\end{abstract}

\author{Tim~Weaving}
\email{tim.weaving@qmatter.xyz}
\affiliation{QMatter, Delaware, USA and London, UK}
\affiliation{Department of Chemistry,
University College London, WC1H 0AJ, United Kingdom}
\author{Alexis~Ralli}
\affiliation{QMatter, Delaware, USA and London, UK}
\affiliation{Department of Chemistry,
University College London, WC1H 0AJ, United Kingdom}
\author{Peter~J.~Love}
\affiliation{QMatter, Delaware, USA and London, UK}
\affiliation{Department of Physics, University of Toronto, Ontario, M5S 1A7, Canada}
\author{Peter~V.~Coveney}
\affiliation{QMatter, Delaware, USA and London, UK}
\affiliation{Department of Chemistry,
University College London, WC1H 0AJ, United Kingdom}

\author{Gian-Luca~R.~Anselmetti}
\email{gian-luca\_romano.anselmetti@boehringer-ingelheim.com}
\affiliation{Quantum Lab, Boehringer Ingelheim, 55218 Ingelheim am Rhein, Germany}
\author{Matthias~Degroote}
\affiliation{Quantum Lab, Boehringer Ingelheim, 55218 Ingelheim am Rhein, Germany}
\author{Nikolaj~Moll}
\affiliation{Quantum Lab, Boehringer Ingelheim, 55218 Ingelheim am Rhein, Germany}
\author{Raffaele~Santagati}
\affiliation{Quantum Lab, Boehringer Ingelheim, 55218 Ingelheim am Rhein, Germany}
\author{Michael~Streif}
\affiliation{Quantum Lab, Boehringer Ingelheim, 55218 Ingelheim am Rhein, Germany}

\date{\today}

\maketitle

\section{Introduction}\label{sec:intro}

Fault-tolerant quantum computing is expected to extend the reach of computational chemistry, with Quantum Phase Estimation (QPE) among the central algorithms behind that goal~\cite{kitaev1995quantum, aspuru2005simulated}. Given an initial state with sufficient overlap with the target eigenstate, QPE estimates electronic energies to precision $\varepsilon>0$ at a cost scaling as $\mathcal{O}(1/\varepsilon)$. Combined with qubitization \cite{low2019hamiltonian}, QPE yields some of the lowest resource estimates reported for chemistry applications. Even so, those estimates remain prohibitively large, with industrially relevant molecules requiring a number of logical qubits and non-Clifford gates at a scale beyond what we expect early fault-tolerant machines to offer. Shortening the path to useful quantum computation therefore requires lowering hardware costs at the algorithmic level. This work focuses on resource reduction through the Contextual Subspace (CS) method, which restricts the Hamiltonian to a smaller Hilbert space before it is passed to QPE.

The role of strong measurement contextuality~\cite{mermin1990simple, peres1990incompatible} in quantum algorithms has been studied through several works~\cite{spekkens2008negativity, raussendorf2020phase, kirby2019contextuality}. A qubit Hamiltonian whose Pauli terms form a noncontextual set admits a classical hidden-variable description, and its approximate ground state may be found by minimizing a classical objective function~\cite{kirby2019contextuality, kirby2020classical, ralli2025noncontextual}. The CS method~\cite{kirby2021contextual, weaving2023stabilizer, ralli2023unitary} builds on this observation. A noncontextual subset of Hamiltonian terms is solved classically; its symmetry generators act as pseudo-symmetries of the full problem. Assuming a noncontextual solution fixes their eigenvalues, and projecting onto the resulting stabilizer subspace removes one qubit per enforced stabilizer from the full space. The number of remaining qubits interpolates variationally between zero for a fully noncontextual approximation and the full space problem, so the size of the quantum calculation becomes a parameter that may be traded against solution accuracy.

The CS method has thus far been developed for near-term hardware~\cite{weaving2023benchmarking, weaving2025contextual, weaving2025simulating, bickley2025extending}, where a reduced qubit count is the principal benefit. It was also observed the projection lowers the Hamiltonian $\ell_1$-norm and number of terms~\cite{weaving2025contextual}. These quantities strongly influence the cost of fault-tolerant algorithms. For phase estimation by qubitization~\cite{low2019hamiltonian, babbush2018encoding, berry2019qubitization}, the non-Clifford cost is the number of walk-operator queries. This grows with the ratio of the block-encoding normalization $\lambda$ to target precision, multiplied by the cost of each query. For molecular Hamiltonians this is dominated by loading the integral data. 

The resource reduction techniques studied for fault-tolerant algorithms address both factors. Low-rank factorizations of the Coulomb tensor, namely double factorization (DF)~\cite{von2021quantum}, tensor hypercontraction (THC)~\cite{lee2021even} and their regularized and compressed variants~\cite{oumarou2024accelerating}, trade normalization against data-loading cost. Orbital optimization~\cite{koridon2021orbital} and symmetry shifts that act as a constant on the target particle-number sector~\cite{loaiza2023reducing, loaiza2023, rocca2024reducing,patel2025} remove weight that lies outside the target sector. Spectral amplification of sum-of-squares representations~\cite{low2025fast} reduces the cost further when a classical lower bound on the ground-state energy is available, because the cost then scales with the square root of the normalization.

These techniques change how a given Hamiltonian is represented, while the system register and many-body spectrum remain those of the chosen active space. No linear combination of unitaries can have a normalization below half the spectral range of the operator it encodes~\cite{loaiza2023reducing}. Symmetry-aware refinements aim to target the physical sector that an appropriate shift should leave invariant~\cite{cortes2024assessing}, but nothing guarantees the spectral bound on operator normalization can be reached. However, the choice of which Hamiltonian to encode is itself an approximation; an active space already discards parts of the spectrum of the full molecular Hamiltonian and is assessed by the accuracy of the energies it yields against the cost of obtaining them.

The CS method offers an alternative reduction of this kind, retaining the correlation of a large orbital space within a smaller Hilbert space. Like the choice of active space, it is systematically improvable and should be assessed in the same way, namely whether a subspace of a larger parent reaches a given energy with a smaller register and a lower normalization than an active space of that energy. Whether the reductions observed at near-term scale meet this test has not yet been examined. Here, we develop the CS method for the fault-tolerant setting and assess it on an application testbed.

The Compound~I (Cpd~I) intermediate of cytochrome P450 has been broadly adopted for assessing the circuit costs of quantum algorithms on future fault-tolerant hardware. Goings \textit{et al.} introduced a ladder of active spaces culminating in a (63e,~58o) model, labeled \mbox{A -- X}, paired DMRG and CCSD(T) spin gaps with qubitization-based resource estimates, and argued that models large enough to balance static and dynamic correlation are where a quantum advantage is most plausible~\cite{goings2022reliably}. 

A sequence of works has since optimized resource estimates for these Hamiltonians through low-rank factorization and symmetry shifting, combined sequentially or through joint optimization and combined with active-volume compilation~\cite{rocca2024reducing, deka2025simultaneously, caesura2025faster, low2025fast}. Moreover, a chemically converged treatment calls for orbital spaces larger than the 58-orbital model, and with them larger registers and wider spectra, which is the regime the CS method is intended to address.

We show that the CS method is compatible with established classical solvers. In heatbath configuration interaction~\cite{holmes2016heat, sharma2017semistochastic} the CS constraint becomes a parity-check filter on generated determinants (CS-HCI), with semistochastic perturbation theory recovering correlation outside the subspace; in Section~\ref{sec:spin-gaps} of the SI we reproduce extrapolated DMRG gaps from the literature \cite{goings2022reliably} with CS-HCI. In coupled cluster it becomes a restriction of the cluster operator to excitations that commute with the pseudo-symmetries (CS-CCSD), which agrees with CS-HCI to within $7.3\kcal$ at a small fraction of the compute cost. We then apply block-invariant symmetry shifting (BLISS) to the CS Hamiltonians to further reduce the $\ell_1$-norm. The map from shift parameters to the coefficients of the projected operator is affine, so the optimal shift within a subspace is a single linear program~\cite{patel2025} whose parameter count is itself reduced by the stabilizers (CS-BLISS). Finally, we introduce contextual subspace double factorization (CS-DF), which exploits the block structure that stabilizers impose on the electron repulsion integrals. The resulting factors shorten the Givens rotation chains of the double-factorization walk~\cite{von2021quantum, lee2021even}, reduce the data that each step must load, and leave a freedom to mix factors that lowers the normalization.

Section~\ref{sec:cs-methods} introduces the Cpd~I active spaces and the CS formalism. Its CS-HCI, CS-CCSD and CS-BLISS realizations are described in Sections~\ref{sec:cs-hci}--\ref{sec:cs-bliss}, Section~\ref{sec:spectral-ranges} analyses the sector-resolved spectral ranges of the projected Hamiltonians, and Section~\ref{sec:H_sim} develops the CS-DF block encoding. Section~\ref{sec:benchmark} presents CS energies, normalizations at matched energy and qubitized phase estimation resource estimates for the Cpd~I active spaces. Section~\ref{sec:discussion} discusses these results, and Section~\ref{sec:comp-details} gives the computational details.

\section{Contextual Subspace Methods for Qubitized Phase Estimation}\label{sec:cs-methods}

Applying the CS method at the scale of the Cpd~I active spaces raises problems that do not arise for the smaller systems in the near-term setting. The first is how to solve CS Hamiltonians far larger than those of previous work, so that convergence of the CS energy toward that of its parent active space can be established. Directly diagonalizing the projected operator in Pauli form quickly becomes infeasible, and solvers are needed that impose the stabilizer constraints natively within established electronic-structure methods. The second concerns the spectrum. The reduced register carries every particle-number sector compatible with the stabilizers and a block encoding sees all of them. However, a symmetry shift protects only the target sector, and the extremes of the spectrum need not lie in the sector that carries the chemistry. Judging whether a subspace reduces the problem therefore requires the spectral range of the whole projected operator, resolved by symmetry sector. The third is the block encoding itself: the projected operator on the reduced register is a generic linear combination of unitaries, so a factorized encoding should be built in a way that retains the structure that stabilizers impose. We address these problems across the standard active-space ladder \mbox{A -- X}. We also treat larger spaces  \mbox{Y \& Z}, consisting of 76 and 101 spatial orbitals that we construct to test whether a larger parent can be compressed below the size of a smaller one at the same energy. These new spaces are detailed in Table~\ref{tab:active-spaces} and Section~\ref{sec:active_spaces} of the Supporting Information (SI). 

\begin{table*}[tb]
\centering
\setlength{\tabcolsep}{6pt}
\begin{tabular}{l rr *{6}{r}}
\toprule
 & & & \multicolumn{2}{c}{$S = 1/2$} & \multicolumn{2}{c}{$S = 3/2$} & \multicolumn{2}{c}{$S = 5/2$} \\
\cmidrule(lr){4-5} \cmidrule(lr){6-7} \cmidrule(lr){8-9}
Label & $N_{\rm spatial}$ & $n_{\rm elec}$ & HCI (PT2 $\rightarrow 0$) & CCSD & HCI (PT2 $\rightarrow 0$) & CCSD & HCI (PT2 $\rightarrow 0$) & CCSD \\
\midrule
A & $5$ & $5$ & $-28.219 \pm 0.000$ & $-28.220$ & $-28.218 \pm 0.000$ & $-28.218$ & $-0.000 \pm 0.000$ & $0.000$ \\
B & $8$ & $11$ & $-28.477 \pm 0.000$ & $-28.476$ & $-28.472 \pm 0.000$ & $-28.470$ & $-0.001 \pm 0.000$ & $-0.001$ \\
C & $15$ & $17$ & $-40.436 \pm 0.000$ & $-40.143$ & $-40.404 \pm 0.000$ & $-40.118$ & $-11.766 \pm 0.000$ & $-11.509$ \\
D & $23$ & $25$ & $-58.405 \pm 0.008$ & $-56.875$ & $-58.361 \pm 0.004$ & $-56.838$ & $-29.141 \pm 0.002$ & $-27.742$ \\
E & $31$ & $33$ & $-80.572 \pm 0.058$ & $-76.488$ & $-80.551 \pm 0.066$ & $-76.451$ & $-45.485 \pm 0.007$ & $-43.102$ \\
F & $41$ & $45$ & $-184.336 \pm 0.532$ & $-174.318$ & $-184.357 \pm 0.441$ & $-174.296$ & $-142.032 \pm 0.304$ & $-135.568$ \\
G & $43$ & $47$ & $-194.278 \pm 0.629$ & $-184.297$ & $-194.303 \pm 0.766$ & $-184.274$ & $-151.912 \pm 0.131$ & $-145.554$ \\
X & $58$ & $63$ & $-327.493 \pm 0.551$ & $-314.617$ & $-327.235 \pm 0.309$ & $-314.600$ & $-281.880 \pm 0.111$ & $-273.383$ \\
Y$^*$ & $76$ & $77$ & -- & $-512.106$ & -- & $-511.921$ & -- & $-470.126$ \\
Z$^*$ & $101$ & $123$ & -- & $-568.117$ & -- & $-567.943$ & -- & $-526.690$ \\
\bottomrule
\end{tabular}
\caption{Correlation energies for the P450 Cpd~I active spaces used in this work, taken with respect to the sextet single reference energy so that energy differences between spin states remain consistent, given in $\kcal$. The HCI energies reported here are extrapolated across contextual subspaces towards vanishing perturbation correction, indicated by (PT2 $\rightarrow 0$). Labels \mbox{A -- X} are the active spaces from the literature~\cite{goings2022reliably}, where X-space energy is typically taken as the target against which low-rank approximations are benchmarked. $^\ast$We introduce larger Y \& Z spaces to scale the contextual subspace method and show X-space energy can be achieved with fewer qubits when compressing from a larger space; the additional orbitals may be found in Table~\ref{tab:active_spaces} of the SI.}
\label{tab:active-spaces}
\end{table*}

\subsection{The Contextual Subspace Method}\label{sec:contextual-subspace}

In the CS method, a Hamiltonian is partitioned in two parts
\begin{equation}
    H = H_{\rm noncon} + H_{\rm context}
\end{equation}
where $H_{\rm noncon}$ is such that joint assignments to its symmetry generators never result in measurement contradictions. This manifests as a particular structure in its compatibility graph, namely a decomposition over disjoint cliques after removing the symmetrical elements of the noncontextual set~\cite{kirby2019contextuality, ralli2025noncontextual}. 

A CS is the joint eigenspace of an independent, mutually commuting set of stabilizers -- up to a rotation that effectively disentangles the noncontextual ground state~$\ket{\bm{\nu}}$ -- taken as symmetries of $H_{\rm noncon}$ and referred to as ``pseudo-symmetries'' of the full Hamiltonian~\cite{weaving2023stabilizer, ralli2023unitary}. The $\pm 1$ eigenvalues assigned to the chosen pseudo-symmetries $S_q$, which in turn define the stabilizers, are determined by $\ket{\bm{\nu}}$, which is solved via a classical objective function~\cite{kirby2020classical, ralli2025noncontextual}.

The electronic Hamiltonian conserves particle number, so we must choose pseudo-symmetries that commute with the number operator $\sum_p n_p$, where $n_p = a_p^\dagger a_p$. We may therefore assume without loss of generality that
\begin{equation}\label{eq:z_pseudo_sym}
    S_q = \prod_{p\in\mathcal{I}_q} (\mathbbm{1}-2n_p)
\end{equation}
where $\mathcal{I}_q \subset \mathbbm{Z}_N$ indexes non-identity positions of $S_q$, meaning they are strings of Pauli $Z$ operators under the Jordan-Wigner (JW) transformation. Given a set of independent commuting pseudo-symmetries \mbox{$\mathcal{S}=\{S_1, \dots, S_{\lvert \mathcal{S} \rvert}\}$}, the CS is obtained as a projection
\begin{equation}\label{eq:cs_proj}
    \Pi_{\mathcal{S}, \bm{\nu}} = \frac{1}{2^{\lvert \mathcal{S} \rvert}} \prod_{q=1}^{\lvert \mathcal{S} \rvert} \big(I + \nu_q S_q \big),
\end{equation}
yielding the effective CS Hamiltonian 
\begin{equation}\label{eq:h_cs}
    H_{\rm CS} = \Pi_{\mathcal{S}, \bm{\nu}} H \Pi_{\mathcal{S}, \bm{\nu}}.
\end{equation}

In the Pauli picture, this projection is realised through the observation that there exists a rotation $R$ such that $R (\nu_q S_q) R^\dagger = Z^{(i_q)} \;\forall q$ where $i_q$ are distinct tensor positions, or in other words we may rotate the stabilizers onto single-Pauli Z operators acting on unique qubits that may subsequently be traced out of the system. This yields an effective Hamiltonian on $N - {\lvert \mathcal{S} \rvert}$ qubits, thus facilitating a qubit reduction that has been leveraged in several NISQ demonstrations where the reduced quantum resources lead to improved results~\cite{weaving2023benchmarking, weaving2025simulating, weaving2025contextual}.

In practical terms, since the gauge consists of pure $Z$ stabilizers this means the occupations of a computational-basis determinant are decided by parity checks against those supports, and enforcing ${\lvert \mathcal{S} \rvert}$ independent stabilizers removes ${\lvert \mathcal{S} \rvert}$ qubits. The same constraints are imposed below in three alternative ways that render the CS method amenable to electronic structure beyond the Pauli picture. In Section~\ref{sec:cs-hci} we describe a syndrome filter that facilitates the use of heatbath configuration interaction within a CS (CS-HCI), in Section~\ref{sec:cs-ccsd} we show that the projected cluster operator can yield a CS-CC theory, and in Section~\ref{sec:cs-bliss} a block-invariant symmetry shift can be applied to the molecular integrals by observing that the CS projection is an affine map, and thus can be combined with the affine formulation of BLISS to produce an efficient linear program for CS-BLISS.

\subsection{CS-HCI}\label{sec:cs-hci}

Selected Configuration Interaction (SCI) correlates a chosen set of electronic configurations $\mathcal{D}$ to produce a variationally bounded energy that is the lowest possible within a specified determinantal support. In other words, it produces eigenstates of the projected Hamiltonian 
\begin{equation}
    \Pi_\mathcal{D} H \Pi_\mathcal{D}, \;{\rm where}\; \Pi_\mathcal{D} = \sum_{\Phi_k \in \mathcal{D}} \ket{\Phi_k} \bra{\Phi_k} 
\end{equation}
and as $\mathcal{D}$ expands this approximation can increasingly resemble the full CI wavefunction. An SCI method is therefore specified through the way in which $\mathcal{D}$ is constructed. It should be noted there are two notions of subspace in this section: the subspace of electronic configurations/determinants that are correlated within a CI routine, and stabilizer subspaces from the CS method as introduced in Section~\ref{sec:contextual-subspace}; we will see below that these subspaces are compatible and can be combined.

An effective SCI approach is to expand the configuration subspace iteratively, starting from an initial set of seed determinants $\mathcal{D}_0$, and absorbing determinants that couple to the current space via some physically-motivated criterion to yield $\mathcal{D}_m \rightarrow \mathcal{D}_{m+1}$. Examples include perturbation coefficients, in the case of CI with a Perturbative Selection made Iteratively (CIPSI)~\cite{evangelisti1983convergence}, and weighted transition energies in the case of heatbath CI (HCI)~\cite{holmes2016heat, sharma2017semistochastic, li2018fast}. The latter is the core focus of this section. In more detail, given the current subspace $\mathcal{D}_m$ and corresponding CI wavefunction solved over the selected determinant support, $\ket{\Psi_{m}} = \sum_{\Phi_\ell \in \mathcal{D}_m} c_\ell \ket{\Phi_\ell}$, the heatbath expansion is
\begin{equation}\label{eq:heatbath_expansion_step}
    \mathcal{D}_{m+1} = \mathcal{D}_m \cup \{\Phi_k \notin \mathcal{D}_m : \max_{\Phi_\ell \in \mathcal{D}_m} \lvert H_{k\ell} c_\ell \rvert > \varepsilon_1 \}.
\end{equation}
Here, $H_{k\ell} = \braket{\Phi_k | H | \Phi_\ell}$ is the transition energy between two electronic configurations, evaluated via the Slater-Condon rules~\cite{slater1929theory, condon1930theory}.

The CS method was stated in Equation~\eqref{eq:h_cs} at the operator level, which is the typical statement of the method. However, when solving for an eigenstate within a particular contextual subspace, $H_{\rm CS} \ket{\Psi} = E_{\rm CS} \ket{\Psi}$, one can take the alternative view of applying the CS projection at the state level, $H \Pi_{\mathcal{S}, \bm{\nu}} \ket{\Psi} = E_{\rm CS} \Pi_{\mathcal{S}, \bm{\nu}} \ket{\Psi}$. Expanding the wavefunction over a determinant basis $\ket{\Psi} = \sum_\ell \alpha_\ell \ket{\Phi_\ell}$, as is the case in SCI, the CS projection can be expressed as a criterion at the determinant level, prescribing which elements $\Pi_{\mathcal{S}, \bm{\nu}}\ket{\Phi_\ell}$ enter the subspace and thus provides an auxiliary filter alongside the standard heatbath expansion step of Equation~\eqref{eq:heatbath_expansion_step}.

The contextual subspace enters as a filter on every determinant that the variational expansion would otherwise accept. Let $\bm{x}\in\{0,1\}^{N}$ be the occupation bitstring of a determinant on $N$ spin-orbitals, and let $\bm{Z}$ be the ${\lvert \mathcal{S} \rvert}\times N$ binary matrix whose rows $q$ are the $Z$-supports of the stabilizers, i.e. $\mathcal{I}_q$ from Equation~\eqref{eq:z_pseudo_sym}. The syndrome is
\begin{equation}
  \syn(\bm{x}) = \bm{Z}\bm{x} \bmod 2.
  \label{eq:syndrome}
\end{equation}
Two determinants lie in the same pseudo-symmetry sector when they share a syndrome. The target syndrome $s^\star$ is $\syn(\bm{\nu})$ of the noncontextual reference. A candidate $\bm{x}$ is retained only when
\begin{equation}
  \syn(\bm{x}) = s^\star.
  \label{eq:filter}
\end{equation}
A single or double excitation flips a bounded set of occupation bits, so the syndrome of a child is the syndrome of its parent with the corresponding columns of $\bm{Z}$ added modulo $2$. The test costs $\mathcal{O}({\lvert \mathcal{S} \rvert})$ bit operations per candidate and does not at any point explicitly build the projected operator form of Equation~\eqref{eq:h_cs}.

\begin{figure}[b]
    \centering
    \includegraphics[width=\linewidth]{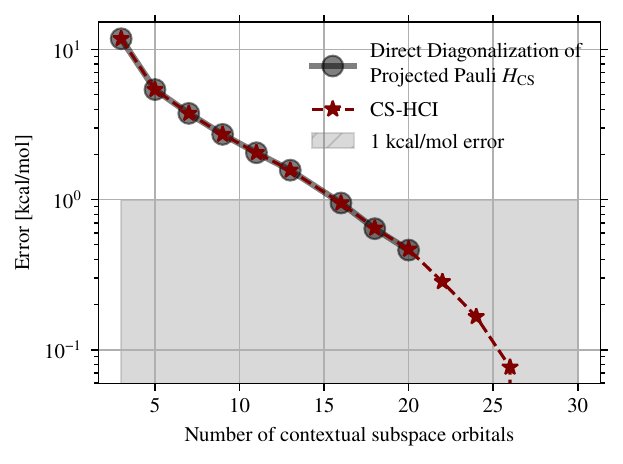}
    \caption{Error with respect to the CAS energy of the C active space at $S=\frac{1}{2}$, obtained from CS-HCI and directly diagonalising the projected Pauli operator form of the CS Hamiltonian in Equation~\eqref{eq:h_cs}. We see they agree, although the cost of solving $H_{\rm CS}$ directly quickly becomes prohibitive, whereas CS-HCI allows us to probe large CS spaces.}
    \label{fig:cs-hci-vs-dd}
\end{figure}

The reference determinant passed to the solver already satisfies \eqref{eq:filter} and lies in a chosen particle-number sector $(n_\alpha,n_\beta)$. Number-conserving excitations stay in that particle sector, so the variational space is the contextual subspace inside it. Matrix elements are the Slater--Condon rules of the physical Hamiltonian. Determinants outside the target syndrome are never generated, and the eigenvalue problem is that of the projected block. The variational energy upper-bounds that block. A truncated CI expansion of this form is not size-extensive, unlike the coupled-cluster restriction of the same sector, as described in the next section.

In Figure~\ref{fig:cs-hci-vs-dd} we demonstrate for the small C active space (15 spatial orbitals) that the CS-HCI implementation detailed above coincides with directly diagonalising the projected Pauli operator form of the CS Hamiltonian stated in Equation~\eqref{eq:h_cs}. However, CS-HCI has a number of benefits, for example it inherently enforces particle number and spin symmetry, while being far more efficient; this facilitates solutions of contextual subspaces at scale.

The CS-HCI energy decreases monotonically with increasing number of CS orbitals, and each subspace carries some amount of error with respect to the CAS energy in each parent active space \mbox{A -- Z}. The correlations missing from a given CS can be recovered in the typical way via perturbative treatment of the CS wavefunction. If $\ket{\Psi_{\rm CS}}$ is the CS solution over a determinant support $\mathcal{D}_{\rm CS}$, obtained via HCI with the stabilizer constraining determinant filter described earlier in this section, and $E_{\rm CS}$ its corresponding energy, the second-order correction is
\begin{equation}\label{eq:cs-pt2-correction}
    E_{\rm PT2} = -\sum_{\Phi \notin \mathcal{D}_{\rm CS}} \frac{\lvert\left\langle \Phi \lvert  H \rvert \Psi_{\rm CS} \right\rangle\rvert^2}{\left\langle \Phi \lvert  H \rvert \Phi \right\rangle - E_{\rm CS}}.
\end{equation}
The corrected energy is then $E_{\rm CS-PT2} = E_{\rm CS} + E_{\rm PT2}$; this is the standard Epstein-Nesbet correction~\cite{epstein1926stark, nesbet1955configuration} into the complement space $\mathbbm{1}-\Pi_{\mathcal{S},\bm{\nu}}$ but is also amenable to the semistochastic approach. In the latter, there are two relevant screening thresholds: $\varepsilon_1>0$ is the determinant inclusion parameter in Equation~\eqref{eq:heatbath_expansion_step}, whereas the new $\varepsilon_2>0$ parameter corresponds with a subset of terms in Equation~\eqref{eq:cs-pt2-correction} that are always evaluated deterministically, while the tail of the perturbation coefficient distribution is sampled stochastically and approximated via an unbiased estimator~\cite{sharma2017semistochastic}.

\begin{figure}[b]
    \centering
    \includegraphics[width=0.9\linewidth]{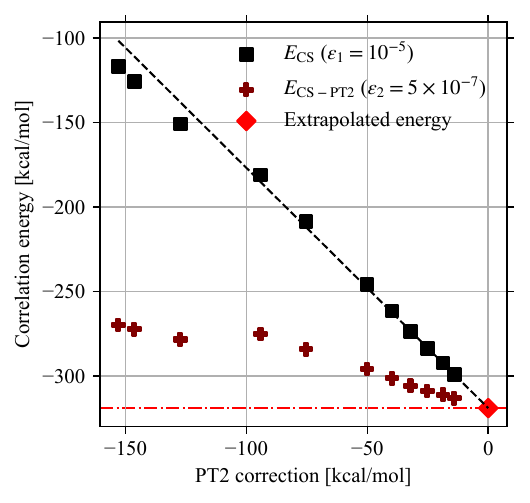}
    \caption{X-space $S=\frac{3}{2}$ correlation energies versus corresponding second-order perturbation corrections (PT2). Each black square is the variational energy obtained from CS-HCI of varying CS size, and the maroon plus symbols have their PT2 correction included. The relationship is approximately linear for small PT2 values.}
    \label{fig:cs-hci-pt2-extrapolation}
\end{figure}

\begin{figure}[b]
    \centering
    \includegraphics[width=0.95\linewidth]{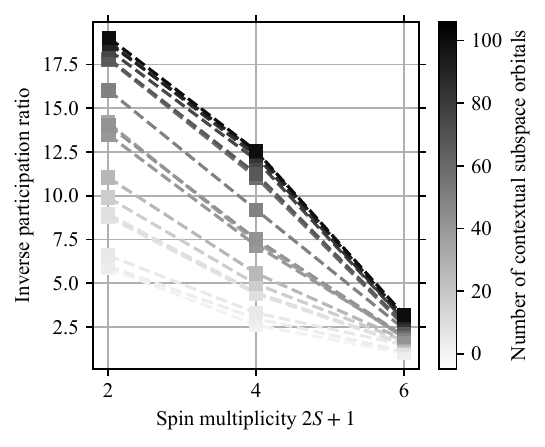}
    \caption{Inverse Participation Ratio (IPR) against spin multiplicity of CS-HCI wavefunctions of the X-space parent system. The multiplicity was computed as $\sqrt{1 + 4\braket{S^2}}$ from the explicit $\braket{S^2}$ value calculated from the HCI wavefunction. This provides a rudimentary metric for static correlation, noting the decay in IPR with increasing spin multiplicity.}
    \label{fig:ipr-vs-mult}
\end{figure}

Evaluating these CS-PT2 corrections for a sequence of contextual subspaces of increasing size allows us to extrapolate the variational energy to the point at which its perturbative correction is zero. Since $E_0 - E_{\rm CS} = E_{\rm PT2} + \mathcal{O}(E_{\rm PT2}^2)$, once the correction $E_{\rm PT2}$ is small then the faster decay of higher-order contributions means the relationship between $E_{\rm CS}$ and $E_{\rm PT2}$ is approximately linear. We illustrate this in Figure~\ref{fig:cs-hci-pt2-extrapolation} for the $S=\frac{3}{2}$ solution of the X-space with $\varepsilon_1 = 10^{-5}$ and $\varepsilon_2=5\times10^{-7}$.

Finally, we compare the level of static correlation present within the CS-HCI wavefunctions between spins $S=\frac{1}{2}, \frac{3}{2}, \frac{5}{2}$. While the doublet and quartet are nearly degenerate in energy, their correlations differ quite substantially, with the former exhibiting diradical character~\cite{goings2022reliably}. Taking the parent X-space we observe this same character within CS-HCI wavefunctions from 3-qubit subspaces onward. In Figure~\ref{fig:ipr-vs-mult} we present the inverse participation ratio (IPR) against spin multiplicity, evaluated explicitly from the wavefunction as $2S+1 = \sqrt{1 + 4\braket{S^2}}$. IPR is a rudimentary measure of strong correlation and for a CI expansion $\ket{\Psi_{\rm CS}} = \sum_k c_k \ket{\Phi_k}$ is defined as $\frac{1}{\sum_k \lvert c_k \rvert^4}$; the power four suppresses dynamic/weak contributions, while effectively counting the number of determinants that ``participate'' substantially within the wavefunction. For example, an overwhelmingly single-reference state will have ${\rm IPR} \approx 1$, while a subset of $K$ determinants each with weight $\sqrt{1/K}$ has ${\rm IPR} = K$. In Figure~\ref{fig:ipr-vs-mult} the IPR within each CS decays as we increase spin multiplicity from the doublet (max~${\rm IPR}=19.0$), through the quartet (max~${\rm IPR}=12.6$) and finally the sextet (max~${\rm IPR}=3.2$). Note the molecular orbitals were optimized with respect to the high-spin $S=\frac{5}{2}$ state for the purposes of orbital localization \cite{Goings2022zenodo}, which will impact the distribution of determinants in each spin sector.

\subsection{CS-CCSD}\label{sec:cs-ccsd}

In this section we show that it is possible to constrain coupled cluster (CC) theory to within a contextual subspace; this admits two ans\"atze, which differ by where the CS projector of Equation~\eqref{eq:cs_proj} enters the CC equations. In the standard formulation of CC, the molecular wavefunction is expressed as the ansatz $\ket{\Psi_{\rm CC}} = e^{T}\ket{\Phi}$ where $\ket{\Phi}$ is a reference determinant and $T$ is the cluster operator. The cluster operator is partitioned over excitation components $T = T_1 + T_2 + \dots$ where 
$T_k = \sum_{\ell} t_\ell^{(k)} \tau_\ell^{(k)}$ for $k$-fold excitations $\tau_\ell^{(k)}$, whose coefficients are referred to as cluster amplitudes.

For this to be computationally tractable, the excitation order is truncated, a common choice being $k=2$ where we include single and double excitations (CCSD). 
Note that higher-order excitations appear in the CCSD ansatz due to the cluster operator being exponentiated, and the amplitudes are solved in practice by forming the similarity transformed Hamiltonian $e^{-T} H e^T$ which consists of nested commutators in $H$ and $T$. Although higher order excitations enter, they are coupled and thus do not have the determinental flexibility found in SCI methods, as described in Section~\ref{sec:cs-hci}.

We may now consider where the CS projection can enter into CC. The truest integration of CS and CC would require application of the projection to the wavefunction $\Pi_{\mathcal{S}, \bm{\nu}} e^T \ket{\Phi}$, exactly as we did to derive the SCI filter in the previous section. However, that filter is implemented on the determinental level, whereas CC never realises the determinants explicitly due to the similarity transformation being applied to the Hamiltonian, rather than $e^T \ket{\Phi}$ being directly materialised. This makes it difficult to know which amplitudes in the expansion of $e^{T}$ survive a particular CS, since whenever a product of excitations leaves the subspace, if a later excitation returns it then those determinants and any connected amplitudes can contribute under the projection.

The alternative is to apply a projection to the cluster operator itself before the exponential is formed, so the CS-CC ansatz becomes $\ket{\Psi_{\rm CS-CC}} = e^{\Pi_{\mathcal{S}, \bm{\nu}} T \Pi_{\mathcal{S}, \bm{\nu}}} \ket{\Phi}$. This is the more restrictive of the two ans\"atze, since it prohibits any excitation that would carry a determinant out of the subspace in the first place, regardless of whether another excitation could return it. However, from an implementation point of view it is more convenient. 

Since each pseudo-symmetry is a product of $\mathbbm{1} - 2n_p$ factors as per Equation~\eqref{eq:z_pseudo_sym}, every excitation either commutes or anticommutes with $S_q$ as a whole, according to the parity of the number of its orbital indices lying in $\mathcal{I}_q$. Let $\mathcal{L}^{(k)}$ be the set of indices $\ell$ such that $[\tau_{\ell}^{(k)},S_q]=0 \;\forall S_q\in\mathcal{S}$; in other words, the excitation preserves the syndrome of Equation~\eqref{eq:syndrome}. For a maximum excitation order $K$, write
\begin{equation}\label{eq:cs-cluster}
    T_{\rm CS} = \sum_{k=1}^K \sum_{\ell \in \mathcal{L}^{(k)}} t_{\ell}^{(k)} \tau_{\ell}^{(k)};
\end{equation}
this is not strictly the projected cluster operator, since it does not enforce the eigenvalue assignment $\bm{\nu}$ in Equation~\eqref{eq:cs_proj}. Restriction to the desired pseudo-symmetry sector (and hence stabilizer subspace) enters at the level of the reference state, informed by the noncontextual solution $\ket{\bm{\nu}}$.

\begin{figure}[b]
    \centering
    \includegraphics[width=\linewidth]{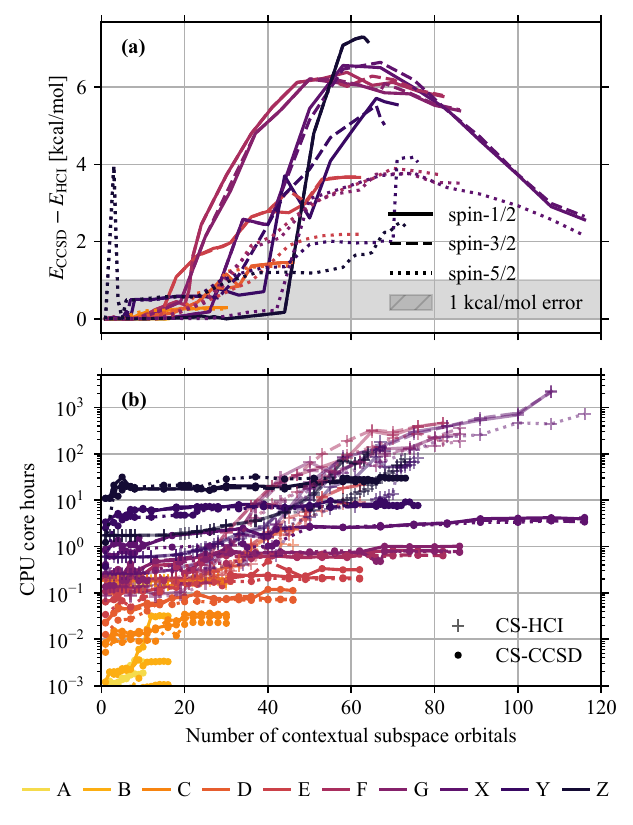}
    \caption{P450 Cpd~I active spaces \mbox{A -- Z} at spins \mbox{$S=\frac{1}{2},\frac{3}{2},\frac{5}{2}$}, \textbf{(a)} contextual subspace energy differences between CCSD and the HCI variational value at the lowest screening threshold \mbox{$\varepsilon_1=10^{-5}$} and \textbf{(b)} runtime as core hours, computed as walltime $\times 64$ since each point was calculated in Dice on a single \texttt{AMD EPYC 7763} CPU without hyperthreading.}
    \label{fig:cs-hci-vs-ccsd}
\end{figure}

By construction $e^{T_{\rm CS}}$ commutes with every pseudo-symmetry and therefore maps each joint eigenspace of $\mathcal{S}$ to itself. Seeding with a reference in the target sector, $S_q\ket{\Phi}=\nu_q\ket{\Phi}$, gives $S_q e^{T_{\rm CS}}\ket{\Phi}=\nu_q e^{T_{\rm CS}}\ket{\Phi}$ for all $q$, so the CC wavefunction remains within the contextual subspace throughout the amplitude iterations. Furthermore, excitations excluded from $T_{\rm CS}$ map the $\bm{\nu}$-sector into a different joint eigenspace, so $\Pi_{\mathcal{S},\bm{\nu}} T \Pi_{\mathcal{S},\bm{\nu}} = T_{\rm CS}\Pi_{\mathcal{S},\bm{\nu}}$ and, although $T_{\rm CS}$ is not itself the projected cluster operator, $e^{T_{\rm CS}}\ket{\Phi}=\ket{\Psi_{\rm CS-CC}}$. Similarly, the excited determinants onto which the CC equations are projected lie in the same sector, so the amplitude equations are unchanged on replacing $H$ with $H_{\rm CS}$; CS-CCSD is therefore CCSD of the contextual subspace Hamiltonian, evaluated with the physical integrals and without ever forming Equation~\eqref{eq:h_cs}.

In Figure~\ref{fig:cs-hci-vs-ccsd}(a) we examine the CCSD energy difference with respect to HCI at screening threshold $\varepsilon_1=10^{-5}$ for varying contextual subspaces along each active space \mbox{A -- Z} and spins \mbox{$S=\frac{1}{2},\frac{3}{2},\frac{5}{2}$}. Note the Y \& Z differences are only available where the HCI calculation was run, up to $76$ qubits; we did not compute the full CS series here owing to prohibitive runtimes. We find the CCSD energy deviates by at worst $7.3\kcal$ from the variational HCI energy, maximised for the doublet in the Z-space, while having substantially lower runtimes for large subspaces, as seen in Figure~\ref{fig:cs-hci-vs-ccsd}(b). Note the HCI energies given in Table~\ref{tab:active-spaces} are extrapolated against semistochastic perturbation corrections, hence why the difference with CCSD seems larger there.  Moreover, the deviation from HCI peaks around $60$ -- $70$ CS orbitals, but then starts to drop as we relax stabilizer constraints and approach the full active space. We attribute this to the HCI variational error increasing with system size, while this result would suggest that CCSD error is more consistent along the curve. At the full X active space with 116 spin-orbitals, HCI expends $722.5$ CPU core hours versus $4.2$ for CCSD on the $S=\frac{5}{2}$ solution, while the HCI energy is only $2.2\kcal$ below CCSD at that point.

\subsection{CS-BLISS}\label{sec:cs-bliss}

Block-invariant symmetry shifting (BLISS) adds a particle-number shift that vanishes on a chosen electron-number sector and deforms every other sector to reduce one-norm~\cite{loaiza2023}. With $\hat N = \sum_p n_p$ the number operator, $\eta$ the target electron number, and $\hat B=\sum_{ij}\beta_{ij}a^\dagger_i a_j$ a Hermitian one-body operator ($\beta_{ij}=\beta_{ji}$), the shifted Hamiltonian depends on parameters $\bm{x}=(\alpha_1,\alpha_2,\bm\beta)$ through
\begin{equation}
  H_{\mathrm{BLISS}}(\bm{x})
  =
  H
  - \alpha_1\hat N
  - \tfrac{1}{2}\alpha_2\hat N^2
  - \tfrac12\hat B\,(\hat N-\eta).
  \label{eq:HBI}
\end{equation}
Every term commutes with $\hat N$. On the sector $\hat N=\eta$ the shift collapses to the constant $\alpha_1 \eta+\frac{1}{2}\alpha_2\eta^2$, so the spectrum there moves rigidly and its spectral range is invariant for any $\bm{x}$. The same holds for every $S_z$ sector of that electron number, since the shift is built from $\hat N$ alone. Sectors with any other electron number move freely, and that deformation of off-target sectors is the source of the one-norm reduction. Separate $\alpha / \beta$ shifts can be implemented for unrestricted integrals, but here we focus on the restricted spatial orbital setting.

Stated in the chemists' convention of BLISS~\cite{loaiza2023,caesura2025faster}, where the two-body part is the product $a^{\dagger}_{i\sigma}a_{j\sigma}\,a^{\dagger}_{k\tau}a_{\ell\tau}$, the transformation modifies molecular integrals like so:
\begin{align}
  h^{(\mathrm{chem})}_{ij}(\bm{x})
    &= h_{ij} - \tfrac12\sum_k g_{ikkj}
      - \alpha_1\delta_{ij} + \tfrac12\eta\,\beta_{ij},
    \label{eq:hBI-chem}\\
  g^{(\mathrm{chem})}_{ijkl}(\bm{x})
    &= g_{ijkl} - \alpha_2\,\delta_{ij}\delta_{k\ell}
      - \tfrac12\bigl(\beta_{ij}\delta_{k\ell}+\delta_{ij}\beta_{k\ell}\bigr).
    \label{eq:gBI-chem}
\end{align}
The subtraction $-\tfrac12\sum_k g_{ikkj}$ is the reordering generated by $a_{j\sigma}a^{\dagger}_{k\tau}=\delta_{jk}\delta_{\sigma\tau}-a^{\dagger}_{k\tau}a_{j\sigma}$ when that product is written in normal order. In this work we use a JW mapping that expects the physicists' convention, in which the one-body coefficient is the bare $h_{ij}$ and the two-body operator is already normal ordered, so Equations \eqref{eq:hBI-chem} and \eqref{eq:gBI-chem} cannot be used as they stand. Normal ordering the shifted two-body tensor contributes
\begin{equation}
  \tfrac12\sum_k g^{(\mathrm{chem})}_{ikkj}
  = \tfrac12\sum_k g_{ikkj} - \tfrac12\alpha_2\delta_{ij} - \tfrac12\beta_{ij}
  \label{eq:reorder-bliss}
\end{equation}
back to the one-body term. The original $-\tfrac12\sum_k g_{ikkj}$ term in Equation~\eqref{eq:hBI-chem} cancels against the first term on the right-hand side, meaning the integrals in the physicists' convention are
\begin{align}
  h_{ij}^{(\mathrm{phys})}(\bm{x})
    &= h_{ij} - \bigl(\alpha_1 + \tfrac12\alpha_2\bigr)\delta_{ij}
      + \tfrac12(\eta-1)\,\beta_{ij},
    \label{eq:hBI-phys}\\
  g_{ijk\ell}^{(\mathrm{phys})}(\bm{x})
    &= g_{ijk\ell} - \alpha_2\,\delta_{ij}\delta_{k\ell}
      - \tfrac12\bigl(\beta_{ij}\delta_{k\ell}+\delta_{ij}\beta_{k\ell}\bigr).
    \label{eq:gBI-phys}
\end{align}
The two-body tensor is consistent between each convention; it is the one-body tensor that differs between them. These are the integrals passed to spin embedding and the JW transformation.

Write the qubit Hamiltonian as $\sum_{\bm{\sigma}} c_{\bm{\sigma}} \bm{\sigma}$ where $\bm{\sigma}$ is an $N$-fold tensor product of Pauli matrices, and define the identity-excluded Pauli operator one-norm
\begin{equation}
  \lambda = \sum_{\bm{\sigma}\neq I}\lvert c_{\bm{\sigma}} \rvert,
  \label{eq:lambda}
\end{equation}
the normalization constant of a block encoding~\cite{childs2012,loaiza2023}. BLISS can also be formulated to reduce the one-norm of other encodings; in Section~\ref{sec:DF_CS_BLISS} of the SI we include the DF formulation, which differs only in the definition of the cost function $\lambda(\bm{x})$. 

The integral map of Equations \eqref{eq:hBI-phys}--\eqref{eq:gBI-phys} is affine in $\bm{x}$. Spin embedding, the JW transformation, and the stabilizer projection are linear in the Pauli coefficients. The composite map from BLISS parameters to the non-identity coefficients of the projected shifted Hamiltonian is therefore affine,
\begin{equation}
  \mathbf{c}(\bm{x}) = \bm{A}\bm{x} + \bm{b},
  \label{eq:affine}
\end{equation}
and the convexity that renders full-space BLISS amenable to linear programming~\cite{patel2025} also carries into the contextual subspace. Minimization of $\lambda(\bm{x})=\lVert \bm{A}\bm{x}+\bm{b}\rVert_1$ can be expressed as
\begin{equation}
  \min_{\bm{x},\,\bm{t}}\ \mathbf{1}^{\!\top} \bm{t}
  \quad\text{subject to}\quad
  -\bm{t} \le \bm{A}\bm{x}+\bm{b} \le \bm{t},
  \label{eq:lp}
\end{equation}
solved to global optimality once $\bm{A}$ and $\bm{b}$ have been built. The constant shift $\alpha_1 \eta+\frac{1}{2}\alpha_2\eta^2$ on the target sector is absorbed into the core energy, so target-sector eigenvalues are reported on the scale of the original Hamiltonian with no further correction. Other sectors of $H_{\mathrm{BLISS}}$ still differ from those of $H$ by a state-dependent expectation of $\hat B$, leading to the deformation of off-target particle sectors which changes the overall one-norm.

The construction of $\bm{A}$ and $\bm{b}$ with respect to a given CS can be achieved efficiently to realise the CS-BLISS Hamiltonian 
\begin{equation}
    H_{\rm CS-BLISS}(\bm{x}) = \Pi_{\mathcal{S},\bm{\nu}} H_{\rm BLISS}(\bm{x}) \Pi_{\mathcal{S},\bm{\nu}};
\end{equation}
the minimum of $\lambda(\bm{x})$ need not coincide with that of $\lambda_{\rm CS}(\bm{x})$. Recalling from Section~\ref{sec:cs-ccsd} in the discussion above the CS cluster operator of Equation~\eqref{eq:cs-cluster}, excitations either commute or anticommute fully with the pseudo-symmetry element $S_q$. The implication of this in the context of BLISS is that many elements of the one-body $\hat B$ operator vanish within the subspace and thus can be excluded from the optimization entirely. This manifests within $\bm{A}$ as increased sparsity imposed by the CS stabilizer constraints. 

Note first that $\bm{b} = \bm{c}(\bm{0})$ is simply the standard non-transformed vector of Pauli coefficients. The columns of $\bm{A}$ may then be obtained by evaluating $\bm{c}(\bm{e}_i)$ on unit vectors $\bm{e}_i$, being one at index $i$ and zero otherwise, so $\bm{A}_{:,i} = \bm{c}(\bm{e}_i) - \bm{c}(\bm{0})$. Spin embedding, the JW transformation, and the stabilizer projection are linear, and the physicist integrals \eqref{eq:hBI-phys}--\eqref{eq:gBI-phys} are affine, so the same difference can be taken before any of those steps. The column $\bm{A}_{:,i}$ is the non-identity Pauli vector of the Hamiltonian built from the perturbations $\bm{h}(\bm{e}_i)-\bm{h}(\bm{0})$ and $\bm{g}(\bm{e}_i)-\bm{g}(\bm{0})$ alone. Only $\bm{b}$ is a dense realisation of the full unshifted coefficient vector.

Taking the difference at the integral level cancels those unshifted integrals exactly, so the operator passed to the JW transformation and stabilizer projection contains only the excess contribution from the shift. A unit $\alpha_1$ or $\alpha_2$ changes the diagonal of $\bm{h}$ and, for $\alpha_2$, the factor $\delta_{ij}\delta_{k\ell}$ in $\bm{g}$; a unit $\beta_{ij}$ changes one row and column of $\bm{h}$ and the two factors $\beta_{ij}\delta_{k\ell}$ and $\delta_{ij}\beta_{k\ell}$. Every other integral element is zero. Forming $\bm{c}(\bm{e}_i)$ first and subtracting $\bm{c}(\bm{0})$ afterwards would instead JW transform the full molecular Hamiltonian once per column. The core-energy shift that accompanies $\alpha_1$ and $\alpha_2$ is an identity coefficient and is omitted from $\bm{A}$ and $\bm{b}$. 

\begin{figure}[tb]
    \centering
    \includegraphics[width=0.9\linewidth]{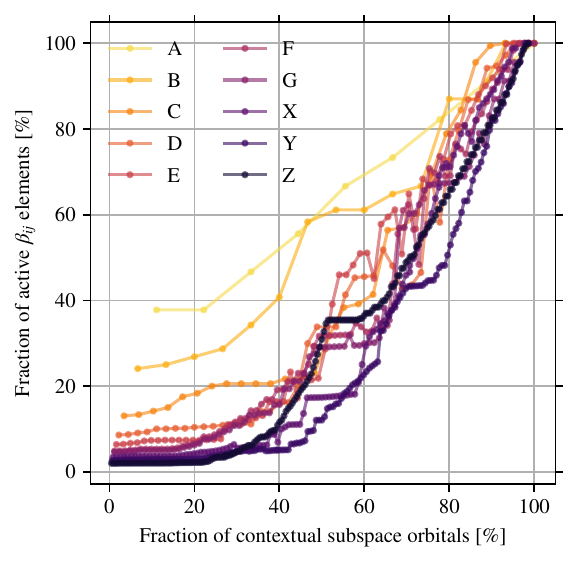}
    \caption{Here, the horizontal axis is the fraction of CS orbitals as a proportion of the total number of spin-orbitals $N=2N_{\rm spatial}$, specifically $\frac{N - \lvert \mathcal{S} \rvert}{N}$. The vertical axis represents the active number $n^{(\bm{\beta})}_{\mathcal{S}}$ of BLISS $\bm{\beta}$ parameters, defining the $\hat B$ operator in Equation~\eqref{eq:HBI}, as a proportion of the total number, specifically $\frac{2n^{(\bm{\beta})}_{\mathcal{S}}}{N_{\rm spatial}(N_{\rm spatial}+1)}$. Values are given as percentages. We see that the CS projection reduces the number of BLISS parameters one needs to optimize over.}
    \label{fig:beta_fraction}
\end{figure}

Sparsity can be exploited further through the feature of CS that was described in the context of CS-CCSD: we need only evaluate indices such that the corresponding element $\beta_{ij}$ satisfies $[a^\dagger_{i\sigma} a_{j\sigma}, S_q] = 0 \;\forall S_q\in\mathcal{S}$ for at least one spin $\sigma$, which can greatly constrain the allowed degrees of freedom. To illustrate this, in Figure~\ref{fig:beta_fraction} we show how the fraction of active $\bm{\beta}$ elements $n^{(\bm{\beta})}_{\mathcal{S}}$ within the total $\frac{N_{\rm spatial}(N_{\rm spatial}+1)}{2} \geq n^{(\bm{\beta})}_{\mathcal{S}}$ changes against the proportion of CS orbitals to the full number of spin-orbitals $N=2N_{\rm spatial}$. Finally, building the affine map requires $3+n^{(\bm{\beta})}_{\mathcal{S}}$ BLISS coefficient vector evaluations, where the additional three beyond $\hat B$ correspond with $\bm{b}$ and the $\alpha_1, \alpha_2$ contributions. Moreover, each column of $\bm{A}$ can be evaluated in parallel.

The highly parallelisable affine map construction via pre-projection integral shifting, which is subsequently solved with linear programming, yields a fast and efficient implementation of CS-BLISS. This approach is sufficiently effective that we are able to quickly optimize one-norms of CS Hamiltonians from the large Z-space with $202$ spin-orbitals. We leverage this technique in the following section to study the effect of BLISS on CS spectral ranges.

\begin{figure}[tb]
  \centering
  \includegraphics[width=\linewidth]{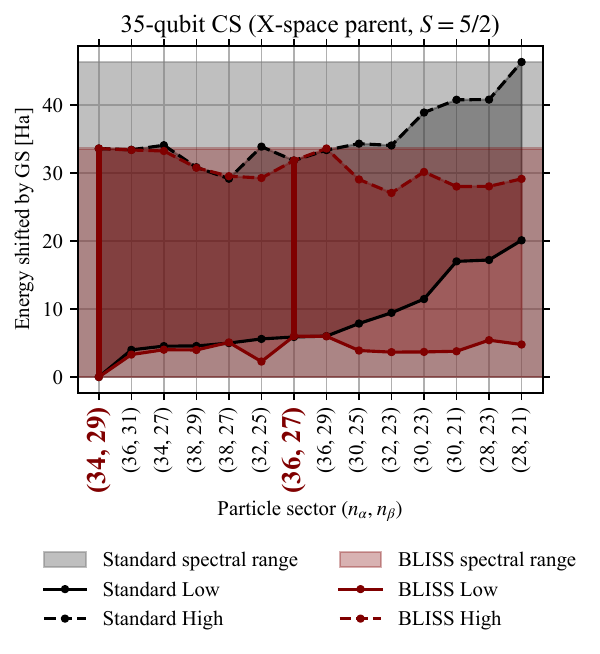}
  \caption{Per-sector spectral ranges of a $35$-qubit CS from the parent X-space (sextet), matched at F-space CAS energy. Black curves are CS-HCI on the unshifted Hamiltonian and maroon curves are CS-HCI after BLISS, both shifted to the target-sector ground state $(34,29)$. Solid and dashed curves are the lower and upper edges. Bold sectors have the target electron number $\eta=63$, on which Equation~\eqref{eq:HBI} acts as a constant.}
  \label{fig:sector-range}
\end{figure}

\subsection{CS Spectral Ranges}\label{sec:spectral-ranges}

The spectral half-range is a lower bound on Equation~\eqref{eq:lambda}. If $E_{\min}$ and $E_{\max}$ are the extremal eigenvalues of a Hermitian Pauli expansion, then
\begin{equation}
  \lambda \;\ge\; \tfrac12\bigl(E_{\max}-E_{\min}\bigr),
  \label{eq:lambda-bound}
\end{equation}
and no symmetry shift can push $\lambda(\bm{x})$ below Equation~\eqref{eq:lambda-bound}. A block encoding sees every particle sector present after projection, while Equation~\eqref{eq:HBI} is invariant only at $n_\alpha + n_\beta=\eta$, so the comparison of $\lambda$ with the half-range has to be made on the whole subspace.

Figure~\ref{fig:sector-range} is that comparison for one subspace: the $35$-qubit contextual subspace of the X active space in the sextet, matched at the F-space CAS energy, whose target sector is $(n_\alpha,n_\beta)=(34,29)$ with $\eta=63$. The curves are HCI edges of $+H_{\rm CS}$ and of $-H_{\rm CS}$ in each particle sector present after projection, shifted to the target-sector ground state. The highlighted sectors $(34,29)$ and $(36,27)$ have the target electron number $\eta$, and as expected their respective spectral ranges are rigid under the BLISS transformation. The remaining sectors are free to deform under BLISS in order to lower $\lambda$, either through a vertical shift in energy or a widening/narrowing of their range, with the largest change observed in the sectors furthest from $\eta$: these carry the upper edge of the unshifted spectrum, giving a global range of $46.4$~Ha. After the shift no off-target sector extends beyond the target sector, so the global range falls to that of the target sector itself, $33.6$~Ha, which is the smallest value any symmetry shift of the form in Equation~\eqref{eq:HBI} can attain.

The bound \eqref{eq:lambda-bound} is a property of the whole operator that a block encoding sees. After a contextual-subspace projection several particle sectors $(n_\alpha,n_\beta)$ coexist, and the globally extremal eigenvalue need not lie in the sector that carries the chemistry. The lower edge in a sector is the HCI ground state of Section~\ref{sec:cs-hci}. The upper edge is the same calculation on the negated integrals,
\begin{equation}
  E_{\max}(H_{\rm CS}) = -E_{\min}(-H_{\rm CS}).
  \label{eq:maximize}
\end{equation}
The high-energy state of the contextual subspace is an interior point of the parent active-space spectrum, which makes it challenging to identify candidate sectors to probe for high-energy states. 

The approach we take is to explicitly build the projected Pauli representation of the effective CS Hamiltonian from Equation~\eqref{eq:h_cs}. The resulting Pauli operator carries all the valid sectors; while we can additionally project the number operator into the subspace, full characterisation of every permitted CS sector is expensive. Instead, from the projected \mbox{$(N - \lvert \mathcal{S} \rvert)$-qubit} Hamiltonian we build an approximate MPO for $-H_{\rm CS}$ and subsequently run a low bond-dimension DMRG~\cite{white1992}. Sampling computational basis elements from the resulting MPS provides seed determinants that span the high-energy sectors present with $H_{\rm CS}$. We do not need DMRG itself to be accurate, as the MPS samples feed accurate CS-HCI calculations, which form the upper and lower edges of the spectral ranges evaluated for this work, such as in Figure~\ref{fig:sector-range}.

\subsection{Hamiltonian Simulation}\label{sec:H_sim}


One of the most promising quantum algorithms for quantum chemistry is Quantum Phase Estimation~\cite{kitaev1995quantum, aspuru2005simulated}. The textbook implementation exponentiates an anti-Hermitian operator, producing the unitary $e^{-iHt}$, and runs phase estimation on that unitary. However, in many situations the energies can be estimated more efficiently from a qubitized quantum walk $\mathcal{W}$. For $H\ket{\phi_{j}}=E_{j}\ket{\phi_{j}}$ and a block-encoding normalization $\lambda\ge\|H\|$, the eigenvalues of $\mathcal{W}$ are $e^{\pm i\arccos(E_{j}/\lambda)}$. The qubitization framework of Low and Chuang constructs this walk~\cite{low2019hamiltonian}. The Hamiltonian is encoded as a linear combination of unitaries. Its signal oracle is the SELECT unitary $U$, and its prepare state $\ket{G}$ satisfies $(\bra{G}\otimes I)U(\ket{G}\otimes I)=H/\lambda$. When $U$ is self-inverse, Corollary 9 builds the walk by applying $U$ and then reflecting about the prepare state,
\begin{equation}
\mathcal{W}=\biggl((2\ket{G}\bra{G}_{anc}-I_{anc})\otimes I_{sys}\biggr)\cdot \text{SELECT}_{anc,sys}
\end{equation}
\cite[Corollary~9]{low2019hamiltonian}. The SELECT operator used in this work is self-inverse, so this form applies directly. If that were not the case, a single ancilla qubit could be used to recover this property~\cite[Lemma 10]{low2019hamiltonian}.

The eigenstates of $\mathcal{W}$ associated with energy $E_{k}$ lie in the subspace spanned by $\ket{G}\ket{\phi_{k}}$ and an orthogonal state $\ket{G_{k}^{\perp}}$. In that subspace
\begin{equation}
\mathcal{W}\ket{\psi_{k}^{\pm}}=e^{\pm i\theta_{k}}\ket{\psi_{k}^{\pm}},\qquad\theta_{k}=\arccos(E_{k}/\lambda).
\end{equation}
Phase estimation is initialized in $\ket{G}\ket{\phi_{k}}$, an equal superposition of $\ket{\psi_{k}^{+}}$ and $\ket{\psi_{k}^{-}}$. On either eigenstate, powers of the walk advance the eigenphase linearly,
\begin{equation}
\mathcal{W}^{n}\ket{\psi_{k}^{\pm}}=e^{\pm i \cdot n \cdot\theta_{k}}\ket{\psi_{k}^{\pm}}.
\end{equation}
The QPE algorithm then applies controlled powers $\mathcal{W}^{2^{k}}$. The $k^{\rm th}$ counting qubit, indexed from zero, controls $\mathcal{W}^{2^{k}}$ on the ancilla and system registers. Phase kickback writes the relative phase $e^{\pm i2^{k}\theta_{k}}$ onto that counting qubit. An inverse quantum Fourier transform converts these phases into a computational-basis estimate of $\pm\theta_{k}/(2\pi)$. Multiplying the output by $2\pi$ defines the approximate angle $\tilde{\theta}_{k}$, and the approximate energy is $\tilde{E}_{k}= \lambda\cos (\pm\tilde{\theta}_{k})$, noting cosine is even so the sign is irrelevant. Here, each tilde denotes the approximation represented by discretising the phase $\theta_{k}$ onto a finite number of qubits. The quantum circuits to implement such a walk $\mathcal{W}$ and resulting phase estimation are summarised in~\cite[Fig.1, Fig.2]{babbush2018encoding}. In this framework, qubitized phase estimation calls the walk operator $\mathcal{O}(\lambda / \varepsilon)$ times to get the energy to precision $\varepsilon>0$.

There are two major ways to reduce the circuit costs required to realize this approach of QPE. First is to reduce $\lambda$ (the normalization associated with the block encoding). A smaller $\lambda$ means fewer walk steps are needed. The total gate count is that number of walks times the gate cost per walk. Shrinking $\lambda$ does not make a walk cheaper, but lowers the number of walks. Alternatively, finding more efficient ways to compile the walk operator reduces the gate and qubit requirements to realize a single walk step. In the context of quantum chemistry, factorization techniques have recently been a focus of interest because they can improve both of these components simultaneously.

To date, different groups have investigated explicit double factorization (XDF), compressed double factorization (CDF), regularized compressed double factorization (RCDF), symmetry compressed double factorization (SCDF) and tensor hypercontraction (THC). At a high level all these techniques utilise structure in the electron repulsion integrals (ERI), as proved in~\cite[Lemma 1]{oumarou2024accelerating}, which permits different factorizations which can be used to achieve these reductions. We note this structure has been utilized for years within conventional computational chemistry~\cite{beebe1977simplifications}. Hamiltonian symmetries can also be used to reduce the $1$-norm $\lambda$ of a block encoding. As discussed earlier, the Block-Invariant Symmetry Shifting (BLISS) technique does exactly this.

Since each published scheme pays a different cost per query and incurs its own truncation error, the block-encoding normalizations $\lambda$ they report are not interchangeable figures of merit. We therefore compare CS-DF with published encodings through the end-to-end gate count at fixed accuracy (Section~\ref{sec:benchmark}). In the following we discuss how the contextual subspace technique can lower the cost of realizing different block encodings and quantum walks. We provide detailed circuit constructions and costing in the SI. We focus on a high level intuition for the technique and then summarize the costs comparing to published alternatives. We begin by focusing on how the ERI in the contextual subspace has additional structure that can be exploited.

\subsubsection{CS-ERI Tensor}\label{sec:CS-block}

The second-quantized molecular Hamiltonian in a basis of $N_{\rm spatial}$ spatial orbitals is defined as:
\begin{equation} \label{eq:Hchem}
H = \sum_{p,q=1}^{N_{\rm spatial}} T_{pq}\, E_{pq}
+ \frac12 \sum_{p,q,r,s=1}^{N_{\rm spatial}} V_{pq,rs}\, E_{pq} E_{rs},
\end{equation}
where $E_{pq} = a_{p\alpha}^{\dagger} a_{q\alpha} + a_{p\beta}^{\dagger} a_{q\beta}$, $V_{pq,rs}=(pq|rs)$ and
\begin{equation}
T_{pq} = h_{pq} - \frac12 \sum_{r=1}^{N_{\rm spatial}} (pr|rq).
\end{equation}

In the contextual subspace any one- or two-body operator that anticommutes with a stabilizer is removed from the Hamiltonian, and each enforced stabilizer is then a $\mathbb{Z}_2$ symmetry of the remaining operator. Fixing the eigenvalues of these stabilizers defines a particular contextual subspace. The stabilizers are chosen to be products of $I$ and $Z$; these commute with the number operator, meaning particle number remains a good quantum number within each contextual subspace.

Let capital letters $P\in\{ 1,2,\ldots,2N_{\rm spatial}\}$ denote spin-orbital indices, each labeling one spin mode that is identified with a single qubit under the JW encoding. Any two Pauli strings either commute or anticommute. Under the JW transformation, every Pauli string in the expansion of $a_P^{\dagger}a_Q a_R^{\dagger}a_S$ carries an $X$ or $Y$ on exactly the qubits whose index occurs an odd number of times, and $I$ or $Z$ elsewhere. The $Z$ factors, including the JW strings, commute with every stabilizer, so whether a fermionic term commutes with a stabilizer $S_i$ is set by the parity of the number of $Z$ factors of $S_i$ on that odd support. To each spin orbital (qubit) $P$ we assign the colour $c_P\in\{0,1\}^{|\mathcal{S}|}$ (a bit vector), with $c_{P,i}=1$ when $S_i$ acts as $Z$ on qubit $P$ and $c_{P,i}=0$ otherwise. Each $c_{P}$ is column $P$ of the matrix $\bm{Z}$ of Equation~\eqref{eq:syndrome}. Next, we define the syndrome $s(P,Q)=c_P\oplus c_Q$, with bits $s_i(P,Q)=c_{P,i}\oplus c_{Q,i}$. Each bit checks whether the electron hop between $P$ and $Q$ commutes with the stabilizer $S_i$, where $a_P^{\dagger}a_Q$ commutes with $S_i$ when $s_i(P,Q)=0$ and anticommutes when $s_i(P,Q)=1$. Likewise, $a_P^{\dagger}a_Q a_R^{\dagger}a_S$ anticommutes with $S_i$ precisely when $s_i(P,Q)\oplus s_i(R,S)=1$. A one-body term is therefore kept only for $s(P,Q)=(0,0,\ldots,0) = \{0\}^{|\mathcal{S}|}$, and a two-body term only for $s(P,Q)=s(R,S)$. In the second case every stabilizer either commutes with both hops $a_P^\dagger a_Q$ and $a_R^\dagger a_S$ or anticommutes with both; a term for which some stabilizer commutes with one hop and anticommutes with the other is removed. These checks are applied to every term of the Hamiltonian.

The masked one-body matrix therefore satisfies $T_{PQ}^{(\mathrm{CS})}=0$ unless $c_P=c_Q$, so it is block diagonal in the orbital groups, the sets of spin orbitals of equal colour. Let $\pi$ be the permutation of the spin orbitals that makes each group a contiguous block. Applying it to every index gives
\begin{equation}
\mathbb{T}_{PQ}=T^{(\mathrm{CS})}_{\pi(P)\pi(Q)},\quad
\mathbb{V}_{PQ,RS}=V^{(\mathrm{CS})}_{\pi(P)\pi(Q),\pi(R)\pi(S)},
\end{equation}
so both tensors use the same spin-orbital order. This is only a re-indexing of the spin-orbitals and therefore leaves the spectrum of the  Hamiltonian unchanged. Viewing $\mathbb{V}$ as a $(2N_{\rm spatial})^2\times(2N_{\rm spatial})^2$ supermatrix with row index $PQ$ and column index $RS$, and ordering the pair index by the syndrome $s(P,Q)$, puts it in block-diagonal form, with one block for each syndrome.

The masked supermatrix is not positive semidefinite in general, so we write its single factorization as \mbox{$\mathbb{V}_{PQ,RS}=\sum_t \omega_t\,\mathcal{L}_{PQ}^{(t)}\mathcal{L}_{RS}^{(t)}$} with $\omega_t=\pm 1$. This gives
\begin{equation} \label{eq:SF_CS_spin}
\begin{aligned}
H_{\mathrm{SF}}^{(\mathrm{CS})}
&=
\sum_{PQ}^{2N_{\rm s}} \mathbb{T}_{PQ}\, a_P^{\dagger} a_Q
+
\frac12 \sum_{PQRS}^{2N_{\rm s}} \mathbb{V}_{PQ,RS}\,
a_P^{\dagger} a_Q\, a_R^{\dagger} a_S \\
&=
\sum_{PQ}^{2N_{\rm s}} \mathbb{T}_{PQ} a_P^{\dagger} a_Q
+
\frac12 \sum_{t}^{T} \omega_t
\sum_{PQRS}^{2N_{\rm s}}
\mathcal{L}_{PQ}^{(t)} \mathcal{L}_{RS}^{(t)}
a_P^{\dagger} a_Q a_R^{\dagger} a_S \\
&=
\sum_{PQ}^{2N_{\rm s}} \mathbb{T}_{PQ} a_P^{\dagger} a_Q
+
\frac12 \sum_{t}^{T} \omega_t
\Biggl(
\sum_{PQ}^{2N_{\rm s}} \mathcal{L}_{PQ}^{(t)}\, a_P^{\dagger} a_Q
\Biggr)^{2},
\end{aligned}
\end{equation}
where $N_{\rm s} = N_{\rm spatial}$. Because $\mathbb{V}$ is block diagonal in the syndrome, we factorize each syndrome block separately, so every column $\mathcal{L}^{(t)}$ is supported on a single syndrome class. Focusing on the second line of this equation, for a fixed $t$ and a fixed pair $P,Q$ with $\mathcal{L}^{(t)}_{PQ}\neq0$, a partner pair $R,S$ appears only when $s(R,S)=s(P,Q)$. 

Each column, viewed as a $2N_{\rm spatial}\times 2N_{\rm spatial}$ matrix, therefore has one of two shapes. The case \mbox{$s(P,Q)=s(R,S)=(0,0,\ldots,0) = \{0\}^{|\mathcal{S}|}$} is type 0, where both hops $a_P^\dagger a_Q$ and $a_R^\dagger a_S$ commute with every stabilizer, and $\mathcal{L}^{(t)}$ is block diagonal in the orbital groups. The case $s(P,Q)=s(R,S)\neq (0,0,\ldots,0)$ is type 1, where both hops anticommute with the same stabilizers, namely the $S_i$ with $s_i(P,Q)=s_i(R,S)=1$, and their product is kept because the total syndrome vanishes, $s(P,Q)\oplus s(R,S)=(0,0,\ldots,0) = \{0\}^{|\mathcal{S}|}$. Every diagonal group block of such an $\mathcal{L}^{(t)}$ vanishes. For a single stabilizer, which splits the spin orbitals into two groups, the factors take the forms
\begin{equation}
\mathcal{L}^{(t)}_{\mathrm{type\,0}}
=
\begin{pmatrix}
\blacksquare & \bm{0} \\
\bm{0} & \blacksquare
\end{pmatrix},
\qquad
\mathcal{L}^{(t)}_{\mathrm{type\,1}}
=
\begin{pmatrix}
\bm{0} & \blacksquare \\
\blacksquare & \bm{0}
\end{pmatrix},
\end{equation}
where each $\blacksquare$ is a nonzero block. With more groups, a type-0 factor is a direct sum of diagonal blocks, one per group, and a type-1 factor with syndrome $s$ pairs each group of colour $c$ with the group of colour $c\oplus s$ in an off-diagonal block of this form (SI Section~\ref{sec:cs-blocks}). A column cannot mix the two types, because every entry of $\mathbb{V}$ joining unequal syndromes has been removed. Each square in the last line of Equation~\ref{eq:SF_CS_spin} is therefore the square of a one-body operator whose matrix has one of these two forms. The mask lowers the normalization of the Hamiltonian, and the block structure is what we use to reduce the cost of its block encoding circuit.

The tensors above are written on spin orbitals. In the restricted formalism the integrals are stored on $N_{\rm spatial}$ spatial orbitals, and each spatial integral enters four spin sectors, $\alpha\alpha\alpha\alpha$, $\beta\beta\beta\beta$, $\alpha\alpha\beta\beta$ and $\beta\beta\alpha\alpha$, whose syndromes differ in general. The spatial tensor $\mathbb{V}_{pq,rs}$ keeps $(pq|rs)$ when $s(P,Q)=s(R,S)$ holds for at least one of
\begin{equation}
\begin{aligned}
&a_{p\alpha}^{\dagger}a_{q\alpha}\,a_{r\alpha}^{\dagger}a_{s\alpha},
&&a_{p\beta}^{\dagger}a_{q\beta}\,a_{r\beta}^{\dagger}a_{s\beta},\\
&a_{p\alpha}^{\dagger}a_{q\alpha}\,a_{r\beta}^{\dagger}a_{s\beta},
&&a_{p\beta}^{\dagger}a_{q\beta}\,a_{r\alpha}^{\dagger}a_{s\alpha},
\end{aligned}
\end{equation}
and similarly the one-body $\mathbb{T}_{pq}$ keeps an entry when $s(P,Q)=0$ for at least one of $a_{p\alpha}^{\dagger}a_{q\alpha}$ and $a_{p\beta}^{\dagger}a_{q\beta}$. Because $E_{pq}$ sums over both spins, the Hamiltonian $H'_{\mathrm{CS}}$ built from these spatial tensors also contains the sectors of a kept entry that fail the test, and these anticommute with some $S_i$. They vanish under projection onto the contextual subspace,
\begin{equation}
\Pi H'_{\mathrm{CS}}\Pi = \Pi H_{\mathrm{CS}}\Pi,
\end{equation}
but equality of the projections does not make the spectra equal. When $H'_{\mathrm{CS}}$ does not commute with the stabilizers, a walk on $H'_{\mathrm{CS}}$ leaves the subspace even from a state prepared inside it, and phase estimation returns eigenvalues of $H'_{\mathrm{CS}}$. No such terms arise when the stabilizers are spin symmetric up to a global offset, $c_{p\beta}=c_{p\alpha}\oplus\delta$, since then all four sectors share one syndrome. This issue also does not arise if encoding directly in the spin-orbital basis (with the spin-integrals), rather than using the spatial integrals. Otherwise the block encoding must enforce the projection itself, which we do with at most one flag qubit per stabilizer that does not already commute with $H'_{\mathrm{CS}}$ (Section~\ref{sec:cs-projection} of the SI).

We do not remove the stabilizer qubits explicitly, except for spatial orbitals whose two spin orbitals are each fixed by a single-qubit stabilizer, which are removed from the register outright. Projecting them out shrinks the system register, but the operator on the remaining qubits is a generic linear combination of unitaries, and the type-0 and type-1 structure is lost. We therefore keep the $2N_{\rm spatial}$ system qubits and apply a second factorization to the blocked factors.

\subsubsection{CS-DF Walk Step}

The SI gives the circuit for one step of the CS-DF walk. The starting point is the double-factorization walk of von Burg \textit{et al.}~\cite{von2021quantum} and Lee \textit{et al.}~\cite{lee2021even}. The only change is to use the block structure of the factors.

A standard Givens chain rotates all $N_{\rm spatial}$ spatial orbitals and therefore contains $N_{\rm spatial}-1$ rotations, one on each adjacent pair. In the contextual subspace the block structure of the factors means that a rotation that crosses a group boundary is idle. This means that the orbital groups are the connected components of the surviving hops, and every kept rotation lies inside one group. The chain is applied group by group and contains $N_{\rm spatial}-K$ rotations, where $K$ is the number of groups.

Routing removes further idle angles. The two largest groups we denote as windows, and they never move. A row stores and applies only the $|\mathcal G_{(1)}|+|\mathcal G_{(2)}|-2$ rotations of those windows. Any other group the row uses is swapped into a window, acted on, and swapped back. Each window is at least as large as the group placed in it, because the windows are the largest groups. A singleton ($|\mathcal G_{(i)}|=1$) has no Givens bond and is not routed. We note the swapping operations are an additional cost. The different circuits are illustrated in Figure~\ref{fig:cs-givens} of the SI.

The data table shrinks for a second, independent reason. The second factorization of a factor $L^{(t)}$ is stored for the inner preparation where alias sampling selects a row index, and a QROM loads that row's Givens angles and group labels~\cite{babbush2018encoding}. A type-0 factor contributes one row per eigenvector. A type-1 factor is a singular-value problem between two groups. Its eigenvalues come in pairs $\pm\rho_i$, with eigenvectors $(\vec a_i\pm\vec b_i)/\sqrt2$. Those two eigenvectors use the same Givens angles where the angles of $\vec a_i$ and the angles of $\vec b_i$ appear in both rows, and only the relative sign differs. The standard table therefore stores that angle list twice. Whereas, for the CS problem the table stores it once, with $\vec a_i$ and $\vec b_i$ in one row, and an extra pair qubit $x$ supplies the relative sign ($+/-$). With $M_0$ and $M_1$ the numbers of type-0 and type-1 eigenvectors, the table has $M'=M_0+\tfrac12 M_1$ rows rather than $M_0+M_1$, at the same width per row. The inner preparation and the angle lookup both run over this shorter list, and the lookup scales as the square root of the number of rows times the width of a row.

\subsubsection{CS-DF Norm Reduction}

The walk is repeated $\lceil \frac{\pi\lambda}{2 \varepsilon} \rceil$ times. Reordering the supermatrix into blocks does not change $\lambda$. However, a remaining gauge degree of freedom does. On block $k$, with the positive and negative columns kept separate,
\begin{equation}
L_{k,+}\mapsto L_{k,+}Q_+,
\qquad
L_{k,-}\mapsto L_{k,-}Q_-,
\qquad
Q_{\pm}\in\mathrm{O}(n_{\pm}).
\end{equation}
Each $Q_{\pm}$ is orthogonal, so
\begin{equation}
(L_{k,+}Q_+)(L_{k,+}Q_+)^{\mathsf T}=L_{k,+}L_{k,+}^{\mathsf T},
\end{equation}
and likewise for the negative columns. The block $V_k$ and the outer rank are unchanged, and so is the one-body contribution to $\lambda$. A rotation that mixes a positive column with a negative column changes the block, so the two signs are handled separately.

The two-body normalization $\lambda_2=\frac{1}{4}\sum_t\lVert L^{(t)}\rVert_{\mathrm{SC}}^{2}$ is not invariant. The orthogonal matrices are chosen to lower the sum of the squared Schatten 1-norms. Section~\ref{sec:cs-norm} of the SI gives two searches over this freedom, a Givens search on pairs of columns and a gradient search on the whole of $Q_{\pm}$.

Under this mixing each outer factor remains a sum of rank-one terms. Its second factorization is
\begin{equation}
L^{(t)}=\sum_a\theta_a\,y_ay_a^{\mathsf T},
\end{equation}
and every summand is rank one for any orthogonal $Q_{\pm}$, including $Q_{\pm}=I$. Each term is still the square of one one-body operator in a real orbital basis, so the walk circuit is unchanged. Compressed double factorization (CDF) is the case in which this form is lost. For CDF the leaf core $Z^{t}$ is an arbitrary symmetric matrix rather than a rank-one outer product~\cite{oumarou2024accelerating}, and splitting it into squares can multiply the number of factors by up to $N_{\rm spatial}$.  Rocca \textit{et al.}~\cite{rocca2024reducing} avoid this by constraining their symmetry-compressed double factorization (SCDF) so every leaf stays rank one throughout the optimization.

Spectra of individual factors are not invariant. Mixing preserves the singular values of $L_{k,\pm}$, but not the eigenvalues of each orbital matrix $L^{(t)}$. The number $\Xi^{(r)}$ kept after truncation can therefore be smaller for one factor and larger for another. The search minimizes $\lambda_2$ rather than $\sum_r\Xi^{(r)}$, so the sum can increase or decrease. The row counts $M_0$, $M_1$ and $M'$ are taken from the spectra of the rotated factors. The number of walk steps changes only through $\lambda$, and the rotation trades fewer walk steps against a potentially larger data table in each step.

For example, consider a $\pi/4$ rotation mixing the orbital matrices $A=\bigl(\begin{smallmatrix}1/\sqrt{2}&0\\0&-1/\sqrt{2}\end{smallmatrix}\bigr)$ and $B=\bigl(\begin{smallmatrix}1/\sqrt{2}&0\\0&1/\sqrt{2}\end{smallmatrix}\bigr)$. The new matrices are $A'=(A-B)/\sqrt{2}=\bigl(\begin{smallmatrix}0&0\\0&-1\end{smallmatrix}\bigr)$ and $B'=(A+B)/\sqrt{2}=\bigl(\begin{smallmatrix}1&0\\0&0\end{smallmatrix}\bigr)$. Each Schatten 1-norm falls from $\sqrt{2}$ to $1$, so $\lambda_2$ falls from $1$ to $\tfrac12$ and a search that minimizes $\lambda_{2}$ accepts this update. The sum of the outer products of the vectorized columns is unchanged, $\mathrm{vec}(A)\mathrm{vec}(A)^{\mathsf T}+\mathrm{vec}(B)\mathrm{vec}(B)^{\mathsf T}=\mathrm{vec}(A')\mathrm{vec}(A')^{\mathsf T}+\mathrm{vec}(B')\mathrm{vec}(B')^{\mathsf T}$, and that sum is the block $V_k$ in this example. Truncation that drops exact zeros keeps all four eigenvalues of $A$ and $B$, but only one of $A'$ and one of $B'$, so here $\sum_r\Xi^{(r)}$ also falls, from $4$ to $2$. We note here $\sum_r\Xi^{(r)}$ went down, but it can also go up. 

\section{Computational details}\label{sec:comp-details}
The active space integrals were generated with \texttt{PySCF}~\cite{sun2020recent}, using the base integrals of Goings \textit{et al.}~\cite{goings2022reliably} supplied in a supplementary data repository~\cite{Goings2022zenodo}. Details on each active space are given in Section~\ref{sec:active_spaces} of the SI. Each qubit Hamiltonian was built using \texttt{OpenFermion}~\cite{mcclean2020openfermion} and contextual subspaces were constructed with \texttt{symmer}~\cite{symmerGithub}. The double factorization of the one- and two-body integrals was performed with \texttt{NumPy}~\cite{harris2020array}, while the QPE circuits were built and their resources estimated with \texttt{Qualtran}~\cite{harrigan2024qualtran}. Each BLISS linear program was solved using the \texttt{scipy.optimize.linprog} function from the \texttt{SciPy} library~\cite{virtanen2020scipy}. For the high-energy heatbath reference states associated with the different contextual subspace Hamiltonians (required for the spectral range calculations), we used the DMRG2 solver implemented in \texttt{quimb}~\cite{Gray2018}, accessed through \texttt{symmer}, to seed HCI calculations in \texttt{Dice}~\cite{holmes2016heat, sharma2017semistochastic, smith2017cheap}.

The rows of Table~\ref{tab:QPE_results} for this work are given at two settings of the QPE precision $\varepsilon>0$. The first, $\varepsilon=1$~mHa with $\aleph=10$ (keep bits in alias sampling) and $\beta=\beth=20$ bits per Givens angle, which are the settings of explicit DF (XDF) used by Rocca \textit{et al.}~\cite{rocca2024reducing}. The second, $\varepsilon=1.6$~mHa with $\aleph=13$ and $\beta=15$, matches the BLISS-THC estimate of Caesura \textit{et al.}~\cite{caesura2025faster}. Its precisions are $(\aleph,\beth)=(13,13)$, with a $\beth$ two bits shorter than that of Lee \textit{et al.}, so $\beta=\beth_{\text{Lee}}=15$~\cite[Appendix B]{caesura2025faster}. Both settings use $b_{r,1}=8$ and $b_{r,2}=7$ bits for the amplitude-amplification rotations of the equal superpositions on the outer and inner registers. These are the \texttt{num\_bits\_state\_prep}, \texttt{num\_bits\_rot}, \texttt{num\_bits\_rot\_aa\_outer} and \texttt{num\_bits\_rot\_aa\_inner} inputs of Qualtran's \texttt{DoubleFactorizationBlockEncoding}; Qualtran does not cost $b_{r,1}$, so its $4(b_{r,1}-2)$ Toffolis per step are added manually (SI). The XDF rows need more logical qubits at $\beta=15$ than at $\beta=20$ because the narrower angle register changes the optimal QROM blocking of the angle table.

\section{Results}\label{sec:benchmark}

\begin{figure*}[tb]
  \centering
  \begin{subfigure}[t]{0.58\textwidth}
    \caption{}
    \includegraphics[width=\linewidth]{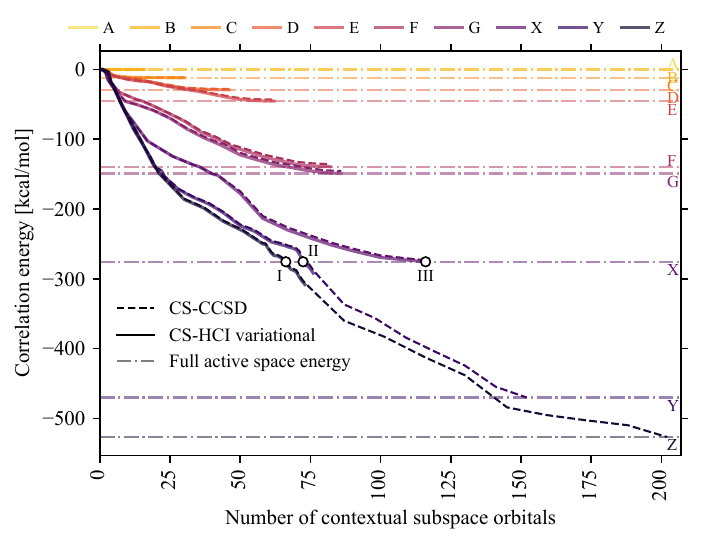}
    \label{fig:cs-energy}
  \end{subfigure}\hfill
  \begin{subfigure}[t]{0.419\textwidth}
    \caption{}
    \includegraphics[width=\linewidth]{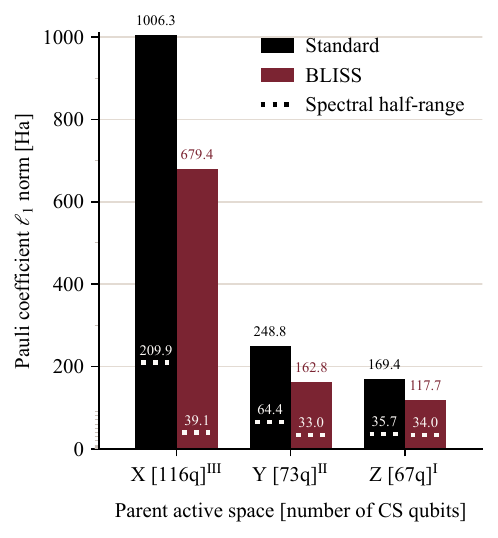}
    \label{fig:fixed-energy}
  \end{subfigure}
  \caption{\textbf{(a)} P450 Cpd~I sextet CS-HCI (solid) and CS-CCSD (dashed) energies against the number of CS orbitals, given as $N-\lvert \mathcal{S} \rvert$ for a set of pseudo-symmetries $\mathcal{S}$. Colours correspond with the parent active space ladder labeled \mbox{A -- Z} in Table~\ref{tab:active-spaces}, from which each CS is derived; the horizontal dash-dotted lines mark the lowest energy attained for each space. \textbf{(b)} Pauli coefficient $\ell_1$-norms and spectral half-ranges for Y \& Z CS Hamiltonians compared to the full X-space at matched CS-HCI energy, both standard and under BLISS optimization. Numerals I, II, III label the points along the CS curves of (a) that correspond with the bars in (b).}
  \label{fig:cs-and-gaps}
\end{figure*}

Figure~\ref{fig:cs-energy} shows sextet ($S=\frac{5}{2}$) energies of Cpd~I as the contextual subspace is enlarged, for each parent active space in Table~\ref{tab:active-spaces}. The horizontal axis counts CS orbitals retained in the subspace, corresponding with one qubit each, and horizontal dash-dotted lines mark the lowest energy attained for each parent space. CS-HCI energies are given along the full curve for spaces A -- X and up to $76$ CS orbitals for Y and Z, beyond which we rely on CS-CCSD; the two solvers track one another closely wherever both are available, as examined further in Section~\ref{sec:cs-ccsd}.

Enlarging the subspace lowers the energy toward the parent-space limit, and a subspace drawn from a larger parent reaches a given energy with fewer qubits than the smaller space uses in full. The Z space reaches the full X-space energy at $67$ qubits and the Y space at $73$, where X itself retains $116$; these are the points labeled I, II and III in Figure~\ref{fig:cs-energy}. The same compression is visible further down the ladder, for example the X space reaches the full G-space energy with fewer than half of the $86$ qubits that G retains. Figure~\ref{fig:fixed-energy} compares the Hamiltonians at points I--III. At matched energy the Pauli $\ell_1$-norm falls from $1006.3$~Ha for the full X space to $248.8$~Ha for Y and $169.4$~Ha for Z, and under BLISS from $679.4$~Ha to $162.8$~Ha and $117.7$~Ha, respectively. 

The spectral half-range, which provides a lower bound for the normalization of any linear combination of unitaries, falls from $209.9$~Ha to $64.4$~Ha and $35.7$~Ha before shifting, while after BLISS it is comparable across the three at $39.1$~Ha, $33.0$~Ha and $34.0$~Ha. It is perhaps unsurprising that the BLISS spectral ranges are comparable across I--III. The desired effect of Hamiltonian symmetry shifting as per Equation~\eqref{eq:HBI} is to nest unphysical particle sectors within the target sector, which remains invariant under the transformation. Therefore, the ideal BLISS behaviour is to uncover the physical range such that the target-sector range becomes the full spectral range of the transformed Hamiltonian; this is illustrated in Figure~\ref{fig:sector-range} for a 35-qubit contextual subspace of the parent X-space. 

However, since the formulation of Equation~\eqref{eq:HBI} is restricted and does not distinguish between $\alpha/\beta$ electrons, the BLISS transformation is blind to different spin sectors within a given particle number. The consequence is that the optimal range is bound by potentially overlapping ranges across spin sectors having the correct number of total particles $n_\alpha + n_\beta = n_{\rm elec}$. This does not happen in Figure~\ref{fig:sector-range}, where we see the $(36, 27)$ range with $S=\frac{9}{2}$ is nested within the $S=\frac{5}{2}$ target sector $(34, 29)$ and as expected those ranges are rigid relative to one another under the BLISS transformation; but, it can also be the case that other allowed spin sectors exceed the upper edge of the target, rendering it impossible for symmetry shifting to compress the spectral range all the way down to the target particle and spin sector without moving to an unrestricted formulation of BLISS. Further detail may be found in Sections \ref{sec:cs-bliss} and \ref{sec:spectral-ranges}.

\begin{table*}[t]
\centering
\begin{adjustbox}{max width=\textwidth}
\begin{tabular}{lccccccccccc}
\toprule
 & System & L & $\Xi$ & $M$ & $\lambda$ (Ha) & $\varepsilon$ (mHa) & $n_{\text{walk}}$ & Toffolis/step & Toffolis total & $N_{\text{logical}}$ & source \\
Method &  &  &  &  &  &  &  &  &  &  &  \\
\midrule
\multicolumn{12}{l}{\textit{This work, $\varepsilon=1.0$~mHa, $\aleph=10$, $\beta=20$}} \\
XDF & X & 584 & - & 32149 & 473.14 & 1.0 & 743201 & 37112 & $2.8\times 10^{10}$ & 4846 & [here] \\
XDF BLISS low-rank & X & 611 & - & 33477 & 290.25 & 1.0 & 455923 & 37902 & $1.7\times 10^{10}$ & 4846 & [here] \\
CS-BLISS-DF grad, group-local & Y ($72$q) & 2113 & - & 12400 & 123.61 & 1.0 & 194172 & 20484 & $4.0\times 10^{9}$ & 3177 & [here] \\
CS-BLISS-DF grad, window & Y ($72$q) & 2113 & - & 12400 & 123.61 & 1.0 & 194172 & 18696 & $3.6\times 10^{9}$ & 2593 & [here] \\
CS-BLISS-DF grad, group-local & Z ($65$q) & 2134 & - & 8658 & 125.49 & 1.0 & 197116 & 16410 & $3.2\times 10^{9}$ & 2630 & [here] \\
\textbf{CS-BLISS-DF grad, window} & Z ($65$q) & 2134 & - & 8658 & 125.49 & 1.0 & 197116 & 13934 & $\bm{2.7\times 10^{9}}$ & \textbf{1822} & [here] \\
\midrule
\multicolumn{12}{l}{\textit{This work, $\varepsilon=1.6$~mHa, $\aleph=13$, $\beta=15$}} \\
XDF & X & 584 & - & 32149 & 473.14 & 1.6 & 464501 & 32126 & $1.5\times 10^{10}$ & 7131 & [here] \\
XDF BLISS low-rank & X & 611 & - & 33477 & 290.25 & 1.6 & 284952 & 32584 & $9.3\times 10^{9}$ & 7133 & [here] \\
CS-BLISS-DF grad, group-local & Y ($72$q) & 2113 & - & 12400 & 123.61 & 1.6 & 121358 & 18262 & $2.2\times 10^{9}$ & 2482 & [here] \\
CS-BLISS-DF grad, window & Y ($72$q) & 2113 & - & 12400 & 123.61 & 1.6 & 121358 & 17034 & $2.1\times 10^{9}$ & 2058 & [here] \\
CS-BLISS-DF grad, group-local & Z ($65$q) & 2134 & - & 8658 & 125.49 & 1.6 & 123198 & 14582 & $1.8\times 10^{9}$ & 2075 & [here] \\
\textbf{CS-BLISS-DF grad, window} & Z ($65$q) & 2134 & - & 8658 & 125.49 & 1.6 & 123198 & 12876 & $\bm{1.6\times 10^{9}}$ & \textbf{1487} & [here] \\
\midrule
\multicolumn{12}{l}{\textit{Previous work}} \\
XDF, 5N & X & 290 & 57 & - & 472.70 & 1.0 & - & - & $2.1\times 10^{10}$ & 4926 &~\cite{rocca2024reducing} \\
XDF+sym. shift, 5N & X & 290 & 57 & - & 299.40 & 1.0 & - & - & $1.3\times 10^{10}$ & 4924 &~\cite{rocca2024reducing} \\
RCDF, 100 $\sim$1.7N & X & 100 & 58 & - & 284.10 & - & - & - & $4.6\times 10^{10}$ & 18856 &~\cite{oumarou2024accelerating} \\
THC, 320 $\sim$5.5N & X & 320 & - & - & 388.90 & - & - & - & $7.8\times 10^{9}$ & 1434 &~\cite{goings2022reliably} \\
\textbf{SCDF, 5N} & X & 290 & 26 & - & 111.30 & 1.0 & - & - & $\bm{3.8\times 10^{9}}$ & \textbf{2596} &~\cite{rocca2024reducing} \\
\textbf{BLISS-THC} & X & 160 & - & - & 130.90 & 1.6 & - & - & $\bm{1.7\times 10^{9}}$ & \textbf{999} \footref{note_iii} &~\cite{caesura2025faster} \\
DFTHC+BLISS+SA & X & - & - & - & - & - & - & - & $4.9\times 10^{8}$ & 1150 &~\cite{low2025fast} \\
DFTHC+BLISS+SA & X & - & - & - & - & - & - & - & $5.7\times 10^{8}$ & 481 &~\cite{shirobokov2026discoveringformallyverifiedquantum} \\
DFTHC+BLISS+SA+HYB & X & - & - & - & - & - & - & - & $1.9\times 10^{8}$ \footref{note_ii} & 333 &~\cite{shirobokov2026discoveringformallyverifiedquantum} \\
\bottomrule
\end{tabular}
\end{adjustbox}
\footnotetext{\label{note_ii} Taking $1.31\times 10^9 $ T gates and dividing by $7$ to give an approximate cost in Toffoli gates.}
\footnotetext{\label{note_iii} Memory-qubit highwater of an active-volume layout, which uses a comparable number of workspace qubits in addition.}
\caption{Resource estimates for cytochrome P450. Previous results use the $(63e,58o)$ $X$ active space of Cpd~I; the CS-DF rows use contextual subspaces of the $Y$ (76 orbitals) and $Z$ (101 orbitals) spaces, with the number of qubits of the contextual subspace in parentheses. Note the number of qubits for Y \& Z, respectively 72 and 65, differs slightly from the matched-energy slice of Figure~\ref{fig:cs-and-gaps}, since the comparison there matches on CS-HCI energy while here it is CS-CCSD for consistency with the rank reduction step. Both are encoded on $N_{\rm spatial}=65$ spatial orbitals ($130$ system qubits), after removing the spatial orbitals whose two spin orbitals are each fixed by a single-qubit stabilizer. $L$ is the number of outer factors and $M=\sum_\ell\Xi^{(\ell)}$ the number of inner eigenvectors kept; on the contextual rows $M$ is the number of rows the walk reads, $M'=M_0+\tfrac12 M_1$. $\Xi$ is the average inner rank of Rocca \textit{et al.}~\cite{rocca2024reducing}. The number of walk steps is $n_{\mathrm{walk}}=\lceil\pi\lambda/2\varepsilon\rceil$, and the Toffoli total is $n_{\mathrm{walk}}$ times the Toffolis per step, to two significant figures. The rows of this work ([here]) are given at $\varepsilon=1$~mHa with $(\aleph,\beta)=(10,20)$ and at $\varepsilon=1.6$~mHa with $(\aleph,\beta)=(13,15)$. HYB denotes the hybrid mixing of one-hot and binary encodings.}
\label{tab:QPE_results}
\end{table*}

Table~\ref{tab:QPE_results} compares published resource estimates for QPE on cytochrome P450 with contextual subspace double factorization (CS-DF) introduced in this work. Each contextual subspace is taken as the smallest subspace whose CS-CCSD energy lies within $1.6$~mHa of, or below, the CCSD energy of the \mbox{X-space} Hamiltonian with its two-electron integrals truncated to rank $5N_{\rm spatial}$, consistent with Rocca \textit{et al.}~\cite{rocca2024reducing}. This makes the estimates comparable in energy even though the Hilbert spaces differ. The selected subspaces give $E_{\mathrm{CCSD}}^{\mathrm{CS}} - E_{\mathrm{CCSD}}^{5N} = 0.070$~mHa for Y ($72$ qubits) and $-2.000$~mHa for Z ($65$~qubits), the latter lying below the $5N_{\rm spatial}$ reference. For comparison, the factorization errors reported for the previous X-space estimates, measured in the CCSD(T) energy, are $0.069$~mHa (XDF, $5N_{\rm spatial}$), $0.066$~mHa (XDF with symmetry shift), $0.044$~mHa (SCDF)~\cite{rocca2024reducing}, $0.019$~mHa (RCDF)~\cite{oumarou2024accelerating}, $0.10$~mHa (THC)~\cite{goings2022reliably} and $0.25$~mHa (BLISS-THC)~\cite{caesura2025faster}. These are errors of a factorized Hamiltonian relative to the same unfactorized X Hamiltonian, whereas the CS-DF values compare the CCSD energy of a different (contextual) Hamiltonian with that of the truncated X Hamiltonian, so the two sets are not directly equivalent. The QPE accuracy $\varepsilon$ and the precisions $\aleph$ and $\beta$ used for the rows of this work are defined in Section~\ref{sec:comp-details}.

\subsection{Block encoding comparison}\label{sec:CS-block-results}

Looking at the results in Table~\ref{tab:QPE_results},  the main improvement of CS-DF over standard explicit double factorization for the $X$ space is the smaller norm $\lambda$, and therefore the smaller number of walk steps $n_{\mathrm{walk}}$. This is further compounded by the fact that each walk step also has a lower cost. The angle QROM is the largest part of that reduction, where each row stores the angles of the window rather than $N-1$ bonds and the table has $M'$ rows rather than $M$. The same shorter chain applies fewer phase-gradient rotations. The cost of each part of the walk step is given in Section~\ref{sec:CS_YZ_numbers} of the SI.

DFTHC with spectrum amplification (SA)~\cite{low2025fast} still has a lower Toffoli count than the CS-BLISS-DF approach, which is built on double factorization~\cite{von2021quantum, lee2021even}. BLISS-THC~\cite{caesura2025faster} is comparable, although requires an expensive tensor-fitting process that is absent from our CS-BLISS-DF approach. Its estimates target $\varepsilon=1.6$~mHa~\cite[Appendix B]{caesura2025faster}, and at that accuracy and the same precisions (second block of Table~\ref{tab:QPE_results}) the routed Z65 walk needs $1.6\times10^9$ Toffolis against their $1.7\times10^9$. The BLISS-THC $\varepsilon$ covers the total error budget (phase estimation and THC approximation), whereas the $\varepsilon$ used here is what is used in phase estimation and so adds to the error of the contextual subspace, which is chosen with respect to the CCSD energy. This means their $\varepsilon$ is slightly tighter than that for our reported results. The BLISS-THC qubit count is the memory-qubit highwater of an active-volume layout, not the total logical-qubit count used here. 

We note that the DFTHC formulation~\cite[Eq. (23)]{low2025fast} has similar structure that can be expressed within the contextual subspace framework, so the same contextual Hamiltonian can be factorized in this way. Fitting THC integrals is a difficult classical optimization~\cite{lee2021even}, and the structure and sparsity of the contextual one- and two-body terms may make that fit easier to converge. Whether a group-local or windowed Givens chain can be used inside a THC block encoding once the fitted factors are obtained, and whether it combines with SA, is left to future work. We also note that the precisions $\aleph$ and $\beth=\beta$ differ between results. BLISS-THC uses $(\aleph,\beth)=(13,13)$ in the convention of~\cite{caesura2025faster}, where $\beth_{\text{Lee}}=\beth+2$~\cite[Appendix B]{caesura2025faster}, i.e. $\beta=15$ in the convention used here. We therefore report our results both at $\varepsilon=1$~mHa with $(\aleph,\beta)=(10,20)$, the settings that reproduce the XDF rows of Rocca \textit{et al.}~\cite{rocca2024reducing}, and at $\varepsilon=1.6$~mHa with $(\aleph,\beta)=(13,15)$. Finally, we note the batched loading of the Givens angles~\cite[Figure 4]{caesura2025faster} could be used to lower the qubit count further at the cost of a larger active volume.

\section{Discussion}\label{sec:discussion}

The resource reduction techniques studied for fault-tolerant algorithms change how a given Hamiltonian is represented, whereas the CS method reduces the problem itself. The results above show that this reduction holds at the scale of the Cpd~I benchmarks: a \mbox{67-qubit} subspace of the Z-space matches the full \mbox{116-qubit} X-space energy, where the BLISS-shifted Pauli $\ell_1$-norm is lower by a factor of nearly six  as seen in Figure~\ref{fig:fixed-energy}. The spectral half-range, by contrast, is comparable across the three Hamiltonians after shifting at $33$--$39$~Ha, consistent with the shift leaving little beyond the range of the target particle-number sector in each case. Once symmetry shifts are applied, the CS projection therefore does not lower the bound of Equation~\eqref{eq:lambda-bound}; rather, it yields an operator whose normalization lies closer to that bound.

Whether a lower normalization translates into a lower gate count depends on the cost of each query. Relative to SCDF~\cite{rocca2024reducing}, the CS-BLISS-DF normalization is in fact higher, $125.5$~Ha against $111.3$~Ha, so the saving of $1.1\times 10^{9}$ Toffoli gates and $774$ logical qubits comes from the walk step, namely the shorter Givens rotation chains and smaller angle table of Section~\ref{sec:H_sim}. Against \mbox{BLISS-THC}~\cite{caesura2025faster} at matched accuracy and precision, \mbox{CS-BLISS-DF} requires $1.6\times 10^{9}$ Toffoli gates where BLISS-THC requires $1.7\times 10^{9}$; given the differences in how errors are accounted for, we consider the two estimates to be on par. The benefit of CS-BLISS-DF lies instead in the classical preprocessing. Fitting the THC tensors is a difficult and expensive optimization~\cite{lee2021even}, but \mbox{CS-BLISS-DF} matches BLISS-THC levels of resource overhead without it.

The block encodings are compared in detail in Section~\ref{sec:CS-block-results}. In brief, relative to explicit double factorization of the X-space, CS-DF lowers both factors of the cost. Firstly, the smaller $\lambda$ reduces the number of walk steps, and secondly each step is cheaper because the angle QROM stores only the window angles, in $M'$ rather than $M$ rows. The comparison with BLISS-THC is not like-for-like, since its $\varepsilon=1.6$~mHa covers the THC approximation as well as phase estimation, whereas ours is given entirely to phase estimation, and its qubit count is the memory-qubit highwater of an active-volume layout rather than a total logical-qubit count.

DFTHC with spectral amplification~\cite{low2025fast, shirobokov2026discoveringformallyverifiedquantum} retains the lowest overall Toffoli and qubit cost. The CS method is complementary to such encodings, since it acts on the integrals before any factorization and returns a Hamiltonian of the same form, so we expect the resource estimates to fall further when the two are combined. Moreover, should THC be integrated into the CS framework, we expect the block structure that stabilizers impose on the electron repulsion integrals to aid the tensor-fitting step, discussed further in Section~\ref{sec:CS-block-results}, so that the classical overhead of THC is itself reduced. It remains to be shown that the group-local and windowed rotation chains carry over to a THC block encoding and the reduction survives spectral amplification, whose cost depends on $\sqrt{\lambda E_{\rm gap}}$ rather than on $\lambda$ alone, where $E_{\rm gap}$ separates the ground state from a classically-computed lower bound.

Two caveats apply to these results. The CS-DF encoding retains the stabilizer qubits in the system register so that the block structure of the factors survives, meaning the reductions in Table~\ref{tab:QPE_results} come from normalization and data-loading rather than a smaller projected system register; an encoding that realizes both is an open problem. The matched-energy criterion also rests on classical solvers that are themselves approximate, with CS-HCI and CS-CCSD agreeing to within $7.3\kcal$ and only the latter available for the largest Y \& Z subspaces.

Finally, the X-space energy was chosen as the target because published estimates exist there, yet it is not chemically converged. The Y \& Z spaces recover substantially more correlation energy as detailed in Table~\ref{tab:active-spaces}, and at the \mbox{116-qubit} register size of X their contextual subspaces lie below the full X-space energy, shown in Figure~\ref{fig:cs-energy}. This is the regime the CS method is intended to address, in which the orbital space needed for a converged treatment exceeds what can be encoded directly. Future work will integrate the CS method with THC and spectral amplification to continue lowering resource overheads for fault-tolerant algorithms.

\section{Data Availability}

We have provided a public Zenodo repository \cite{csp450zenodo} enclosing molecular integrals for the Hamiltonians \mbox{A -- Z} studied in this work, alongside all the data required to reproduce the figures presented in this manuscript. This includes computed energies from CS-HCI (with and without spin completion) and CS-CCSD, spectral range calculations broken down by particle sector and CS Hamiltonian norm data, with and without BLISS optimization.

\hspace{1em}
\section{AI Statement}
The ideas presented in this work were developed by the authors. Claude Opus 5.5 was used to assist with code development and quantum circuit design, while Fable 5.2 was used for final copy editing. The authors take full responsibility for the content of the manuscript.

\bibliographystyle{apsrev4-2}
\bibliography{main}

\clearpage
\onecolumngrid
\begin{center}
\textbf{\large Supporting Information: Fault-Tolerant Quantum Chemistry in Contextual Subspaces}
\end{center}
\vspace{1em}
\setcounter{section}{0}
\setcounter{figure}{0}
\setcounter{table}{0}
\setcounter{equation}{0}
\renewcommand{\thefigure}{S.\arabic{figure}}
\renewcommand{\theequation}{S.\arabic{equation}}
\renewcommand{\thetable}{S.\arabic{table}}
\renewcommand{\thesection}{S.\Roman{section}}
\renewcommand{\thesubsection}{\Alph{subsection}}
\renewcommand{\theHfigure}{S.\arabic{figure}}
\renewcommand{\theHequation}{S.\arabic{equation}}
\renewcommand{\theHtable}{S.\arabic{table}}

\section{Active spaces} \label{sec:active_spaces}

In Table \ref{tab:active_spaces} we provide the active space information for Compound~I (Cpd~I) intermediate of Cytochrome P450 used in this work. The Atomic Valence Active Space (AVAS) \cite{sayfutyarova2017automated} in \texttt{PySCF} was used to construct larger Y and Z active spaces, while ensuring the X-space orbitals are correctly nested \cite{csp450zenodo}.

\begin{table}[h]
\centering
\begin{tabular}{clcc}
\hline\hline
System & New MO indices ($1$-indexed) & $N_{\text{spatial}}$ & $N_{\text{electron}}$ \\ \hline\hline
A & 108, 109, 110, 111, 112 & 5 & 5 \\ \hline
B & 71, 72, 103 & 8 & 11 \\ \hline
C & 92, 94, 98, 120, 155, 159, 164 & 15 & 17 \\ \hline
D & 65, 84, 85, 88, 119, 132, 157, 163 & 23 & 25 \\ \hline
E & 81, 82, 83, 89, 140, 142, 143, 144 & 31 & 33 \\ \hline
F & 95, 99, 100, 101, 102, 104, 113, 126, 127, 133 & 41 & 45 \\ \hline
G & 53, 130 & 43 & 47 \\ \hline
X & \begin{tabular}[c]{@{}l@{}}41, 42, 43, 44, 75, 86, 93, 106, 145, 146, 177, 180, 205, 231, 241\end{tabular} & 58 & 63 \\ \hline
Y & \begin{tabular}[c]{@{}l@{}}45, 51, 58, 74, 78, 79, 105,  114, 115, 118, 135, 138, 214, 256, 485, 498, 499, 500\end{tabular} & 76 & 77 \\ \hline
Z & \begin{tabular}[c]{@{}l@{}}46, 47, 48, 52, 54, 55, 56, 57, 60, 63, 64, 68, 69, 70, 73, 76, 80, 87, 90, 91, 96, 97, 107, 151, 228\end{tabular} & 101 & 123 \\ \hline\hline
\end{tabular}
\caption{P450 active space information, where the base integrals can be found at \cite{Goings2022zenodo}. The active spaces are nested, each containing all orbitals of the row above, so only the orbitals added at each step are listed; $N_{\text{spatial}}$ and $N_{\text{electron}}$ are the cumulative totals for each space. We utilized the Pipek-Mezey (PM) localized molecular orbitals of the \texttt{oxo} system (\texttt{pm\_localized\_rohf\_ccpvdz\_spin5.chk} \cite{Goings2022zenodo}), not the canonical molecular orbitals. The A--X spaces were introduced in \cite{goings2022reliably}, while the larger Y and Z spaces are introduced in this work and can be access on Zenodo \cite{csp450zenodo}}
\label{tab:active_spaces}
\end{table}

\section{Spin Gaps}\label{sec:spin-gaps}

\begin{figure}
  \centering
  \includegraphics[width=0.5\linewidth]{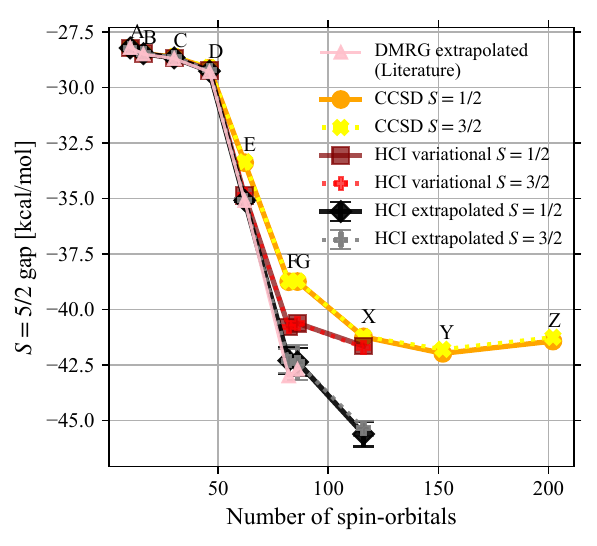}  
  \caption{Doublet ($S=\frac{1}{2}$) and quartet ($S=\frac{3}{2}$) gaps with respect to the sextet ($S=\frac{5}{2}$) spin state of Cpd I. Variational HCI uses $\varepsilon_1=10^{-5}$, while extrapolated values are a weighted linear fit of that energy against a semistochastic PT2 correction at $\varepsilon_2=5\times 10^{-7}$. Literature points are extrapolated DMRG gaps~\cite{goings2022reliably}.}
  \label{fig:pt2-gap}
\end{figure}

The chemically relevant diagnostic on the spaces detailed in Table~\ref{tab:active_spaces} is the spin gap. Figure~\ref{fig:pt2-gap} plots the doublet ($S=\frac{1}{2}$) and quartet ($S=\frac{3}{2}$) gaps with respect to the sextet for each full active space. The doublet and quartet are nearly degenerate throughout and lie below the sextet, which is the ordering obtained by extrapolated DMRG on these active spaces~\cite{goings2022reliably}, and the gap widens as the active space grows. Variational HCI energies are taken at screening threshold $\varepsilon_1=10^{-5}$ for spaces A--X and semistochastic second-order perturbation theory at $\varepsilon_2=5 \times 10^{-7}$ is then extrapolated to vanishing correction by a weighted linear fit of the variational energy against that correction. The weight combines, in quadrature, the stochastic standard error of the correction and a model error equal to its square, which is the leading discrepancy of a linear extrapolation in the Epstein--Nesbet correction. CCSD gaps are additionally given for the larger Y and Z spaces.

\section{Double Factorization block encoding}

In this section we summarise the QPE double factorization technique of Von Burg \textit{et al.} and Lee \textit{et al.} \cite{von2021quantum,lee2021even}. This serves as the reference for the contextual-subspace approach and shows where the two differ.

In chemists' (Mulliken) notation, the (spatial) electron repulsion integrals (ERIs) $(pq|rs)$ in the molecular orbital basis can be arranged as an $N^{2}\times N^{2}$ matrix $V_{pq,rs}$, with the pairs $(pq)$ and $(rs)$ acting as compound row and column indices. A symmetric and positive semidefinite $V_{pq,rs}$ admits a Cholesky decomposition (CD):

\begin{equation}
    \label{eq:Hcd}
    \begin{aligned}
    H_{\mathrm{CD}}
    &=
    \sum_{ij\sigma}\tilde h_{ij}\, a_{i\sigma}^{\dagger}a_{j\sigma}
    +
    \frac{1}{2}\sum_{r} \omega_{r}
    \Big(\sum_{ij\sigma} L^{(r)}_{ij}\, a_{i\sigma}^{\dagger}a_{j\sigma}\Big)^{2}\\
    &=
    \sum_{ij\sigma}\tilde h_{ij}\, a_{i\sigma}^{\dagger}a_{j\sigma}
    +
    \frac{1}{2}\sum_{r} 
    \Big(\sum_{ij\sigma} L^{(r)}_{ij}\, a_{i\sigma}^{\dagger}a_{j\sigma}\Big)^{2}, \qquad \omega_{r} = +1 \; \forall r,
\end{aligned}
\end{equation}
with the exchange contraction absorbed into the one-body integrals,
\begin{equation}
    \tilde h_{ij}=h_{ij}-\frac12\sum_l (il|lj).
\end{equation}
Similarly, for an indefinite ERI tensor an eigendecomposition can be taken:
\begin{equation}
    \label{eq:Hei}
    H_{\mathrm{EI}}
    =
    \sum_{ij\sigma}\tilde h_{ij}\, a_{i\sigma}^{\dagger}a_{j\sigma}
    +
    \frac12\sum_{r}\omega_r
    \Big(\sum_{ij\sigma} L^{(r)}_{ij}\, a_{i\sigma}^{\dagger}a_{j\sigma}\Big)^{2},
    \qquad
    \omega_r\in\{-1,+1\},
\end{equation}
where the eigendecomposition $V_{(ij),(kl)}=\sum_{r}\lambda_r U_{ij}^{(r)}U_{kl}^{(r)}$ of the supermatrix gives $L^{(r)}_{ij}=\sqrt{|\lambda_r|}\,U_{ij}^{(r)}$ and $\omega_r=\operatorname{sign}(\lambda_r)$. In each case $|\omega_r|=1$ and so it does not change how the 1-norm is calculated between the two approaches.

We first focus on how the two-body terms are applied. Each factor is diagonalized,
\begin{equation}
    \label{eq:L_decomp}
    L^{(r)}
    =
    \sum_{k\in[M(r)]}
    \lambda_k^{(r)}\,
    \vec R_k^{(r)}(\vec R_k^{(r)})^{\mathsf T},
    \qquad
    \lVert\vec R_k^{(r)}\rVert_2=1.
\end{equation}
The rotated basis $b_{k\sigma}^{(r)\dagger}=\sum_i R_{k,i}^{(r)}a_{i\sigma}^{\dagger}$ turns the one-body factor into a sum of number operators,
\begin{equation}
    \label{eq:giv}
    \sum_{ij} L^{(r)}_{ij}\, a_{i\sigma}^{\dagger}a_{j\sigma}
    =
    \sum_{k}\lambda_k^{(r)}\, b_{k\sigma}^{(r)\dagger} b_{k\sigma}^{(r)}.
\end{equation}
The Hamiltonian is then \cite[Eq.~9]{von2021quantum}
\begin{equation}
    H_{\mathrm{DF}}
    =
    \sum_{ij\sigma}\tilde h_{ij}\, a_{i\sigma}^{\dagger}a_{j\sigma}
    +
    \frac12\sum_{r}
    \Big(\sum_{k,\sigma}\lambda_k^{(r)}\, b_{k\sigma}^{(r)\dagger} b_{k\sigma}^{(r)}\Big)^{2}.
\end{equation}
The operator inside the square is still a single one-body operator, and the circuit squares it as a whole via qubitization.

Before we decompose the circuit, we first write the number operators as Majoranas. For a spin orbital $p$,
\begin{equation}
    \gamma_{p,0}=a_p+a_p^{\dagger},
    \qquad
    \gamma_{p,1}=-i(a_p-a_p^{\dagger}),
\end{equation}
and~\cite[eq 50]{von2021quantum}:

\begin{subequations}
    \begin{equation}
    a_{p}^{\dagger}a_{p} =  \frac12\bigl(I+i\,\gamma_{p,0}\gamma_{p,1}\bigr), 
    \end{equation}
    \begin{equation}
    a_{p}^{\dagger}a_{q} + a_{q}^{\dagger}a_{p} = \begin{cases}
    I+i\,\gamma_{p,0}\gamma_{p,1} , & p=q \\
    \frac{i}{2}\bigl(\gamma_{p,0}\gamma_{q,1}-\gamma_{p,1}\gamma_{q,0}\bigr), & p\neq q \\
    
    \end{cases}
    \end{equation}
\end{subequations}

\begin{equation}
    \lambda_k\, b_{k\sigma}^{\dagger}b_{k\sigma}
    =
    \frac{\lambda_k}{2}\,I
    +
    \frac{i}{2}\lambda_k\,
    \gamma_{\vec R_k,\sigma,0}\,\gamma_{\vec R_k,\sigma,1},
\end{equation}
with $\gamma_{\vec u,\sigma,x}=\sum_j u_j\gamma_{j,\sigma,x}$. The identity terms are a constant shift (changes the core energy). The operator that remains is \cite[Eqs.~51--52]{von2021quantum}:

\begin{equation} \label{eq:one-L}
\begin{aligned}
\sum_{ij\sigma} L^{(r)}_{ij}\, a_{i\sigma}^{\dagger}a_{j\sigma} = \sum_{i} L_{ii}^{(r)}I + \underbrace{\frac{i}{2} \sum_{ij}\sum_{\sigma} L_{ij}^{(r)} \gamma_{i, \sigma,0} \gamma_{j, \sigma, 1} }_{One_{L}} .
\end{aligned}
\end{equation}

Its norm is the Schatten 1-norm of the factor, $\lVert L\rVert_{\mathrm{SC}}=\sum_k|\lambda_k|$. These constants, together with the constant produced by the Chebyshev step below, are the energy shift of \cite[Eq.~54]{von2021quantum}.

We need to consider the square of equation \ref{eq:one-L}. With $E_{ij}=\sum_{\sigma}a_{i\sigma}^{\dagger}a_{j\sigma}$ and dropping the factor label $(r)$, we have:

\begin{equation} \label{eq:square_maj}
\begin{aligned}
\Big(\sum_{ij} L_{ij} E_{ij}\Big)^{2} &= \big(  \sum_{i } L_{ii}I  + One_{L}\big)^{2} \\
&=  \big(  \sum_{i} L_{ii}I \big)^{2} + 2 \big(  \sum_{i} L_{ii}\big)One_{L} + One_{L}^{2}.
\end{aligned}
\end{equation}
Substituting the Majorana representation into the doubly-factorized Hamiltonian gives \cite[eq 53]{von2021quantum}:

\begin{equation}
\begin{aligned}
    H_{\mathrm{DF}}
    &= \sum_{ij}\tilde h_{ij}E_{ij}
      +\frac12\sum_r\Bigl(\sum_{ij}L^{(r)}_{ij}E_{ij}\Bigr)^2 \\
    &= \Biggl(\sum_i\tilde h_{ii}\Biggr)I+\mathrm{One}_{L^{\tilde h}}
      +\frac12\sum_r\Bigl(\sum_{ij}L^{(r)}_{ij}E_{ij}\Bigr)^2 \\
    &= \Biggl(\sum_i\tilde h_{ii}\Biggr)I+\mathrm{One}_{L^{\tilde h}}
      +\frac12\sum_r\Biggl[
          \Bigl(\sum_i L^{(r)}_{ii}\Bigr)^2 I
          +2\Bigl(\sum_i L^{(r)}_{ii}\Bigr)\mathrm{One}_{L^{(r)}}
          +\mathrm{One}_{L^{(r)}}^2
      \Biggr] \\
    &= \Biggl(\sum_i\tilde h_{ii}
      +\frac12\sum_r\Bigl(\sum_i L^{(r)}_{ii}\Bigr)^2\Biggr)I
      +\underbrace{\mathrm{One}_{L^{\tilde h}}
        +\sum_r\Bigl(\sum_i L^{(r)}_{ii}\Bigr)\mathrm{One}_{L^{(r)}}
      }_{\mathrm{One}_{L^{(-1)}}}
      +\frac12\sum_r\mathrm{One}_{L^{(r)}}^2 \\
    &= \Biggl(\sum_i h_{ii}
      -\frac12\sum_{il}h_{illi}
      +\frac12\sum_{il}h_{llii}\Biggr)I
      +\mathrm{One}_{L^{(-1)}}
      +\frac12\sum_r\mathrm{One}_{L^{(r)}}^2
\end{aligned}
\end{equation}
where $h_{ijkl}\equiv(ij|kl)$ denotes the two-electron integrals, $L^{\tilde h}_{ij}=\tilde h_{ij}$ and
\begin{equation}
\begin{aligned}
    L^{(-1)}_{ij}
    &= L^{\tilde h}_{ij}
      +\sum_r\Bigl(\sum_l L^{(r)}_{ll}\Bigr)L^{(r)}_{ij} \\
    &= \tilde h_{ij}+\sum_l h_{llij}
    \\
    &= h_{ij}-\frac12\sum_l h_{illj}+\sum_l h_{llij}.
\end{aligned}
\end{equation}
One of the key techniques in the Von Burg formalism is to obtain the square of $One_{L^{(r)}}$ by expressing it in terms of a Chebyshev polynomial of the first kind, $T_{2}[x] = 2x^{2}-1$. If we use this identity we see that we need to account for the factor of $2$ and the $-1$ constant:

\begin{equation}
\begin{aligned}
Two_{H} &= \frac{1}{4} \sum_{r} \|L^{(r)} \|_{SC}^{2} \cdot T_{2} \bigg[ \frac{One_{L^{(r)}}}{\|L^{(r)} \|_{SC}} \bigg] \\
&= \frac{1}{4}  \sum_{r} \|L^{(r)} \|_{SC}^{2} \cdot  \bigg[2 \big(\frac{One_{L^{(r)}}}{\|L^{(r)} \|_{SC}} \big)^{2} - 1\bigg] \\
&= \underbrace{\frac{1}{2} \sum_{r} One_{L^{(r)}}^{2}}_{\text{goal}} \underbrace{- \frac{1}{4} \sum_{r}  \|L^{(r)} \|_{SC}^{2}}_{\text{extra constant}}.
\end{aligned}
\end{equation}
This extra constant is accounted for in the constant shift term. Overall, we get \cite[eq 54]{von2021quantum}:

\begin{equation}
\begin{aligned}
H_{DF} = \Bigg( \sum_{i} h_{ii} - \frac{1}{2} \sum_{il} h_{illi} + \frac{1}{2} \sum_{il} h_{llii} \underbrace{+ \frac{1}{4} \sum_{r}  \|L^{(r)} \|_{SC}^{2}}_{\text{cancel extra constant}} \Bigg)I + One_{L^{(-1)}} + Two_{H}.
\end{aligned}
\end{equation}

The block encoding is then achieved by adding the block encodings for $\mathcal{B} \bigg[\frac{One_{L^{(-1)}}}{\|L^{(-1)} \|_{SC}} \bigg]$ and $\mathcal{B} \bigg[\frac{Two_{H}}{\frac{1}{4} \sum_{r}\|L^{(r)} \|_{SC}^{2}} \bigg]$. The full details of all the circuits can be found in \cite[Supplementary Section VII]{von2021quantum}. We summarize the most important pieces here.

The block encoding for the Majorana operator is given by the circuit in  \cite[eq 61]{von2021quantum}. In the restricted formalism, the spin-up and spin-down coefficients are the same and thus  SWAP can be used for the different spins $\sigma$ as per  \cite[eq 66]{von2021quantum}. As $\gamma_{\vec{u},\sigma,0} \gamma_{\vec{u},\sigma,1}$ is unitary, it is trivially its own block encoding.

The block encoding is built in three stages \cite{von2021quantum}. For one eigenvector $\vec{u}$ and one spin, the selected operator is the unitary
\begin{equation}
    \gamma_{\vec u,\sigma,0}\,\gamma_{\vec u,\sigma,1}
    =
    U^{\dagger}\bigl(\gamma_{0,\sigma,0}\gamma_{0,\sigma,1}\bigr)U.
\end{equation}
The centre is the Clifford $\gamma_{0,0}\gamma_{0,1}=iZ_0$, so each product carries the factor $i$ of Eq.~\eqref{eq:one-L} and $i\gamma_{\vec u,\sigma,0}\gamma_{\vec u,\sigma,1}=-U^{\dagger}Z_0U$ is a Hermitian unitary \cite[Eq.~67]{von2021quantum}. The basis change $U$ is the chain of adjacent Givens rotations in \cite[Eq.~61]{von2021quantum}. The spin-up and spin-down eigenvectors are the same, so one chain is reused for the other spin by the controlled swaps of \cite[Eq.~66]{von2021quantum}.

The operator $\mathrm{One}_{L}$ is the linear combination of these products over eigenvectors and spins \cite[Eqs.~52 and~67]{von2021quantum} (Eq.~67 there omits the factor $i$ that appears in Eq.~52):

\begin{equation}
    \mathrm{One}_{L} = \frac{1}{2} \sum_{k \in K} \lambda_{k} \sum_{\sigma} i\gamma_{\vec{R}_{k},\sigma, 0} \gamma_{\vec{R}_{k},\sigma, 1}\;, \quad L= \sum_{k \in K}  \lambda_{k} \vec{R}_{k} \vec{R}_{k}^{\dagger}.
\end{equation}

The state that supplies the coefficients is \cite[Eq.~68]{von2021quantum}
\begin{equation}
    \label{eq:lambda_state}
    \ket{\vec{\lambda}}
    =
    \sum_{k}
    \sqrt{\frac{|\lambda_k|}{\|L \|_{SC}}}\,
    \lvert k\rangle\otimes\lvert\operatorname{sign}\lambda_k\rangle,
\end{equation}
together with a Hadamard on the spin qubit. A $Z$ on the sign qubit equals $\operatorname{sign}(\lambda_k)$ \cite[Eq.~29]{von2021quantum}. The select unitary is \cite[Eq.~69]{von2021quantum}
\begin{equation}
    Z \otimes \sum_{k,\sigma}
    \lvert k\rangle\langle k\rvert
    \otimes
    \lvert\sigma\rangle\langle\sigma\rvert
    \otimes
    i\gamma_{\vec R_k,\sigma,0}\,\gamma_{\vec R_k,\sigma,1},
\end{equation}
and the block encoding of one factor is the prepare-select--unprepare circuit of \cite[Eq.~70]{von2021quantum}. This is the whole circuit for any one-body term $\mathrm{One}_{L}$. 

To realize this circuit, Givens rotations are used to implement $\gamma_{\vec R_k,\sigma,0}\,\gamma_{\vec R_k,\sigma,1}$. The angles required are loaded by a QROM. The index $p$ labels a bond in the orbital chain, and $\tilde\theta_{\vec R_k,p}$ is its $\beta$-bit approximation. For a single factor,
\begin{equation}
    D_p\,\lvert k\rangle\lvert z\rangle
    =
    \lvert k\rangle\lvert z\oplus\tilde\theta_{\vec R_k,p}\rangle.
\end{equation}
A second call erases the register. Table~XXIV of \cite{von2021quantum} is the cost of block-encoding a one-electron operator to accuracy $\epsilon$.

The two-electron operator is the linear combination \cite[Eq.~77]{von2021quantum}
\begin{equation}
    \mathrm{Two}_{H}
    =
    \frac{1}{4}\sum_{r} \|L^{(r)}\|_{SC}^{2}\,
    T_2\!\left[\frac{\mathrm{One}_{L^{(r)}}}{\|L^{(r)} \|_{SC}}\right],
    \qquad
    \vec\Lambda_{\mathrm{SH}}
    =
    \bigl(s_1^{2},\ldots,s_R^{2}\bigr)^{\mathsf T},
    \qquad
    s_r\equiv\lVert L^{(r)}\rVert_{\mathrm{SC}}.
\end{equation}
Qubitization obtains $T_2$ by applying the block encoding twice with a reflection in between \cite[Eq.~79]{von2021quantum}. The sum over $r$ is the outer prepare and select of \cite[Eq.~78]{von2021quantum}, and the inner combination over eigenvectors is \cite[Eq.~80]{von2021quantum}. The rotations now depend on both $r$ and $k$, and are applied as in \cite[Eq.~81]{von2021quantum}. The angle lookup becomes
\begin{equation}
    DD_p\,\lvert r\rangle\lvert k\rangle\lvert z\rangle
    =
    \lvert r\rangle\lvert k\rangle
    \lvert z\oplus\tilde\theta_{\vec R_k^{(r)},p}\rangle,
\end{equation}
with the implementation given in \cite[Section~VII.B.2]{von2021quantum}.

The same indexing applies to the coefficient state. Conditioned on $r$, the inner prepare loads $\lvert\vec\lambda^{(r)}\rangle$. The joint state is \cite[Eqs.~82 and~83]{von2021quantum}. The reflection required for qubitization acts on the state that was prepared conditionally on $r$; however this is difficult to apply. This difficulty is avoided by building the $M=\sum_r M(r)$ amplitudes with the sparse lookup of \cite[Lemma~7]{von2021quantum} inside the state preparation of \cite[Lemma~5]{von2021quantum}. Table~XXV of \cite{von2021quantum} is the cost of block-encoding a two-electron operator $\mathcal B\big[\mathrm{Two}_{H}/\bigl(\frac14\lVert\vec\Lambda_{\mathrm{SH}}\rVert_1\bigr)\big]$ to accuracy $\epsilon$.

In words we summarise the block encoding of the two body term as:

\begin{enumerate}
    \item Prepare the factor register for the coefficient vector $\vec\Lambda_{\mathrm{SH}}=(\lVert L^{(1)}\rVert_{\mathrm{SC}}^{2},\ldots,\lVert L^{(R)}\rVert_{\mathrm{SC}}^{2})$. The amplitudes are $\sqrt{\lVert L^{(r)}\rVert_{\mathrm{SC}}^{2}/\lVert\vec\Lambda_{\mathrm{SH}}\rVert_1}$, so they are proportional to $\lVert L^{(r)}\rVert_{\mathrm{SC}}$ and the probabilities are proportional to $\lVert L^{(r)}\rVert_{\mathrm{SC}}^{2}$.
    \item Conditioned on $r$, prepare the eigenvector register and the sign qubit in the state of \cite[Eq.~68]{von2021quantum}, and prepare the spin qubit with a Hadamard. The eigenvector register and the sign qubit are loaded by a multiplexed sparse data lookup; the spin qubit is not, because both spins use the same angles. The lookup prepares every $r$ in the same ancilla basis, so the reflection in step 10 acts on a fixed $\lvert 0\rangle$ subspace.
    \item Load the angle row of $(r,k)$. For each $p=0,\ldots,N-2$, the lookup $DD_p$ reads $(r,k)$ and writes the $\beta$-bit approximation $\tilde{\theta}_{\vec{R}_{k}^{(r)},p}$ of the nearest-neighbour rotation on orbitals $p$ and $p+1$ \cite[Eq.~55]{von2021quantum}.
    \item Apply the Givens chain from orbital $0$ across all $N$ orbitals, for both Majorana types.
    \item Apply the centre $iZ_0$.
    \item Invert the Givens chain
    \item If the spin qubit is $\lvert1\rangle$, wrap steps 4-6 by the spin swaps of \cite[Eq.~66]{von2021quantum}.
    \item Erase the angle row by a second call to $DD_p$.
    \item Unprepare the eigenvector, sign, and spin registers. The block controlled on $r$ is $\mathcal B[\mathrm{One}_{L^{(r)}}/\lVert L^{(r)}\rVert_{\mathrm{SC}}]$.
    \item Reflect on those ancillas and apply the adjoint of steps 2-9 (equal to steps 2-9 themselves, since the block encoding is Hermitian). This is Eq.~(79) and replaces $\mathcal B[\mathrm{One}_{L^{(r)}}/\lVert L^{(r)}\rVert_{\mathrm{SC}}]$ by $\mathcal{B}\bigg[ T_{2}\big[\mathrm{One}_{L^{(r)}}/\lVert L^{(r)}\rVert_{\mathrm{SC}}\big] \bigg]$.
    \item Unprepare the factor register. The top-left block is $\mathcal B\big[\mathrm{Two}_{H}/\bigl(\frac14\lVert\vec\Lambda_{\mathrm{SH}}\rVert_1\bigr)\big]$, Eq.~(78).
\end{enumerate}

To achieve the full block encoding the final step is to add the two block encodings by a linear combination of unitaries, with weights proportional to their norms:
\begin{equation}
    \lambda
    =
    \lVert L^{(-1)}\rVert_{\mathrm{SC}}
    +
    \frac14\sum_r\lVert L^{(r)}\rVert_{\mathrm{SC}}^{2},
\end{equation}
and the result is $\mathcal{B}\big[(H_{DF}-c_0 I)/\lambda\big]$, where $c_0$ is the constant in the bracket above, which is added back classically. In the DF approach of Lee \textit{el al.} \cite{lee2021even}, the one-body term is included in the two body circuit (rather than an addition of two block encodings).

\clearpage
\section{Contextual subspace block encoding}
\label{sec:cs-df}
In this section we modify the block encoding of the previous section to account for the contextual subspace. The main difference is after removing every two-body integral whose term does not commute with the stabilizers, the ERI supermatrix $V_{(pq),(rs)}$ becomes block diagonal (after a re-indexing of modes that groups the orbital pairs $(pq)$ by syndrome), so each block can be factorized separately. Every resulting factor $L^{(r)}$ then has one of two shapes on the orbital groups. Either block diagonal (type 0) or block off-diagonal between matched pairs of groups (type 1). The one-body terms that survive are block diagonal over the same groups. This structure lowers the cost of the select part of the block encoding, at the price of a selected centre. If the stabilizers are not spin symmetric, a small register of stabilizer flag qubits are needed. Clifford parity ladders write the flags, and they are included in the walk reflection. This removes from the encoded block every term that changes the stabilizer sector, without measurement or post-selection (keeping the problem in the correct subspace). A gauge freedom within each block can also be used to lower the one-norm. We give the full details in the following subsections.

\subsection{Selection rules in the contextual subspace}
\label{sec:cs-survive}

The contextual subspace in this work we take to be the joint eigenspace of a set of commuting pure-$Z$ stabilizers $\{S_i \,| i=1,\dots,|\mathcal{S}|\}$ with eigenvalues $\nu_i=\pm1$. Its projector is
\begin{equation}
    \Pi=\prod_{i=1}^{|\mathcal{S}|}\frac12\bigl(1+\nu_i S_i\bigr).
\end{equation}
A Pauli string $\mathcal P$ that anticommutes with some $S_i$ satisfies $\Pi\mathcal P\Pi=0$ and is removed; a string that commutes with every $S_i$ is kept. To each spin orbital $P$ we assign a \emph{colour} $c_P\in\{0,1\}^{|\mathcal{S}|}$, where the $i$-th element $c_{P,i}$ of this bit vector is $1$ when $S_{i}$ has a Pauli $Z$ on qubit $P$ and $0$ otherwise. We can write these for each qubit:
\begin{equation}
\begin{array}{c|ccccc}
    & S_{1} & \dots & S_{i} & \dots & S_{|\mathcal{S}|} \\
    \hline
    c_{0} & c_{0,1} & \dots & c_{0,i} & \dots & c_{0,|\mathcal{S}|} \\
    \vdots & \vdots & \ddots & \vdots & \ddots & \vdots \\
    c_{P} & c_{P,1} & \dots & c_{P,i} & \dots & c_{P,|\mathcal{S}|} \\
    \vdots & \vdots & \ddots & \vdots & \ddots & \vdots \\
    c_{2N_{s}-1} & c_{2N_{s}-1,1} & \dots & c_{2N_{s}-1,i} & \dots & c_{2N_{s}-1,|\mathcal{S}|}
\end{array}
\qquad c_{P,i}\in\{0,1\}
\end{equation}
To each pair of indices we assign the \emph{syndrome}, the bitwise sum of the two rows:
\begin{equation}
    s(P,Q)=c_P\oplus c_Q ,
    \qquad
    s_{i}(P,Q)=c_{P,i}\oplus c_{Q,i}\quad\text{for every } i ,
\end{equation}
so that $s_i(P,Q)=1$ exactly when $S_i$ anticommutes with the hop $a_P^{\dagger}a_Q$.

Under the Jordan--Wigner transformation, every Pauli string in the expansion of $a_P^{\dagger}a_Q a_R^{\dagger}a_S$ carries an $X$ or $Y$ on exactly the qubits whose index occurs an odd number of times, and $I$ or $Z$ elsewhere. The $Z$ factors, including the Jordan--Wigner strings, commute with every stabilizer. All strings in the expansion therefore share the same commutation relations with the $S_i$, fixed by the total syndrome $s(P,Q)\oplus s(R,S)$, and each fermionic term is kept or removed as a whole:
\begin{subequations}
    \begin{equation}\label{eq:one-body-rule}
        h_{PQ}\ \text{is kept}
    \iff s(P,Q)= (0,0,\ldots,0) = \{0\}^{|\mathcal{S}|}, 
    \end{equation}
    \begin{equation} \label{eq:two-body-rule}
        (PQ|RS)\ \text{is kept}
    \iff s(P,Q)=s(R,S) \iff s(P,Q)\oplus s(R,S) = (0,0,\ldots,0) = \{0\}^{|\mathcal{S}|}.
    \end{equation}
\end{subequations}
A hop with nonzero syndrome is removed, but a product of two hops with equal syndromes is kept, because each stabilizer is anticommuted an even number of times. For the single stabilizer $S=Z_0Z_3$ on four qubits the colours are $\begin{pmatrix} c_{0,0} & c_{1,0} & c_{2,0} & c_{3,0} \end{pmatrix}^{T}=\begin{pmatrix} 1 & 0 & 0 & 1 \end{pmatrix}^{T}$. Since $s(0,2)=s(3,1)=1$, both $a_0^{\dagger}a_2$ and $a_3^{\dagger}a_1$ are removed, while $a_0^{\dagger}a_2a_3^{\dagger}a_1$ has total syndrome $1\oplus1=0$ and is kept.

The restricted formulation stores integrals $(pq|rs)$ on spatial orbitals. Each spatial integral enters four spin sectors, $\alpha\alpha\alpha\alpha$, $\beta\beta\beta\beta$, $\alpha\alpha\beta\beta$ and $\beta\beta\alpha\alpha$, whose syndromes differ in general. A spatial integral is kept when it passes Eq.~\eqref{eq:two-body-rule} in at least one sector. If the stabilizers are spin symmetric up to a global offset,
\begin{equation}
    \label{eq:spin-symmetric}
    c_{p\beta}=c_{p\alpha}\oplus\delta\quad\text{for all }p,
\end{equation}
with $\delta$ independent of $p$, then $s(p\alpha,q\alpha)=s(p\beta,q\beta)$ for every pair, all four sectors agree, and the spatial problem inherits every property of the spin-orbital one. When Eq.~\eqref{eq:spin-symmetric} fails, a kept spatial integral may fail the test in some of its sectors.

Consider the graph whose vertices are the spatial orbitals, with an edge $p$-$q$ whenever the hop $a_{p\sigma}^{\dagger}a_{q\sigma}$ is kept for at least one spin $\sigma$. Its connected components are the \emph{orbital groups} $\mathcal G_1,\ldots,\mathcal G_G$. We order the Jordan--Wigner qubits so that each group occupies a contiguous block, and call the first orbital of group $g$ its \emph{anchor} $\alpha_g$. This is a classical relabelling. The modified one-body matrix $\tilde h$ has no entries between groups. Its bare part $h_{ij}$ requires $s(i,j)=0$, and its corrections obey the same constraint:
\begin{enumerate}
    \item $(il|lj)$ requires $s(i,l)=s(l,j)$, and the sum of the two gives
          $s(i,j)=0$;
    \item $(ij|ll)$ requires $s(i,j)=s(l,l)=0$.
\end{enumerate}
In each case $i$ and $j$ are joined by a kept hop for some spin and so lie in
the same group. This argument uses the same-spin sectors. When Eq.~\eqref{eq:spin-symmetric} fails, a spatial exchange integral $(il|lj)$ can also be kept through a mixed-spin sector, where the condition is $s(i\alpha,l\alpha)=s(l\beta,j\beta)$, and this does not by itself force $s(i,j)=0$. In that case we check numerically, for each stabilizer set, that $\tilde h$ and $L^{(-1)}$ have no entries between groups.

\subsection{Block structure and factor shapes}
\label{sec:cs-blocks}

Consider fixing a spin-orbital pair $(PQ)$ and asking which pairs $(RS)$ survive with it. The syndrome $s(P,Q)$ is a bit vector with one bit per stabilizer, and $s_i(P,Q)=1$ exactly when $S_i$ anticommutes with the hop $a_P^\dagger a_Q$. The product $a_P^\dagger a_Q\,a_R^\dagger a_S$ commutes with $S_i$ when the two hops agree on it, where it either both commute with $S_i$, or both anticommute with it and the two signs cancel. Requiring this for every stabilizer is Eq.~\eqref{eq:two-body-rule},
\begin{equation}
    s_i(P,Q)=s_i(R,S)\ \ \text{for every } i
    \quad\Longleftrightarrow\quad
    s(P,Q)=s(R,S).
\end{equation}
The two hops may therefore anticommute with some stabilizers and commute with others, provided they do so together. For example, with two stabilizers and $s(P,Q)=(1,0)$, the hop $a_P^\dagger a_Q$ anticommutes with $S_1$ only, and
\begin{center}
\begin{tabular}{cccc}
\hline
$s(R,S)$ & against $S_1$ & against $S_2$ & $(PQ|RS)$ \\
\hline
$(1,0)$ & both anticommute & both commute & kept \\
$(1,1)$ & both anticommute & only $a_R^\dagger a_S$ anticommutes & removed \\
$(0,0)$ & only $a_P^\dagger a_Q$ anticommutes & both commute & removed \\
\hline
\end{tabular}
\end{center}
With a single stabilizer the syndrome is one bit, and the rule reduces to $s(P,Q)=s(R,S)\in\{0,1\}$. Each row $(PQ)$ of the supermatrix $V_{(PQ),(RS)}=(PQ|RS)$ therefore couples only to the columns of its own syndrome. Equal syndrome is an equivalence relation on the pairs, and ordering the rows and columns by syndrome class gives

\begin{equation}
   \Phi_{\mathrm{spin}}(V)=\begin{pmatrix}
   V_{s_1}&0&\cdots\\
   0&V_{s_2}&\cdots\\
   \vdots&\vdots&\ddots
   \end{pmatrix},
\end{equation}
with one block per syndrome. Every entry between blocks is removed and every entry inside a block is kept.

In the spatial basis a pair $(pq)$ carries one syndrome in each spin sector, so a row can couple to columns of several syndromes. The union over spin sectors is not an equivalence relation, so the spatial blocks are not syndrome classes. We instead form the graph whose vertices are the spatial pairs $(pq)$ and whose edges are the kept entries, and take its connected components $C_1,\ldots,C_{n_C}$. Ordering the pairs by component gives
\begin{equation}
   \label{eq:phi-cs}
   \Phi(V)=\begin{pmatrix}
   V_{C_1}&0&\cdots\\
   0&V_{C_2}&\cdots\\
   \vdots&\vdots&\ddots
   \end{pmatrix}.
\end{equation}
No kept entry lies between components. Inside a component, entries that fail in all four spin sectors are still set to zero, so $V_{C_k}$ is not in general a principal submatrix of $V$. Under Eq.~\eqref{eq:spin-symmetric} no such entries exist and each $C_k$ is a single syndrome class. The reordering is a permutation of the pair index and leaves the spectrum of the masked supermatrix, and hence its normalization, unchanged. The components $C_k$ partition pairs while the groups $\mathcal G_g$ partition orbitals; the two are different partitions.

Diagonalizing $\Phi(V)$ amounts to diagonalizing each block separately.
Splitting the eigenvalues $w_i$ of $V_{C_k}$ by sign,
\begin{equation}
    \label{eq:block-factor}
    V_{C_k}
    = \sum_{w_i>0} w_i\, u_i u_i^{\mathsf T}
    + \sum_{w_i<0} w_i\, u_i u_i^{\mathsf T}
    = L_{+}^{(k)} L_{+}^{(k)\mathsf T} - L_{-}^{(k)} L_{-}^{(k)\mathsf T},
    \qquad
    L_{\pm}^{(k)} = U_{\pm}\,|W_{\pm}|^{1/2},
\end{equation}
where $U_\pm$ collects the eigenvectors and $W_\pm$ the eigenvalues of each sign. When $V_{C_k}$ is positive semidefinite, as every spin-orbital block is, $L_-^{(k)}$ is empty. Assembling the blocks in the same pair order,
\begin{equation}
    L_{\pm}=\operatorname{diag}\bigl(L_{\pm}^{(1)},\ldots,L_{\pm}^{(n_C)}\bigr),
    \qquad
    \Phi(V)= L_{+}L_{+}^{\mathsf T} - L_{-}L_{-}^{\mathsf T}.
\end{equation}
The factor index $r$ runs over all columns of all $L_\pm^{(k)}$, and $\omega_r=\pm1$ records which of the two the column came from. Each column, reshaped into an orbital matrix $L^{(r)}$, is supported on the pairs of a single component: $L^{(r)}_{pq}\neq0$ only if $(pq)\in C_k$.

The shape of each factor follows from the colours of the orbitals it couples. We assume two things: the pairs of a component share one syndrome $s$, and each orbital group is a single colour class. Both hold in the spin-orbital basis, and in the spatial basis under Eq.~\eqref{eq:spin-symmetric}. The second holds because a hop is kept exactly when its syndrome is zero, that is, when its two orbitals have the same colour; the kept hops therefore join every pair of equal colour and no pair of different colour.

Every nonzero entry $L^{(r)}_{pq}$ of a factor has $c_p\oplus c_q=s$. If $s=0$, then $c_p=c_q$, so $p$ and $q$ lie in the same group. If $s\neq0$, then $c_q=c_p\oplus s\neq c_p$, so $p$ and $q$ lie in different groups. Each factor therefore has one of two shapes:
\begin{itemize}
    \item \emph{Type 0} ($s=0$). Every entry lies inside a group, so the factor is block diagonal in the groups,
    \begin{equation}
        \label{eq:type0}
        L^{(r)}=\bigoplus_g L^{(r)}_{gg},
    \end{equation}
    and each eigenvector $\vec R_k^{(r)}$ of $L^{(r)}$, with eigenvalue $\lambda_k^{(r)}$, lies in a single group $\mathcal G_{g(k)}$.
    \item \emph{Type 1} ($s\neq0$). Every entry joins a group of colour $c_g$ to the group of colour $c_g\oplus s$. This partner is unique, it differs from $g$ because $s\neq0$, and its own partner is $g$ because $(c_g\oplus s)\oplus s=c_g$. The groups that the factor couples therefore form a matching\footnote{In graph theory, a matching is a collection of edges that do not share any vertices.}: they split into disjoint pairs $\{g,g'\}$, with no group in more than one pair. On the orbitals of one pair, ordered with $\mathcal G_g$ first, the diagonal blocks vanish and
    \begin{equation}
        \label{eq:type1}
        L^{(r)}\big|_{\mathcal G_g\cup\mathcal G_{g'}}
        =
        \begin{pmatrix} 0 & X \\ X^{\mathsf T} & 0 \end{pmatrix},
        \qquad
        X=\sum_i\rho_i\,\vec a_i\vec b_i^{\mathsf T},
    \end{equation}
    with singular values $\rho_i>0$, $\vec a_i$ supported on $\mathcal G_g$ and $\vec b_i$ on $\mathcal G_{g'}$. Since $X^{\mathsf T}=\sum_i\rho_i\,\vec b_i\vec a_i^{\mathsf T}$ has the same singular vectors with their roles exchanged, a single rotation, taking the orbitals of $\mathcal G_g$ to the $\vec a_i$ and those of $\mathcal G_{g'}$ to the $\vec b_i$, brings both off-diagonal blocks to diagonal form at once. This leaves $\rho_i\sigma_x=\left(\begin{smallmatrix}0&\rho_i\\\rho_i&0\end{smallmatrix}\right)$ in each plane $(\vec a_i,\vec b_i)$. The fixed rotation $\mathrm{Had}=(\sigma_x+\sigma_z)/\sqrt2$, the same in every plane, then gives $\mathrm{Had}\,(\rho_i\sigma_x)\,\mathrm{Had}=\rho_i\sigma_z=\mathrm{diag}(\rho_i,-\rho_i)$. The eigenvalues are therefore $\pm\rho_i$, and the eigenvectors are $(\vec a_i\pm\vec b_i)/\sqrt2$, the columns of $\mathrm{Had}$ in each plane. Each singular value contributes $2\rho_i$ to the Schatten 1-norm, and the two eigenvectors of a pair differ only by the sign of $\vec b_i$, which is why one data row serves both (Section~\ref{sec:type_1_detailed}). Since the diagonal blocks vanish, $\operatorname{Tr}L^{(r)}=0$, and type-1 factors do not contribute to the one-body correction. With more than one stabilizer a type-1 factor may couple several pairs of groups at once; it is then a direct sum of blocks of the form of Eq.~\eqref{eq:type1}, one per matched pair, and is block off-diagonal in the sense that every diagonal group block vanishes.
\end{itemize}
No factor mixes the two shapes, because an entry of $V$ joining a zero-syndrome pair to a nonzero-syndrome pair is removed by Eq.~\eqref{eq:two-body-rule}. Table~\ref{tab:survival} summarizes the cases. When Eq.~\eqref{eq:spin-symmetric} does not hold, neither assumption is guaranteed in the spatial basis, and we verify both shapes and the matching property numerically for each stabilizer set.

\begin{table}[t]
\centering
\begin{tabular}{ccll}
\hline
$s(P,Q)$ & $s(R,S)$ & Kept & Reason \\
\hline
$0$ & $0$ & yes & neither hop anticommutes with a stabilizer \\
$s\neq0$ & $s$ & yes & both hops anticommute with the same stabilizers \\
$s$ & $s'\neq s$ & no & some stabilizer anticommutes with one hop but not the other \\
\hline
\end{tabular}
\caption{Survival of a two-body term $(PQ|RS)$ by syndrome.}
\label{tab:survival}
\end{table}

Next, we take $E_{pq}=\sum_\sigma a_{p\sigma}^{\dagger}a_{q\sigma}$ and $V_{ij,kl}=\sum_r\omega_r L^{(r)}_{ij}L^{(r)}_{kl}$ and write the contextual (unprojected) Hamiltonian as:
\begin{equation}
\label{eq:hcs1}
\begin{aligned}
    H_{\mathrm{CS}}' &= \sum_{ij\sigma}\tilde h_{ij}\, a_{i\sigma}^{\dagger}a_{j\sigma}
    +\frac12\sum_{r}\omega_r
    \Big(\sum_{pq} L^{(r)}_{pq}\, E_{pq}\Big)^{2} \\
    &= \sum_{ij\sigma}\tilde h_{ij}\, a_{i\sigma}^{\dagger}a_{j\sigma}
    + \underbrace{\frac12\sum_{t\in T_0}\omega_t
    \bigg(\sum_{g}\sum_{p,q\in\mathcal G_g} L^{(t)}_{pq}\, E_{pq}\bigg)^{2}}_{\text{type 0}} \\
    &\qquad
    + \underbrace{\frac12\sum_{t\in T_1}\omega_t
    \bigg(
    \sum_{g<g'}
    \sum_{\substack{p\in\mathcal G_g\\ q\in\mathcal G_{g'}}}
    L^{(t)}_{pq}\bigl(E_{pq}+E_{qp}\bigr)
    \bigg)^{2}}_{\text{type 1}},
\end{aligned}
\end{equation}
where $T_0$ and $T_1$ are the sets of type-0 and type-1 factors. The square is taken after the sum over groups. Because $E_{pq}$ sums over both spins, each square generates all four spin sectors of every entry it contains. When Eq.~\eqref{eq:spin-symmetric} fails, some of these terms anticommute with a stabilizer and map the contextual subspace out of itself. Then $H'_{\mathrm{CS}}$ does not commute with the $S_i$, unlike the particle number, so preparing the system register inside the subspace is not enough. This is because the walk on $H'_{\mathrm{CS}}$ leaves the subspace, and phase estimation returns eigenvalues of $H'_{\mathrm{CS}}$ rather than of $\Pi H\Pi$. These terms vanish under projection, $\Pi H'_{\mathrm{CS}}\Pi=\Pi H\Pi$, but they still enter the normalization. When Eq.~\eqref{eq:spin-symmetric} holds no such terms exist, $H'_{\mathrm{CS}}$ commutes with every $S_i$, and the walk preserves the subspace. To treat the former case, the block encoding is wrapped by the stabilizer projection of Section~\ref{sec:cs-projection}, which encodes $\Pi H'_{\mathrm{CS}}\Pi$ with one flag qubit, written by Clifford parity ladders, for each stabilizer that does not already commute with $H'_{\mathrm{CS}}$. This is only needed in the spatial encoding (if the spin-integrals were used this issue does not arise).

Next, we utilize the notation of Von Burg \textit{et al.} (equation  \ref{eq:square_maj}) to rewrite the contextual Hamiltonian as:
\begin{equation}
\label{eq:hcs}
\begin{aligned}
    H_{\mathrm{CS}}'
    &= \sum_{ij}\tilde h_{ij}E_{ij}
      +\frac12\sum_{r}\omega_r
      \Big(\sum_{ij}L^{(r)}_{ij}E_{ij}\Big)^{2} \\
    &= \Biggl(\sum_{i}\tilde h_{ii}\Biggr)I+\mathrm{One}_{L^{\tilde h}}
      +\underbrace{\frac12\sum_{t\in T_0}\omega_t
        \bigg(\sum_{g}\sum_{p,q\in\mathcal G_g}L^{(t)}_{pq}\,E_{pq}\bigg)^{2}
      }_{\text{type 0}}
      +\underbrace{\frac12\sum_{t\in T_1}\omega_t
        \bigg(
        \sum_{g<g'}
        \sum_{\substack{p\in\mathcal G_g\\ q\in\mathcal G_{g'}}}
        L^{(t)}_{pq}\bigl(E_{pq}+E_{qp}\bigr)
        \bigg)^{2}
      }_{\text{type 1}} \\
    &= \Biggl(\sum_{i}\tilde h_{ii}\Biggr)I+\mathrm{One}_{L^{\tilde h}}
      +\underbrace{\frac12\sum_{t\in T_0}\omega_t\Biggl[
          \Big(\sum_{p}L^{(t)}_{pp}\Big)^{2}I
          +2\Big(\sum_{p}L^{(t)}_{pp}\Big)\mathrm{One}_{L^{(t)}}
          +\mathrm{One}_{L^{(t)}}^{2}
      \Biggr]}_{\text{type 0}}
      +\underbrace{\frac12\sum_{t\in T_1}\omega_t\,
          \mathrm{One}_{L^{(t)}}^{2}}_{\text{type 1}} \\
    &= \Biggl(
        \sum_{i}\tilde h_{ii}
        +\frac12\sum_{t\in T_0}\omega_t\Big(\sum_{p}L^{(t)}_{pp}\Big)^{2}
      \Biggr)I
      +\underbrace{
        \mathrm{One}_{L^{\tilde h}}
        +\sum_{t\in T_0}\omega_t\Big(\sum_{p}L^{(t)}_{pp}\Big)\mathrm{One}_{L^{(t)}}
      }_{\mathrm{One}_{L^{(-1)}}}
      +\frac12\sum_{t\in T_0}\omega_t\mathrm{One}_{L^{(t)}}^{2}
      +\frac12\sum_{t\in T_1}\omega_t\mathrm{One}_{L^{(t)}}^{2} \\
    &= \Biggl(
        \sum_{i}h_{ii}
        -\frac12\sum_{il}V_{il,li}
        +\frac12\sum_{il}V_{ii,ll}
      \Biggr)I
      +\mathrm{One}_{L^{(-1)}}
      +\frac12\sum_{t\in T_0}\omega_t\mathrm{One}_{L^{(t)}}^{2}
      +\frac12\sum_{t\in T_1}\omega_t\mathrm{One}_{L^{(t)}}^{2}
\end{aligned}
\end{equation}
where $E_{ij}=\sum_{\sigma}a_{i\sigma}^{\dagger}a_{j\sigma}$, $L^{\tilde h}_{ij}=\tilde h_{ij}$, and $\sum_p L^{(t)}_{pp}=0$ for every $t\in T_1$. The collected one-body matrix is type 0,
\begin{equation}
\begin{aligned}
    L^{(-1)}_{ij}
    &= L^{\tilde h}_{ij}
      +\sum_{t\in T_0}\omega_t\Big(\sum_{p}L^{(t)}_{pp}\Big)L^{(t)}_{ij}
    \\
    &= \tilde h_{ij}+\sum_{l}V_{ll,ij}
     = h_{ij}-\frac12\sum_{l}V_{il,lj}+\sum_{l}V_{ll,ij}.
\end{aligned}
\end{equation}

\begin{equation} \label{eq:HcsPrime}
\begin{aligned}
H_{\mathrm{CS}}'
&= \Bigg(
\sum_{i}\tilde h_{ii}
+\frac12\sum_{t\in T_0}\omega_t\Big(\sum_{p}L^{(t)}_{pp}\Big)^{2}
\underbrace{+\frac14\sum_{t\in T_0\cup T_1}
\omega_t\,\|L^{(t)}\|_{\mathrm{SC}}^{2}}_{\text{cancel extra constant}}
\Bigg)I
+\mathrm{One}_{L^{(-1)}}
+\mathrm{Two}_{H_{\mathrm{CS}}},
\end{aligned}
\end{equation}
with
\begin{equation}
    \mathrm{Two}_{H_{\mathrm{CS}}}
    =
    \frac14\sum_{t\in T_0\cup T_1}\omega_t\,\|L^{(t)}\|_{\mathrm{SC}}^{2}\,
    T_2\!\left[\frac{\mathrm{One}_{L^{(t)}}}{\|L^{(t)}\|_{\mathrm{SC}}}\right]
    =
    \frac12\sum_{t}\omega_t\,\mathrm{One}_{L^{(t)}}^{2}
    -\frac14\sum_{t}\omega_t\,\|L^{(t)}\|_{\mathrm{SC}}^{2}.
\end{equation}

This allows us to follow similar steps in deriving the block encoding steps and costs.

\subsubsection{Example}
Here we consider a two stabilizer example to illustrate how to determine the type 0 and type 1 factors. The colour of an orbital is a bit vector with one bit per stabilizer, $c_P=(c_{P,1},c_{P,2},\ldots)$ with $c_{P,i}=1$ when $S_i$ has a $Z$ on orbital $P$, and the groups are the distinct colours that occur. As an example, take eight orbitals and the two stabilizers $S_1=Z_0Z_1Z_2Z_3$ and $S_2=Z_2Z_3Z_4Z_5$. The colours are
\begin{center}
\begin{tabular}{cccc}
\hline
orbital & $Z$ from $S_1$ & $Z$ from $S_2$ & colour $c_{P}$ \\
\hline
$0$ & yes & no  & $(1,0)$ \\
$1$ & yes & no  & $(1,0)$ \\
$2$ & yes & yes & $(1,1)$ \\
$3$ & yes & yes & $(1,1)$ \\
$4$ & no  & yes & $(0,1)$ \\
$5$ & no  & yes & $(0,1)$ \\
$6$ & no  & no  & $(0,0)$ \\
$7$ & no  & no  & $(0,0)$ \\
\hline
\end{tabular}
\end{center}
A hop between two orbitals of equal colour is kept, since each stabilizer has a $Z$ on both or on neither, and a hop between different colours is removed. Combining the orbitals of equal colour therefore gives the groups
\begin{center}
\begin{tabular}{c|ccc}
\hline
group & $Z$ from $S_1$ & $Z$ from $S_2$ & colour \\
\hline
$\mathcal A=\{0,1\}$ & yes & no  & $(1,0)$ \\
$\mathcal B=\{2,3\}$ & yes & yes & $(1,1)$ \\
$\mathcal C=\{4,5\}$ & no  & yes & $(0,1)$ \\
$\mathcal D=\{6,7\}$ & no  & no  & $(0,0)$ \\
\hline
\end{tabular}
\end{center}
with anchors $0$, $2$, $4$ and $6$. The overlap of $S_1$ and $S_2$ on orbitals $2$ and $3$ is what separates $\mathcal B$ from $\mathcal A$ and $\mathcal C$. The syndrome of a pair is the XOR of the colours of its two groups:
\begin{center}
\begin{tabular}{c|cccc}
\hline
$\oplus$ & $\mathcal A\,(1,0)$ & $\mathcal B\,(1,1)$ & $\mathcal C\,(0,1)$ & $\mathcal D\,(0,0)$ \\
\hline
$\mathcal A\,(1,0)$ & $(0,0)$ & $(0,1)$ & $(1,1)$ & $(1,0)$ \\
$\mathcal B\,(1,1)$ & $(0,1)$ & $(0,0)$ & $(1,0)$ & $(1,1)$ \\
$\mathcal C\,(0,1)$ & $(1,1)$ & $(1,0)$ & $(0,0)$ & $(0,1)$ \\
$\mathcal D\,(0,0)$ & $(1,0)$ & $(1,1)$ & $(0,1)$ & $(0,0)$ \\
\hline
\end{tabular}
\end{center}
For example, a hop from orbital $0$ to orbital $2$ has $s=(0,1)$: $S_1$ has a $Z$ on both orbitals, so the two anticommutations cancel, while $S_2$ has a $Z$ on orbital $2$ only. Each syndrome occurs once in every row and column, so the sixty-four pairs fall into four syndrome classes of sixteen, and each nonzero syndrome joins every group with exactly one partner:
\begin{center}
\begin{tabular}{c|l}
\hline
syndrome $s$ & groups joined \\
\hline
$(0,0)$ & each group with itself (type 0) \\
$(0,1)$ & $\mathcal A\leftrightarrow\mathcal B$, $\ \mathcal C\leftrightarrow\mathcal D$ \\
$(1,0)$ & $\mathcal A\leftrightarrow\mathcal D$, $\ \mathcal B\leftrightarrow\mathcal C$ \\
$(1,1)$ & $\mathcal A\leftrightarrow\mathcal C$, $\ \mathcal B\leftrightarrow\mathcal D$ \\
\hline
\end{tabular}
\end{center}
By the two-body rule, Eq.~\eqref{eq:two-body-rule}, $(PQ|RS)$ is kept only when $s(P,Q)=s(R,S)$. The pairs with syndrome $(0,1)$ therefore couple only to each other and form one block of the supermatrix, and every factor of that block has nonzero entries only between $\mathcal A$ and $\mathcal B$ and between $\mathcal C$ and $\mathcal D$. The same holds for each other syndrome, which gives the four factor shapes below.

Writing each factor in $2\times2$ blocks over $(\mathcal A,\mathcal B,\mathcal C,\mathcal D)$, the type-0 factor and the three type-1 factors are
\begin{equation}
\begin{gathered}
    L^{(0,0)}=
    \begin{pmatrix}
    Y_{\mathcal A}&0&0&0\\
    0&Y_{\mathcal B}&0&0\\
    0&0&Y_{\mathcal C}&0\\
    0&0&0&Y_{\mathcal D}
    \end{pmatrix},
    \qquad
    L^{(0,1)}=
    \begin{pmatrix}
    0&X_{\mathcal{AB}}&0&0\\
    X_{\mathcal{AB}}^{\mathsf T}&0&0&0\\
    0&0&0&X_{\mathcal{CD}}\\
    0&0&X_{\mathcal{CD}}^{\mathsf T}&0
    \end{pmatrix},
    \\[1ex]
    L^{(1,0)}=
    \begin{pmatrix}
    0&0&0&X_{\mathcal{AD}}\\
    0&0&X_{\mathcal{BC}}&0\\
    0&X_{\mathcal{BC}}^{\mathsf T}&0&0\\
    X_{\mathcal{AD}}^{\mathsf T}&0&0&0
    \end{pmatrix},
    \qquad
    L^{(1,1)}=
    \begin{pmatrix}
    0&0&X_{\mathcal{AC}}&0\\
    0&0&0&X_{\mathcal{BD}}\\
    X_{\mathcal{AC}}^{\mathsf T}&0&0&0\\
    0&X_{\mathcal{BD}}^{\mathsf T}&0&0
    \end{pmatrix},
\end{gathered}
\end{equation}
where each $Y_g$ is a symmetric $2\times2$ block and each $X_{gg'}$ a $2\times2$ block. Each type-1 factor is a direct sum of two blocks of the form of Eq.~\eqref{eq:type1}, one per matched pair of groups, so it couples two pairs of groups at once. It is block off-diagonal in the sense that every diagonal group block vanishes. Where its nonzero blocks sit depends only on the order of the groups: (i) next to the diagonal in $L^{(0,1)}$, (ii) on the anti-diagonal in $L^{(1,0)}$, and (iii) two places off the diagonal in $L^{(1,1)}$. Each $X_{gg'}$ contributes its singular values as eigenvalue pairs $\pm\rho_i$, as before. No Givens rotation crosses a group boundary. So a type-0 factor rotates within each group, and a type-1 factor rotates $\mathcal G_g$ to its $\vec a_i$ and $\mathcal G_{g'}$ to its $\vec b_i$ separately. The eigenvectors $(\vec a_i\pm\vec b_i)/\sqrt2$ of a type-1 factor do span two groups, but that mixing is not done by a rotation. It is done afterwards by the pair bit $x$ and the selected centre on the two anchors (Section~\ref{sec:type_1_detailed} and Eq.~\eqref{eq:centre-swap}). Of the nearest-neighbour pairs $(0,1),\ldots,(6,7)$ of the standard Givens chain, the contextual circuit therefore never uses $(1,2)$, $(3,4)$ or $(5,6)$, which are the three pairs that cross a group boundary. The coupling between groups is instead produced by the centre, a product of one Majorana on each selected anchor, for example $-iY_0Z_1Y_2$ for $\mathcal A\leftrightarrow\mathcal B$ and $-iY_0Z_1Z_2Z_3Y_4$ for $\mathcal A\leftrightarrow\mathcal C$.

In this example, a factorization of the masked tensor that respects its syndrome blocks, as Eq.~\eqref{eq:block-factor} does, gives each $L^{(r)}$ exactly one of these four forms and never a combination, since a mixed factor would require entries of $V$ between pairs of different syndrome, which the mask removes.

The example above uses spin orbitals, where every step is exact. In spatial orbitals, a spatial ERI element is kept if it passes the two-body rule in any of its four spin sectors, and the blocks are the connected components $C_k$ (Section~\ref{sec:cs-blocks}). When the stabilizers satisfy Eq.~\eqref{eq:spin-symmetric}, all four spin sectors agree and each $C_k$ is a single syndrome class, and the example carries over unchanged. Otherwise, a spatial pair can have zero syndrome in one spin and nonzero in the other, so its row can join a type-0 block of one sector to a type-1 block of another, giving a factor with entries both inside and between groups. This can always be avoided by defining the orbital groups from the largest subgroup of the stabilizers that satisfies Eq.~\eqref{eq:spin-symmetric}. Every kept spatial term commutes with that subgroup, so each $C_k$ lies inside one of its syndrome classes, and the type-0 and type-1 shapes and the matching follow as in the spin-orbital case.

\subsection{Changes to the select operator}
\label{sec:cs-walk}

We retain the PREPARE-SELECT-PREPARE${}^{\dagger}$ structure of Eq.~(70) of Ref.~\cite{von2021quantum} and the spin swaps of its Eq.~(66). 

\subsubsection{Type-0 factors.}
The state preparation of Eq.~(68) of Ref.~\cite{von2021quantum} is unchanged, including the sign qubit; the index $k$ now runs over eigenvectors that each lie in one group. The Givens chain $U_{\vec R_k,\sigma}$ of Eq.~(55) starts at the anchor $\alpha_{g(k)}$ and stops at the group boundary, so it contains $|\mathcal G_{g(k)}|-1$ rotations, and a single-orbital group needs none. The centre is the same Clifford, applied at the anchor,
\begin{equation}
    C=\gamma_{\alpha_g,0}\gamma_{\alpha_g,1}=iZ_{\alpha_g}.
\end{equation}
In the eight-orbital previous example, an eigenvector supported on $\mathcal{B}=\{2,3\}$ uses one rotation on $(2,3)$ and the centre $iZ_2$. The select operator for a type-0 factor is
\begin{equation}
\label{eq:type0-select}
\mathrm{SELECT}_{r}^{\mathrm{type\text{-}0}} = \sum_{k,\sigma}
\lvert k\rangle\langle k\rvert \otimes \lvert\sigma\rangle\langle\sigma\rvert
\otimes
i\,\mathrm{sign}\big(\lambda_k^{(r)}\big)\,
U_{\vec R_k,\sigma}^{\dagger}
\big(
\gamma_{\alpha_{g(k)},\sigma,0}
\gamma_{\alpha_{g(k)},\sigma,1}
\big)
U_{\vec R_k,\sigma}.
\end{equation}
This is the select operation of Ref.~\cite{von2021quantum}, except that the centre is now at $\alpha_{g(k)}$ rather than at orbital $0$. The factor $i$ is common to all branches and makes each branch Hermitian.

\subsubsection{Type-1 factors.} \label{sec:type_1_detailed}
A type-1 factor is stored by its singular vectors rather than its eigenvectors. The eigenvectors $(\vec a_i\pm\vec b_i)/\sqrt2$ are the two signs of a single hop between a mode of $\mathcal G_g$ and a mode of $\mathcal G_{g'}$. With $\gamma_{p,0}=a_p+a_p^\dagger$ and $\gamma_{p,1}=i(a_p^\dagger-a_p)$,
\begin{equation}
    \label{eq:hop}
    a_p^{\dagger}a_q+a_q^{\dagger}a_p
    =
    \frac{i}{2}\bigl(\gamma_{p,0}\gamma_{q,1}-\gamma_{p,1}\gamma_{q,0}\bigr),
\end{equation}
so that
\begin{equation}
    \label{eq:pair-form}
    \mathrm{One}_{L}
    =
    \sum_{\sigma}\sum_i\frac{i}{2}\rho_i
    \Big(
        \gamma_{\vec a_i,\sigma,0}\gamma_{\vec b_i,\sigma,1}
        -
        \gamma_{\vec a_i,\sigma,1}\gamma_{\vec b_i,\sigma,0}
    \Big).
\end{equation}
The 1-norm $s_r=\sum_k|\lambda_k^{(r)}|=2\sum_i\rho_i$ agrees with Eq.~(77) of Ref.~\cite{von2021quantum}, but one data row now stores the pair $(\vec a_i,\vec b_i)$ in place of two eigenvector rows. A type-1 row uses a pair bit $x$ in place of the sign qubit, and the relative minus sign in Eq.~\eqref{eq:pair-form} is produced by exchanging the two label registers controlled on $x$ (Eq.~\eqref{eq:centre-swap}). The prepare state is:
\begin{equation}
    \label{eq:prepare}
    \mathrm{PREPARE}'\lvert 0\rangle
    =
    \sum_i\sqrt{\frac{2\rho_i}{s_r}}\,
    \lvert i\rangle\otimes\lvert+\rangle_x\otimes\lvert+\rangle_{\sigma},
\end{equation}
so each triple $(i,x,\sigma)$ has probability $\rho_i/(2s_r) = (\sqrt{\frac{2\rho_{i}}{s_r}} \cdot \frac{1}{\sqrt{2}} \cdot \frac{1}{\sqrt{2}})^{2}$. For the stabilizer sets considered here a factor is a single column of one syndrome block, so its type is a function of $r$ alone. The Hadamard on $x$ is applied on every row, without a control. On a type-0 row it leaves $x$ in $\ket{+}$, but that row loads $g'=g$, so the label exchange controlled on $x$ (Eq.~\eqref{eq:centre-swap}) acts trivially, the branch is the same for both values of $x$, and $\mathrm{PREPARE}^{\dagger}$ returns $x$ to $\ket{0}$.

From a loaded row the chain runs once in each group: the chain in $\mathcal G_g$ takes the anchor Majorana on $\alpha_g$ to $\vec a_i$, and the chain in $\mathcal G_{g'}$ takes the anchor Majorana on $\alpha_{g'}$ to $\vec b_i$. The two chains act on disjoint modes and commute, and we write $U_{i,\sigma}=U_{\vec a_i,\sigma}U_{\vec b_i,\sigma}$. The centre places one Majorana on each anchor,
\begin{equation}
    \label{eq:centre}
    C=\gamma_{\alpha_g,\sigma,x}\,\gamma_{\alpha_{g'},\sigma,1-x}.
\end{equation}
For $\alpha_g<\alpha_{g'}$ its Jordan--Wigner form is $-iY_{\alpha_g}Z\cdots Z\,Y_{\alpha_{g'}}$ for $x=0$ and $+iX_{\alpha_g}Z\cdots Z\,X_{\alpha_{g'}}$ for $x=1$. Both anchors carry the same Pauli, and the $Z$ string between them is unconditional; with anchors $0$ and $2$ it is the single $Z_1$. The select operator for a type-1 factor is therefore
\begin{equation}
\label{eq:type1-select}
\mathrm{SELECT}_{r}^{\mathrm{type\text{-}1}}
=
\sum_{i,x,\sigma}
\lvert i\rangle\langle i\rvert
\otimes
\lvert x\rangle\langle x\rvert
\otimes
\lvert\sigma\rangle\langle\sigma\rvert
\otimes
i\,(-1)^{x}\,
U_{i,\sigma}^{\dagger}
\big(
\gamma_{\alpha_{g_i},\sigma,x}
\gamma_{\alpha_{g'_i},\sigma,1-x}
\big)
U_{i,\sigma}.
\end{equation}
The eigenvalues $\pm\rho_i$ and eigenvectors $(\vec a_i\pm\vec b_i)/\sqrt2$ form one singular-vector pair, so the row index $i$ replaces $k$ and the pair bit $x$ replaces the sign of $\lambda_k$.

\subsubsection{Selected centre} \label{sec:sel_centre}
The anchors depend on the loaded row, so the centre is implemented by selected Majorana operators acting on the anchor named by a label register. Exchanging the two labels controlled on $x$ reduces the centre to a product of two selections with fixed Paulis, $\mathrm{Sel}_0[g]\,\mathrm{Sel}_1[g']$, where $\mathrm{Sel}_P[g]$ applies the Jordan--Wigner Majorana $Z_{<\alpha_g}P_{\alpha_g}$ to the anchor named by the register $g$ (Eq.~\eqref{eq:centre-swap} and Section \ref{sec:cs-circuits}). On a type-0 row, which loads $g'=g$, the exchange does nothing for either value of $x$ and this product is $iZ_{\alpha_g}$. An $S$ gate on the copy control $c$ multiplies it by $i$ when $c=\ket{1}$, so one circuit serves both types. Each selection is a unary iteration over the group label costing $G-1$ Toffolis, and the label exchange costs $\lceil\log_2G\rceil$ Toffolis each way. The standard centre $iZ_0$ is a fixed Clifford, and the Hadamard on the pair bit is uncontrolled and therefore also Clifford.

\subsubsection{Joint preparation}
For a type-0 factor the preparation amplitude of row $k$ is $\sqrt{|\lambda_k^{(r)}|/s_r}$, and the select applies $Z$ on the sign qubit, which holds $b_k^{(r)}=[\lambda_k^{(r)}<0]$. For a type-1 factor the preparation amplitude of row $i$ is $\sqrt{2\rho_i^{(r)}/s_r}$, and the select exchanges $g$ and $g'$ when $x=1$, which produces the sign $(-1)^x$. With $\lVert\vec\Lambda_{\mathrm{SH}}\rVert_1=\sum_r s_r^2$, the joint prepared state over the two-body factors is (for the two-body part only)
\begin{equation}
\label{eq:joint-state}
\begin{aligned}
\lvert\Psi\rangle
=
&\sum_{r\in T_0}
\frac{s_r}{\lVert\vec\Lambda_{\mathrm{SH}}\rVert_1^{1/2}}
\lvert r\rangle
\otimes
\sum_k
\sqrt{\frac{|\lambda_k^{(r)}|}{s_r}}\,
\lvert k\rangle
\lvert b_k^{(r)}\rangle_{\mathrm{sign}}
\lvert+\rangle_x
\lvert+\rangle_\sigma
\\
&+\sum_{r\in T_1}
\frac{s_r}{\lVert\vec\Lambda_{\mathrm{SH}}\rVert_1^{1/2}}
\lvert r\rangle
\otimes
\sum_i
\sqrt{\frac{2\rho_i^{(r)}}{s_r}}\,
\lvert i\rangle
\lvert 0\rangle_{\mathrm{sign}}
\lvert+\rangle_x
\lvert+\rangle_\sigma .
\end{aligned}
\end{equation}
We can check this state is normalized:
\begin{subequations}
    \begin{equation}
        \sum_{k}\Bigg(\sqrt{\frac{|\lambda_k^{(r)}|}{s_r}}\Bigg)^{2} = \frac{1}{s_{r}}\sum_{k} |\lambda_{k}^{(r)}| = \frac{s_{r}}{s_{r}} = 1
    \end{equation}
    \begin{equation}
    \sum_i
\Bigg(\sqrt{\frac{2\rho_i^{(r)}}{s_r}} \Bigg)^{2} = \frac{1}{s_{r}}\sum_{i} 2\rho_i^{(r)} = \frac{s_{r}}{s_{r}} = 1
    \end{equation}
    \begin{equation}
        \sum_{r} \frac{s_{r}^{2}}{ \| \vec{\Lambda}_{SH} \|_{1}} =1
    \end{equation}
\end{subequations}
Each inner branch is normalized because $s_r=\sum_k|\lambda_k^{(r)}|=2\sum_i\rho_i^{(r)}$, and the outer amplitudes are normalized by the definition of $\lVert\vec\Lambda_{\mathrm{SH}}\rVert_1$. The indices $k$ and $i$ share one register, wide enough for the larger of the two, with unused bits in $\lvert 0\rangle$. The sign qubit and the pair bit $x$ are separate qubits, where a type-0 row uses the sign qubit and a type-1 row leaves the sign qubit in $\ket{0}$. Both put $x$ in $\ket{+}$; on a type-0 row the select does not depend on $x$, so $x$ is a spectator there and does not change the encoded block. The factor sign $\omega_r$ is a phase on $\ket{r}$, applied as a $Z$ on a bit loaded with the outer data. The one-body term $\mathrm{One}_{L^{(-1)}}$ enters as one further outer entry, with outer weight $\lVert L^{(-1)}\rVert_{\mathrm{SC}}$ against $\frac14 s_r^2$ for factor $r$ (Figure~\ref{fig:cs-walk}). Its inner rows are the $N$ eigenvectors of $L^{(-1)}$, which are type 0.

\subsubsection{Data lookup}
The data lookup $DD_p$ is the same oracle with a smaller table. Each row has one
angle slot for every within-group bond,
\begin{equation} \label{eq:n-givens} 
    n_{\mathrm{Givens}}=\sum_{g=1}^{G}\big(|\mathcal G_g|-1\big)=N-G,
\end{equation}
in place of the $N-1$ angles of the standard chain, and two group labels of $\lceil\log_2 G\rceil$ bits each. A type-0 row writes the angles of $\vec R_k^{(r)}$ into the slots of its group and stores the group label twice. A type-1 row writes the angles of $\vec a_i$ into the slots of $\mathcal G_g$ and those of $\vec b_i$ into the slots of $\mathcal G_{g'}$, and stores both labels. All other slots hold zero, and the zeros are stored, because each slot feeds a fixed rotation gate. The table has
\begin{equation} \label{eq:prime_count}
    M'=M_0+\frac12 M_1
\end{equation}
rows in place of $M_0+M_1$, where $M_0$ and $M_1$ count the eigenvector rows of each type. In the standard table a singular value occupies two addresses, one for $(\vec a_i+\vec{b}_i)/\sqrt{2}$ and one for $(\vec a_i-\vec{b}_i)/\sqrt{2}$. Each such pair of addresses is replaced by one address holding $\vec a_i$ and $\vec b_i$ together, and the pair bit selects the sign of $\vec{b}_i$. Both the number of rows and the row width enter the lookup cost, which dominates Table~XXV of Ref.~\cite{von2021quantum}, under a square root, so the two reductions multiply.

The inverse chain, the erasure of the angle row and the spin swaps are as in Eqs.~(66) and~(70). The top-left block is still $A_r=\mathrm{One}_L/s_r$, so Eq.~(79) still produces $T_2(A_r)$, with the pair bit as one further reflected ancilla, and Eq.~(78) still sums these squares with weights $s_r^2$. The construction therefore changes the cost of one walk step, not the number of steps; the cost per step is collected in Section \ref{sec:cs-cost}.

\subsubsection{Routing windows (overview)}
Since a row touches at most two groups, the zero slots can be removed by routing the active groups into two fixed windows before the Givens chain, as described in Section \ref{sec:cs-routing}.

\subsubsection{High level single step cost}
The number of walk steps is fixed by $\lambda$. The contextual circuit changes only the cost of one step, and that cost moves for three reasons. (1) fewer Givens rotations, (2)fewer rows in the table and (3) after routing the deletion of the idle angles. We provide a more detailed analysis for P450-Y and P450-Z in Section~\ref{sec:CS_YZ_numbers}.

The rotation layer is a fixed circuit. It runs the same gates on every row, and a zero angle still executes the gate. A rotation that is zero for every row can be deleted. A rotation that is nonzero for any row has to stay, and it still runs on the rows where its angle is zero.

A real unit vector on $N$ orbitals is parameterized by $N-1$ independent angles. Lemma 8 of Ref.~\cite{von2021quantum} prepares such a state using a single Givens rotation on each adjacent orbital pair, requiring a total of $N-1$ rotations. Version 1 of the pre-print incorrectly reported a count of $N$, which was corrected in Version 2. This error was subsequently propagated into the counting of Lee \textit{et al.} \cite{lee2021even}. The counts presented below use the corrected value of $N-1$.

The contextual layout orders the orbitals by group. These groups are the orbital groups $\mathcal G_g$, not the supermatrix blocks $V_{C_k}$. Every vector that a row rotates lies in a single group. A type-0 row stores one eigenvector $\vec R^{(r)}_k$, supported on $\mathcal G_{g(k)}$, whereas a type-1 row stores the pair $(\vec a_i,\vec b_i)$, supported on $\mathcal G_g$ and $\mathcal G_{g'}$ separately. The type-1 eigenvectors $(\vec a_i\pm\vec b_i)/\sqrt2$ do cross a boundary, but that combination is never made by the rotation layer. The rotations bring $\vec a_i$ and $\vec b_i$ to the anchors $\alpha_g$ and $\alpha_{g'}$, and the $\pm$ mixing comes from the pair bit $x$ and the selected centre $\mathrm{Sel}_0[g]\,\mathrm{Sel}_1[g']$ (Section~\ref{sec:type_1_detailed} and Eq.~\eqref{eq:centre-swap}). The rotation on the adjacent pair that joins two groups is therefore zero on every row and is deleted. With $G$ groups that removes $G-1$ rotations and leaves $n_{\mathrm{Givens}}$ (Eq.~\eqref{eq:n-givens}). The cross-group coupling is not free. The centre, a fixed Clifford $iZ_0$ in the standard circuit, becomes two unary iterations over the group label and a controlled label exchange, at $2(G-1)+2\lceil\log_2G\rceil$ Toffolis per application (Section \ref{sec:sel_centre}).

A group of size $|\mathcal G_g|$ contributes $|\mathcal G_g|-1$ rotations, so a singleton contributes none. With or without singletons the count is $N-G$, which is $G-1$ fewer than the full chain. Without routing, every one of these rotations is present on every row. A type-0 row fills the angles of its one group, and a type-1 row fills the angles of its two groups. Every other angle is zero, and that rotation still runs. Those zeros are the redundancy, where the gates of the groups the row does not use are still loaded and still applied.

The Routing approach can remove this redundancy. The two windows are the qubits of the two largest groups, so those groups never move, and a singleton is not moved either. Any other group is no larger than the second window, so it fits in either window, and the active groups are swapped in. The stored chain then has
\begin{equation} \label{eq:window_costs}
\begin{aligned}
n_{\mathrm{win}}
&= \bigg( |\mathcal G_{(1)}| - 1 \bigg) +  \bigg( |\mathcal G_{(2)}| - 1 \bigg)\\
&=|\mathcal G_{(1)}|+|\mathcal G_{(2)}|-2
\end{aligned}
\end{equation}
rotations, which is enough for any two groups. A window that receives a smaller group, or no group, still has zero angles in the unused positions. The permutation that moves the groups is paid for separately.

A type-1 factor does not remove rotations. It is stored as one row per singular pair rather than two eigenvector rows, so the table has $M'=M_0+\frac{1}{2}M_1$ (equation \ref{eq:prime_count}) rows in place of $M=M_0+M_1$. The angle lookup and the inner preparation shrink because there are fewer rows. This reduction is already present before routing, and it does not depend on the number of singletons. The lookup cost depends on the number of rows and on the width of a row, under a square root, so fewer rotations and fewer rows both reduce it.

\subsection{Circuit primitives for the block encoding}
\label{sec:cs-circuits}

This section gives every circuit in the block encoding, from the walk step inwards, at the level of detail of Figure~16 of Ref.~\cite{lee2021even}. Registers are grouped as follows.
\begin{itemize}
    \item The \emph{outer preparation} registers hold the factor index $r$ and the ancillas of the outer coherent alias sampling: the alternate index, the keep value, the uniform register and the flags.
    \item The \emph{outer data} registers are loaded once from $r$. They hold the offset $\mathrm{offset}_r$ of factor $r$ in the inner tables, the number of rows $\Xi^{(r)}$ and the factor-sign bit $[\omega_r<0]$. The same load writes a temporary bit $f_1$ on its own wire, set when $r\neq 0$.
    \item The \emph{inner} registers hold the contiguous address $\mathrm{offset}_r+k/i$, the ancillas of the inner alias sampling, the sign qubit, the pair bit $x$ and the spin qubit $\sigma$.
    \item The \emph{data} registers hold the output of $DD_p$: the angle row (rot) and the two group labels $g$ and $g'$.
    \item The \emph{system} consists of the two spin registers $\mathrm{sys}_\uparrow$ and $\mathrm{sys}_\downarrow$, each of $N$ qubits in the group-ordered Jordan--Wigner basis.
\end{itemize}
A control drawn as an ``In'' box means that the gate depends on the full value held in that register.

\subsubsection{Outer preparation}
The block encoding is normalized by the sum of its weights (equation  \ref{eq:HcsPrime}) \cite[Eq.~(16)]{von2021quantum}:
\begin{equation}
    \lambda
    =
    \lVert L^{(-1)}\rVert_{\mathrm{SC}}
    +
    \frac14\sum_{r}s_r^{2}
    =
    \lVert L^{(-1)}\rVert_{\mathrm{SC}}
    +
    \frac14\lVert\vec\Lambda_{\mathrm{SH}}\rVert_1,
\end{equation}
where $s_r=\lVert L^{(r)}\rVert_{\mathrm{SC}}$ and $\lVert\vec\Lambda_{\mathrm{SH}}\rVert_1=\sum_r s_r^{2}$. The factor $\frac{1}{4}$ is the coefficient in front of $T_2$. The walk therefore assigns factor $r$ the probability:
\begin{equation}
    \frac{s_r^{2}/4}{\lambda}
    =
    \frac{s_r^{2}}{4\lambda},
\end{equation}
and the corresponding amplitude is $\sqrt{s_r^{2}/(4\lambda)}$.

In the two-body state of Eq.~\eqref{eq:joint-state} the same factor has amplitude $s_r/\lVert\vec\Lambda_{\mathrm{SH}}\rVert_1^{1/2}$. The ratio of the walk amplitude to that amplitude is
\begin{equation}
    \frac{\sqrt{s_r^{2}/(4\lambda)}}{s_r/\lVert\vec\Lambda_{\mathrm{SH}}\rVert_1^{1/2}}
    =
    \sqrt{\frac{\lVert\vec\Lambda_{\mathrm{SH}}\rVert_1}{4\lambda}}.
\end{equation}
Eq.~\eqref{eq:joint-state} contains only the two-body factors. Multiplying each of those amplitudes by this ratio leaves room for the one-body term in the same preparation. The ratio does not depend on $r$. Its square is the share of $\lambda$ carried by all of the two-body terms:
\begin{equation}
    \frac{\lVert\vec\Lambda_{\mathrm{SH}}\rVert_1}{4\lambda}
    =
    \frac{\frac14\sum_r s_r^{2}}{\lambda}.
\end{equation}

The register $r$ holds one basis state for the one-body term and one for each factor $L^{(r)}$. With $R$ factors it has $R+1$ values: $r=0$ is $\mathrm{One}_{L^{(-1)}}$, and $r=1,\ldots,R$ are the two-body factors. In Ref.~\cite{lee2021even} the number of factors is called $L$, so this is their superposition over $L+1$ states. The prepared state is:
\begin{equation}
\label{eq:outer-prep}
    \lvert\Psi_r\rangle
    =
    \sqrt{\frac{\lVert L^{(-1)}\rVert_{\mathrm{SC}}}{\lambda}}\,\lvert 0\rangle
    +
    \sum_{r=1}^{R}
    \sqrt{\frac{s_r^{2}}{4\lambda}}\,\lvert r\rangle.
\end{equation}
These are the amplitudes of Figure~\ref{fig:cs-walk}. Von Burg adds the one-body and two-body block encodings by a separate linear combination. Here they are two branches of one preparation. Next, we summarise how this state is prepared.

A uniform superposition over the $R+1$ values is generated by the procedure below Eq.~(B9) of Ref.~\cite{lee2021even},
\begin{equation}
    \lvert 0\rangle
    \longrightarrow
    \frac{1}{\sqrt{R+1}}\sum_{r=0}^{R}\lvert r\rangle.
\end{equation}
A QROM indexed by $r$ then writes the alternate index and the keep value, the coherent alias sampling of \cite[Fig.~11, SectionIII D]{babbush2018encoding} as used for the outer register in Fig.~16 of Ref.~\cite{lee2021even}. The amplitude of $\lvert r\rangle$ is unchanged:
\begin{equation}
    \frac{1}{\sqrt{R+1}}\sum_{r=0}^{R}\lvert r\rangle
    \longrightarrow
    \frac{1}{\sqrt{R+1}}\sum_{r=0}^{R}
    \lvert r\rangle\lvert\mathrm{alt}_r\rangle\lvert\mathrm{keep}_r\rangle.
\end{equation}
A uniform register $\mu$ is compared with the keep value, and a controlled swap exchanges $r$ with the alternate index. That comparison replaces the uniform amplitudes by those of Eq.~\eqref{eq:outer-prep},
\begin{equation}
\begin{aligned}
    \frac{1}{\sqrt{R+1}}\sum_{r=0}^{R}
    \lvert r\rangle\lvert\mathrm{alt}_r\rangle\lvert\mathrm{keep}_r\rangle\lvert\mu\rangle
    \longrightarrow\;&
    \sqrt{\frac{\lVert L^{(-1)}\rVert_{\mathrm{SC}}}{\lambda}}\,
    \lvert 0\rangle\lvert\mathrm{temp}_0\rangle +
    \sum_{r=1}^{R}
    \sqrt{\frac{s_r^{2}}{4\lambda}}\,
    \lvert r\rangle\lvert\mathrm{temp}_r\rangle.
\end{aligned}
\end{equation}
Here $\lvert\mathrm{temp}_r\rangle$ holds the alternate index, the keep value, $\mu$ and the comparison flag left alongside the selected value of $r$. Performing these three steps in reverse undoes these steps returning the registers to $\lvert 0\rangle$.

The register $k/i$ is prepared next, controlled on $r$. For $r=0$ it runs over the $N$ eigenvectors of $L^{(-1)}$. For $r\ge 1$ it runs over the $\Xi^{(r)}$ rows of that factor, with the inner amplitudes of Eq.~\eqref{eq:joint-state}. On the second application the centre  (Gates controlled by $c$ Figure \ref{fig:cs-B-detail}) is off when $r=0$. This is because $c$ is set to $f_{1}$ for the second application of $\mathcal B[A_r]$, which is $\ket{0}$ for the one-body branch. The preparation and the rotations still run in Figure \ref{fig:cs-B-detail}, but they cancel, so that copy applies $I$. Both lookups keep the $r=0$ rows. This is discussed next.

\subsubsection{Inner preparation}
The register $r$ has already been prepared. For $r\ge 1$, $\mathrm{PREP}_{\mathrm{in}}$ prepares the inner factor of $\lvert\Psi\rangle$ in Eq.~\eqref{eq:joint-state}. For $r=0$ the same circuit prepares the eigenvectors of $L^{(-1)}$, with $\lVert L^{(-1)}\rVert_{\mathrm{SC}}$ in place of $s_r$.

These rows are the second factorization of the selected factor. The integer $\Xi^{(r)}$ loaded with the outer data is the number kept with one row for each retained eigenvector on a type-0 factor, and one row for each retained singular pair on a type-1 factor. A type-1 row replaces the two eigenvector rows of $\pm\rho_i$, so its $\Xi^{(r)}$ is half the number of kept eigenvalues. The one-body entry has $\Xi^{(0)}=N$. The register $k/i$ is this row index, the $k$ or $i$ of Eq.~\eqref{eq:joint-state}.

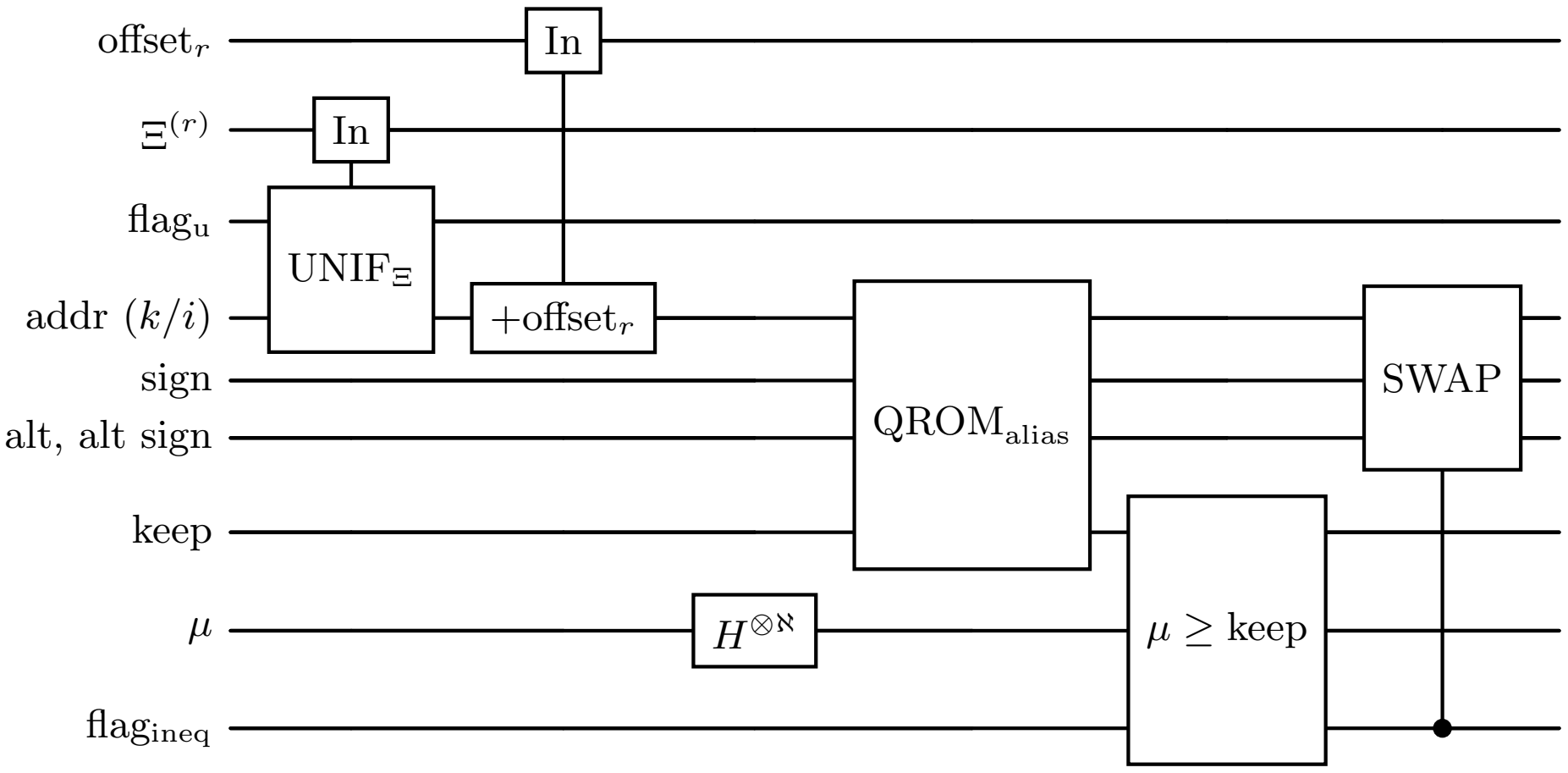
\begin{figure}[h]
\centering
\begin{quantikz}[row sep=0.2cm, column sep=0.3cm]
\lstick{$\mathrm{offset}_r$} & \qw & \gate{\mathrm{In}}\vqw{3} & \qw & \qw & \qw & \qw & \qw \\
\lstick{$\Xi^{(r)}$} & \gate{\mathrm{In}}\vqw{1} & \qw & \qw & \qw & \qw & \qw & \qw \\
\lstick{flag$_{\mathrm{u}}$} & \gate[2]{\mathrm{UNIF}_{\Xi}} & \qw & \qw & \qw & \qw & \qw & \qw \\
\lstick{addr $(k/i)$} & & \gate{+\mathrm{offset}_r} & \qw & \gate[4]{\mathrm{QROM}_{\mathrm{alias}}} & \qw & \gate[3]{\mathrm{SWAP}} & \qw \\
\lstick{sign} & \qw & \qw & \qw & & \qw & & \qw \\
\lstick{alt, alt sign} & \qw & \qw & \qw & & \qw & & \qw \\
\lstick{keep} & \qw & \qw & \qw & & \gate[3]{\mu\ge\mathrm{keep}} & \qw & \qw \\
\lstick{$\mu$} & \qw & \qw & \gate{H^{\otimes \aleph}} & \qw & & \qw & \qw \\
\lstick{flag$_{\mathrm{ineq}}$} & \qw & \qw & \qw & \qw & & \ctrl{-3} & \qw
\end{quantikz}
\caption{$\mathrm{ALIAS}$, the inner coherent alias sampling \cite[Fig 11, Sec.III D]{babbush2018encoding}, following Fig.~16 of Ref.~\cite{lee2021even}. $\mathrm{UNIF}_{\Xi}$ prepares a uniform superposition over $k/i<\Xi^{(r)}$ with a success flag, by amplitude amplification. The adder forms the contiguous address $\mathrm{offset}_r+k/i$, which both $\mathrm{QROM}_{\mathrm{alias}}$ and $DD_p$ read. $\mathrm{QROM}_{\mathrm{alias}}$ outputs the sign bit, the alternate address with its sign, and the keep value. After the comparison with the uniform register $\mu$, the controlled swap exchanges (address, sign) with (alternate address, alternate sign). The table has $M'+N$ entries. All registers below $\Xi^{(r)}$ belong to the inner register reflected by $R_{\mathrm{in}}$.}
\label{fig:cs-alias}
\end{figure}

$\mathrm{PREP}_{\mathrm{in}}$ consists of the coherent alias sampling $\mathrm{ALIAS}$ (Figure~\ref{fig:cs-alias}), a Hadamard on $x$, and a Hadamard on $\sigma$. $\mathrm{ALIAS}$ follows \cite[Fig 11, Sec.III D]{babbush2018encoding} and Fig.~16 of Ref.~\cite{lee2021even}. It begins from a uniform superposition over the $\Xi^{(r)}$ rows of the selected factor. An adder forms the address $\mathrm{offset}_r+k/i$ in the one table that holds every factor. A QROM on that address writes the sign bit, the alternate address with its sign, and the keep value. Both calls use the same table of $M'+N$ rows. On the one-body branch the second call has its centre off, so its preparation and its inverse cancel. Comparing the keep value with a uniform register $\mu$, and swapping (address, sign) with (alternate address, alternate sign), replaces the uniform amplitudes by $\sqrt{|\lambda_k^{(r)}|/s_r}$ on a type-0 row and $\sqrt{2\rho_i^{(r)}/s_r}$ on a type-1 row, with denominator $\lVert L^{(-1)}\rVert_{\mathrm{SC}}$ when $r=0$. The sign bit $b_k^{(r)}$ is $0$ on every type-1 row. The Hadamard puts $x$ in $\ket{+}$ on every row. A type-0 row loads $g'=g$, so the exchange controlled on $x$ is trivial there and $\mathrm{PREP}_{\mathrm{in}}^{\dagger}$ returns $x$ to $\ket{0}$.

\subsubsection{Walk step}
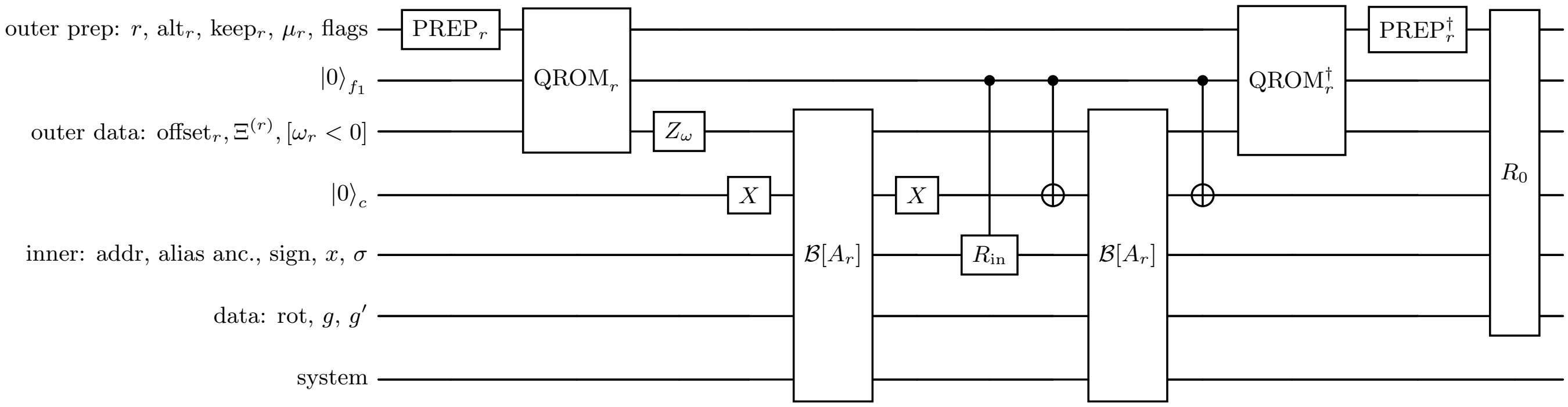
\begin{figure*}[t]
\centering
\begin{adjustbox}{max width=\textwidth}
\begin{quantikz}[row sep=0.3cm, column sep=0.32cm]
\lstick{outer prep: $r$, alt$_{r}$, keep$_{r}$, $\mu_r$, flags} & \gate{\mathrm{PREP}_{r}} & \gate[3]{\mathrm{QROM}_r} & \qw & \qw & \qw & \qw & \qw & \qw & \qw & \qw & \gate[3]{\mathrm{QROM}_r^{\dagger}} & \gate{\mathrm{PREP}_{r}^{\dagger}} & \gate[6]{R_{0}} & \qw \\
\lstick{$\ket{0}_{f_1}$} & \qw & & \qw & \qw & \qw & \qw & \ctrl{3} & \ctrl{2} & \qw & \ctrl{2} & & \qw & & \qw \\
\lstick{outer data: $\mathrm{offset}_r,\Xi^{(r)},[\omega_r<0]$} & \qw & & \gate{Z_{\omega}} & \qw & \gate[5]{\mathcal B[A_r]} & \qw & \qw & \qw & \gate[5]{\mathcal B[A_r]} & \qw & & \qw & & \qw \\
\lstick{$\ket{0}_{c}$} & \qw & \qw & \qw & \gate{X} & & \gate{X} & \qw & \targ{} & & \targ{} & \qw & \qw & & \qw \\
\lstick{inner: addr, alias anc., sign, $x$, $\sigma$} & \qw & \qw & \qw & \qw & & \qw & \gate{R_{\mathrm{in}}} & \qw & & \qw & \qw & \qw & & \qw \\
\lstick{data: rot, $g$, $g'$} & \qw & \qw & \qw & \qw & & \qw & \qw & \qw & & \qw & \qw & \qw & & \qw \\
\lstick{system} & \qw & \qw & \qw & \qw & & \qw & \qw & \qw & & \qw & \qw & \qw & \qw & \qw
\end{quantikz}
\end{adjustbox}
\caption{One qubitized walk step \cite[eq 33]{von2021quantum}. $\mathrm{PREP}_{r}$ is the outer coherent alias sampling over the factor index and the one-body entry, with amplitudes $\sqrt{s_r^2/(4\lambda)}$ for factor $r$ and $\sqrt{\lVert L^{(-1)}\rVert_{\mathrm{SC}}/\lambda}$ for the one-body entry, where $\lambda$ is Eq.~\eqref{eq:alpha}. Restricted to the two-body entries and renormalized, these are the amplitudes $s_r/\lVert\vec\Lambda_{\mathrm{SH}}\rVert_1^{1/2}$ of Eq.~\eqref{eq:joint-state}. $\mathrm{QROM}_r$ then loads the outer data once: $\mathrm{offset}_r$, $\Xi^{(r)}$, and the factor-sign bit $[\omega_r<0]$. The same QROM writes $f_1$, initially $\ket{0}$, and sets it when $r\neq 0$. This is the $+1$ in the outer-data width of Ref.~\cite{lee2021even}, drawn in Fig.~16 as the result of testing $\ell\neq 0$. $Z_\omega$ applies the factor sign. The product $\mathcal B[A_r]\,R_{\mathrm{in}}\,\mathcal B[A_r]$ encodes $T_2(A_r)$; each $\mathcal B[A_r]$ is Figure~\ref{fig:cs-B-detail}, and $R_{\mathrm{in}}=2\ket{0}\bra{0}-I$ acts on the inner registers. Each copy has a control $c$, with an $S$ gate on $c$. An $X$ sets $c=\ket{1}$ for the first copy and returns it to $\ket{0}$. A CNOT from $f_1$ sets $c=f_1$ for the second copy and is repeated to clear $c$. $f_1$ also controls $R_{\mathrm{in}}$. On the one-body branch $f_1$ remains $\ket{0}$, so $c$ stays $\ket{0}$ and the second centre does not fire. The second preparation and the second rotations still run and cancel, and both lookups keep the $r=0$ rows. After the outer data and preparation are uncomputed, $R_0=2\ket{0}\bra{0}-I$ reflects on every ancilla register, which gives the qubitization walk $R_0\,\mathcal B_H$. This is the circuit of Eq.~(79) of Ref.~\cite{von2021quantum} and Fig.~16 of Ref.~\cite{lee2021even}.}
\label{fig:cs-walk}
\end{figure*}

The two-body term is $\frac12\sum_r\omega_r\,\mathrm{One}_{L^{(r)}}^2 =\frac14\sum_r\omega_r s_r^2\bigl(T_2(A_r)+1\bigr)$, with $A_r=\mathrm{One}_{L^{(r)}}/s_r$ and $T_2(A)=2A^2-1$. Following Eqs.~(78) and~(79) of Ref.~\cite{von2021quantum}, $T_2(A_r)$ is obtained from two applications of a block encoding $\mathcal B[A_r]$ with a reflection $R_{\mathrm{in}}=2\ket{0}\bra{0}-I$ on the inner registers between them, and the sum over $r$ is a linear combination of unitaries over the outer register (Figure~\ref{fig:cs-walk}). The outer data are loaded once, after the outer preparation, and erased after the second block encoding, so each $\mathcal B[A_r]$ only reads them. The factor sign is a $Z$ on the loaded sign bit. The one-body term is the $r=0$ state of this register. The outer-data QROM writes a temporary bit $f_1$, initially $\ket{0}$, and sets it when $r\neq 0$. Each copy has a control $c$. An $S$ gate on $c$ supplies the factor $i$, and $\mathrm{Sel}_0$, $\mathrm{Sel}_1$, and the sign $Z$ are controlled on $c$. The first copy is run at $c=\ket{1}$. The second copy is run at $c=f_1$, so on the one-body branch the centre does not fire. The second preparation and rotations still run and cancel, which leaves a single block encoding, and both tables keep the $r=0$ rows. $f_1$ also controls $R_{\mathrm{in}}$. Lee \textit{et al.} count this bit as the $+1$ in the outer-data width, and Fig.~16 of Ref.~\cite{lee2021even} draws it as the result of testing $\ell\neq 0$, so that the second half of the circuit has no effect. That single application is the one-body encoding of Ref.~\cite{von2021quantum}. Von Burg builds $\mathcal B[\mathrm{One}_{L^{(-1)}}]$ and $\mathcal B[\mathrm{Two}_H]$ separately and adds them by an outer linear combination. Lee \textit{et al.}~\cite{lee2021even} keep both inside one walk, where the outer preparation runs over $L+1$ values of $\ell$, the extra state $\ell=0$ is the one-body term and the second application is switched off on that branch, so the one-body term is not squared. The contextual circuit follows this encoding. The temporary bit is erased with the outer data, and the qubitization reflection $R_0$ then acts on every ancilla register.

\subsubsection{Block encoding of one factor}
\begin{figure*}[t]
\centering
\begin{quantikz}[row sep=0.18cm, column sep=0.22cm]
\lstick{$\mathrm{offset}_r$} & \gate{\mathrm{In}}\vqw{1} & \qw & \qw & \qw & \qw & \qw & \qw & \qw & \qw & \qw & \qw & \qw & \qw & \qw & \qw & \gate{\mathrm{In}}\vqw{1} & \qw \\
\lstick{$\Xi^{(r)}$} & \gate{\mathrm{In}}\vqw{2} & \qw & \qw & \qw & \qw & \qw & \qw & \qw & \qw & \qw & \qw & \qw & \qw & \qw & \qw & \gate{\mathrm{In}}\vqw{2} & \qw \\
\lstick{$c$} & \qw & \qw & \qw & \qw & \qw & \qw & \ctrl{9} & \ctrl{9} & \qw & \qw & \qw & \ctrl{3}& \gate{S}& \qw  & \qw & \qw & \qw \\
\lstick{addr $(k/i)$} & \gate[3]{\mathrm{ALIAS}} & \qw & \gate{\mathrm{In}}\vqw{5} & \qw & \qw & \qw & \qw & \qw & \qw & \qw & \qw & \qw & \qw & \gate{\mathrm{In}}\vqw{5} & \qw & \gate[3]{\mathrm{ALIAS}^{\dagger}} & \qw \\
\lstick{alias anc.} & & \qw & \qw & \qw & \qw & \qw & \qw & \qw & \qw & \qw & \qw & \qw & \qw & \qw & \qw & & \qw \\
\lstick{sign} & & \qw & \qw & \qw & \qw & \qw & \qw & \qw & \qw & \qw & \qw & \gate{Z} & \qw & \qw & \qw & & \qw \\
\lstick{$x$} & \qw & \gate{H} & \qw & \qw & \qw & \ctrl{3} & \qw & \qw & \ctrl{3} & \qw & \qw & \qw & \qw & \qw & \gate{H} & \qw & \qw \\
\lstick{$\sigma$} & \qw & \gate{H} & \qw & \ctrl{4} & \qw & \qw & \qw & \qw & \qw & \qw & \ctrl{4} & \qw & \qw & \qw & \gate{H} & \qw & \qw \\
\lstick{rot} & \qw & \qw & \gate[3]{DD_p} & \qw & \gate{\mathrm{In}}\vqw{3} & \qw & \qw & \qw & \qw & \gate{\mathrm{In}}\vqw{3} & \qw & \qw & \qw & \gate[3]{DD_p^{\dagger}} & \qw & \qw & \qw \\
\lstick{$g$} & \qw & \qw & & \qw & \qw & \swap{1} & \qw & \gate{\mathrm{In}}\vqw{2} & \swap{1} & \qw & \qw & \qw & \qw & & \qw & \qw & \qw \\
\lstick{$g'$} & \qw & \qw & & \qw & \qw & \targX{} & \gate{\mathrm{In}}\vqw{1} & \qw & \targX{} & \qw & \qw & \qw & \qw & & \qw & \qw & \qw \\
\lstick{$\mathrm{sys}_{\uparrow}$} & \qw & \qw & \qw & \swap{1} & \gate{U_{\theta}} & \qw & \gate{\mathrm{Sel}_{1}} & \gate{\mathrm{Sel}_{0}} & \qw & \gate{U_{\theta}^{\dagger}} & \swap{1} & \qw & \qw & \qw & \qw & \qw & \qw \\
\lstick{$\mathrm{sys}_{\downarrow}$} & \qw & \qw & \qw & \targX{} & \qw & \qw & \qw & \qw & \qw & \qw & \targX{} & \qw & \qw & \qw & \qw & \qw & \qw
\end{quantikz}
\caption{One factor, $\mathcal B[A_r]=\mathrm{PREP}_{\mathrm{in}}^{\dagger}\,\mathrm{SELECT}\,\mathrm{PREP}_{\mathrm{in}}$. The outer data $\mathrm{offset}_r$ and $\Xi^{(r)}$ are loaded once by the walk step (Figure~\ref{fig:cs-walk}) and only read here. $\mathrm{ALIAS}$ (Figure~\ref{fig:cs-alias}) prepares the contiguous address $\mathrm{offset}_r+k/i$ with amplitudes $\sqrt{|\lambda_k^{(r)}|/s_r}$ or $\sqrt{2\rho_i^{(r)}/s_r}$ and writes the sign bit. The Hadamard on $x$ is uncontrolled: on a type-0 row $g'=g$, so the swap controlled on $x$ is trivial and $x$ returns to $\ket{0}$ under $\mathrm{PREP}_{\mathrm{in}}^{\dagger}$; the Hadamard on $\sigma$ and the spin swap are those of Ref.~\cite{von2021quantum}. $DD_p$, addressed by the contiguous register, loads the angles and the labels $g,g'$, with $g'=g$ on type-0 rows. $U_\theta$ is the within-group Givens ladder of Figure~\ref{fig:cs-givens}. The swap of $g$ and $g'$ controlled on $x$ implements Eq.~\eqref{eq:centre-swap}. $\mathrm{Sel}_1$ reads $g'$ and is applied first, then $\mathrm{Sel}_0$ reads $g$. $\mathrm{Sel}_1$ applies $Y$ and $\mathrm{Sel}_0$ applies $X$, so on a type-0 row the two selections give $iZ_{\alpha_g}$. The $S$ gate on $c$ supplies the factor $i$ when $c=\ket{1}$, and the centre is then $-Z_{\alpha_g}$. The same $c$ controls $\mathrm{Sel}_0$, $\mathrm{Sel}_1$, and the sign $Z$. With $c=\ket{0}$ those gates do not fire and the copy applies $I$. On a type-0 row the register holds the eigenvector index $k$, the sign qubit holds the sign of $\lambda_k^{(r)}$, and the row stores that eigenvector's angles in one group together with its anchor label, twice. On a type-1 row the register holds the singular-value index $i$, the row stores the angles of $\vec a_i$ and $\vec b_i$ and both anchor labels, the signs $\pm\rho_i$ are the two values of $x$, and the sign qubit stays $\ket{0}$. For $r=0$ the preparation amplitudes use $\lVert L^{(-1)}\rVert_{\mathrm{SC}}$ in place of $s_r$. The first copy in Figure~\ref{fig:cs-walk} is run at $c=\ket{1}$. The second copy is run at $c=f_1$. When $f_1=\ket{0}$ its preparation and rotations run and cancel, and the copy applies $I$.}
\label{fig:cs-B-detail}
\end{figure*}
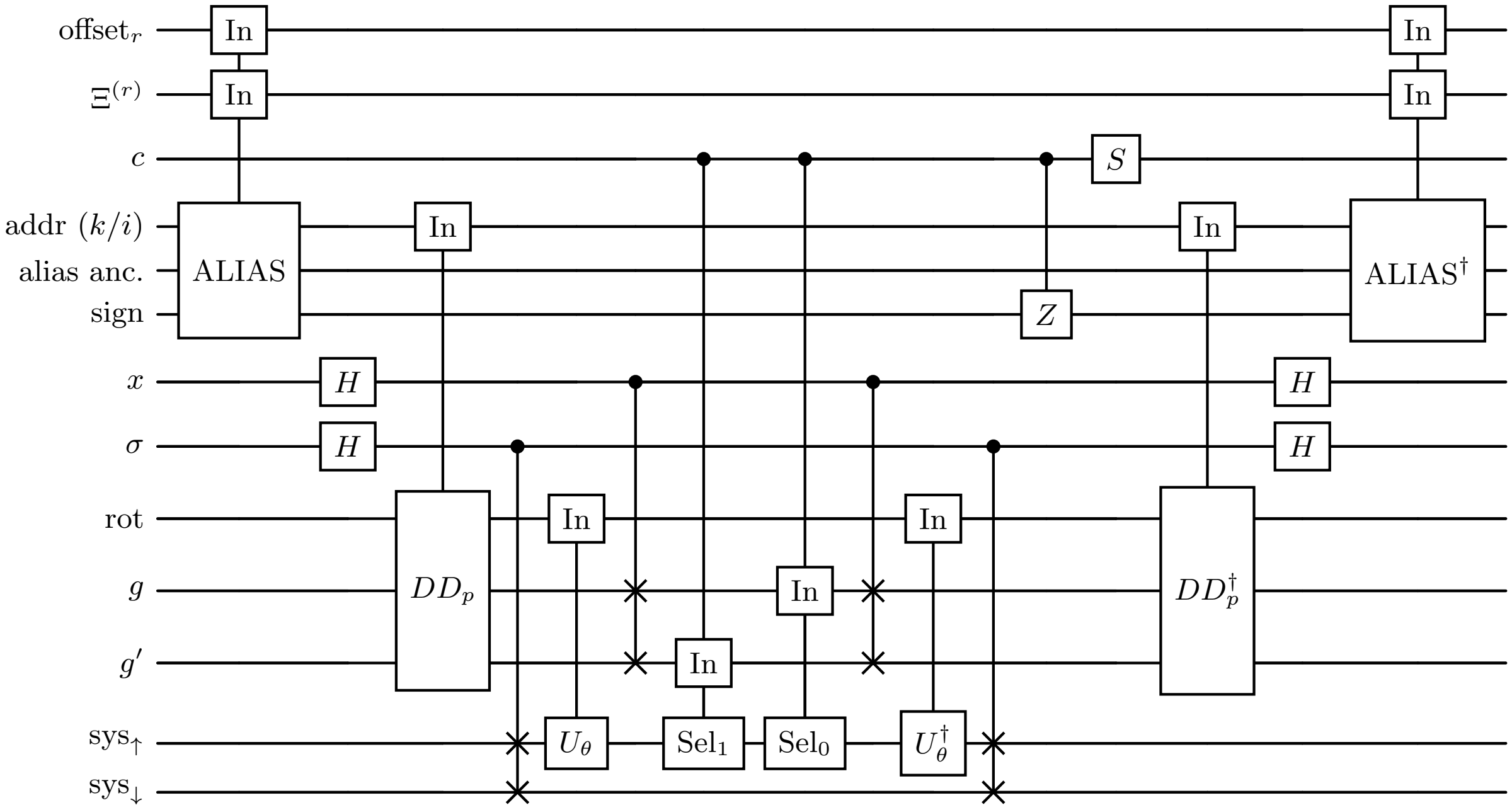

For fixed $r$, $\mathcal B[A_r]=\mathrm{PREP}_{\mathrm{in}}^\dagger\,\mathrm{SELECT}\,\mathrm{PREP}_{\mathrm{in}}$ (Figure~\ref{fig:cs-B-detail}). Both operations read $\mathrm{offset}_r$ and $\Xi^{(r)}$. Each branch of $\mathrm{SELECT}$ applies $i\,U^\dagger\gamma\gamma' U$ (Eqs.~\eqref{eq:type0-select} and~\eqref{eq:type1-select}), which is Hermitian and squares to the identity, so $\mathcal B[A_r]$ is Hermitian and the same circuit appears on both sides of $R_{\mathrm{in}}$.

\subsubsection{Select}

\begin{figure*}[t]
\centering
\captionsetup[subfigure]{position=top,skip=2pt,labelfont=bf}
\begin{subfigure}[t]{0.5\textwidth}
\centering
\caption{Standard chain, $N-1=7$ rotations}
\label{fig:cs-givens-a}
\begin{adjustbox}{max width=\linewidth}
\begin{quantikz}[row sep=0.16cm, column sep=0.22cm]
\lstick{$q_{1}=\alpha$} & \qw & \qw & \qw & \qw & \qw & \qw & \gate[2]{G_{1}} & \qw \\
\lstick{$q_{2}$} & \qw & \qw & \qw & \qw & \qw & \gate[2]{G_{2}} &  & \qw \\
\lstick{$q_{3}$} & \qw & \qw & \qw & \qw & \gate[2]{G_{3}} &  & \qw & \qw \\
\lstick{$q_{4}$} & \qw & \qw & \qw & \gate[2]{G_{4}} &  & \qw & \qw & \qw \\
\lstick{$q_{5}$} & \qw & \qw & \gate[2]{G_{5}} &  & \qw & \qw & \qw & \qw \\
\lstick{$q_{6}$} & \qw & \gate[2]{G_{6}} &  & \qw & \qw & \qw & \qw & \qw \\
\lstick{$q_{7}$} & \gate[2]{G_{7}} &  & \qw & \qw & \qw & \qw & \qw & \qw \\
\lstick{$q_{8}$} &  & \qw & \qw & \qw & \qw & \qw & \qw & \qw
\end{quantikz}
\end{adjustbox}
\end{subfigure}%
\hfill
\begin{subfigure}[t]{0.5\textwidth}
\centering
\caption{Group-local, $N-K=4$ rotations}
\label{fig:cs-givens-b}
\begin{adjustbox}{max width=\linewidth}
\begin{quantikz}[row sep=0.16cm, column sep=0.3cm]
\lstick{$q_{1}=\alpha_1$} & \qw & \gate[2]{G_{1}} & \rstick[3]{$\mathcal G_1$} \\
\lstick{$q_{2}$} & \gate[2]{G_{2}} &  &  \\
\lstick{$q_{3}$} &  & \qw &  \\
\lstick{$q_{4}=\alpha_2$} & \gate[2]{G_{3}} & \qw & \rstick[2]{$\mathcal G_2$} \\
\lstick{$q_{5}$} &  & \qw &  \\
\lstick{$q_{6}=\alpha_3$} & \gate[2]{G_{4}} & \qw & \rstick[2]{$\mathcal G_3$} \\
\lstick{$q_{7}$} &  & \qw &  \\
\lstick{$q_{8}=\alpha_4$} & \qw & \qw & \rstick{$\mathcal G_4$}
\end{quantikz}
\end{adjustbox}
\end{subfigure}
\vspace{10pt}
\begin{subfigure}[t]{\linewidth}
\centering
\caption{Routed, $n_{\mathrm{win}}=\lvert\mathcal G_{(1)}\rvert+\lvert\mathcal G_{(2)}\rvert-2=3$ rotations, shown for a row with $\{g,g'\}=\{1,3\}$}
\label{fig:cs-givens-c}
\vspace{10pt}
\begin{adjustbox}{max width=\linewidth}
\begin{quantikz}[row sep=0.3cm, column sep=0.55cm]
\lstick{$d_{3,1}$} & \ctrl{2}\gategroup[10,steps=4,style={dashed,rounded corners,inner xsep=4pt},background]{$P_{g,g'}$} & \ctrl{3} & \qw & \qw & \qw\gategroup[10,steps=2,style={dashed,rounded corners,inner xsep=4pt},background]{$U_W$} & \qw & \qw\gategroup[10,steps=4,style={dashed,rounded corners,inner xsep=4pt},background]{$P_{g,g'}^{\dagger}$} & \qw & \ctrl{3} & \ctrl{2} & \qw \\
\lstick{$d_{3,2}$} & \qw & \qw & \ctrl{4} & \ctrl{5} & \qw & \qw & \ctrl{5} & \ctrl{4} & \qw & \qw & \qw \\
\lstick{$q_{1}$} & \swap{5} & \qw & \qw & \qw & \qw & \gate[2]{\phi_{1}} & \qw & \qw & \qw & \swap{5} & \rstick[3]{$W_1=\mathcal G_{(1)}$} \\
\lstick{$q_{2}$} & \qw & \swap{5} & \qw & \qw & \gate[2]{\phi_{2}} &  & \qw & \qw & \swap{5} & \qw &  \\
\lstick{$q_{3}$} & \qw & \qw & \qw & \qw &  & \qw & \qw & \qw & \qw & \qw &  \\
\lstick{$q_{4}$} & \qw & \qw & \swap{2} & \qw & \gate[2]{\phi_{3}} & \qw & \qw & \swap{2} & \qw & \qw & \rstick[2]{$W_2=\mathcal G_{(2)}$} \\
\lstick{$q_{5}$} & \qw & \qw & \qw & \swap{2} &  & \qw & \swap{2} & \qw & \qw & \qw &  \\
\lstick{$q_{6}$} & \targX{} & \qw & \targX{} & \qw & \qw & \qw & \qw & \targX{} & \qw & \targX{} & \rstick[2]{$\mathcal G_3\in\mathcal R$} \\
\lstick{$q_{7}$} & \qw & \targX{} & \qw & \targX{} & \qw & \qw & \targX{} & \qw & \targX{} & \qw &  \\
\lstick{$q_{8}$} & \qw & \qw & \qw & \qw & \qw & \qw & \qw & \qw & \qw & \qw & \rstick{$\mathcal G_4$}
\end{quantikz}
\end{adjustbox}
\end{subfigure}
\caption{The rotation layer $U_\theta$ of the three circuits in Table~\ref{tab:cs-cost}, for $N=8$ orbitals in $K=4$ groups, $\mathcal G_1=\{q_1,q_2,q_3\}$, $\mathcal G_2=\{q_4,q_5\}$, $\mathcal G_3=\{q_6,q_7\}$ and the singleton $\mathcal G_4=\{q_8\}$, with anchors $\alpha_g$ on the first qubit of each group. Each $G_j$ (or $\phi_j$) is one Givens rotation on adjacent qubits, with its angle read from the rot register by phase-gradient addition as in Ref.~\cite{von2021quantum}. In every panel the bond farthest from the anchor acts first and the anchor bond last, so that $U_\theta^\dagger\gamma_{\alpha_g}U_\theta=\gamma_{\vec u}$.
(a)~The chain of Ref.~\cite{von2021quantum} rotates the single anchor $q_1$ into a vector on all $N$ orbitals: $N-1=7$ angles per row and $7$ rotations in sequence.
(b)~The group-local layer of the contextual circuit. The bonds $(q_3,q_4)$, $(q_5,q_6)$ and $(q_7,q_8)$ cross a group boundary and have no gate, and the singleton $\mathcal G_4$ has none, which leaves $n_{\mathrm{Givens}}=N-K=4$ angles. Chains in different groups act on disjoint qubits and run in parallel. A row activates at most two groups, $g$ and $g'$, and the angles of the other groups are zero.
(c)~The routed layer $P_{g,g'}^{\dagger}U_WP_{g,g'}$ of Figure~\ref{fig:cs-window} (Section~\ref{sec:cs-routing}). The two largest groups are the windows, $W_1=\mathcal G_1$ and $W_2=\mathcal G_2$, and never move. The singleton is never routed, so $\mathcal R=\{\mathcal G_3\}$ and $n_{\mathrm{route}}=2$. Each qubit of $\mathcal G_3$ has one Fredkin gate into $W_1$ (flag $d_{3,1}$) and one into $W_2$ (flag $d_{3,2}$), matched from the anchor outward. The flags are $2|\mathcal R|=2$ one-hot bits of the row written by $DD_p$, so they occupy $k_r\cdot 2|\mathcal R|$ qubits of the angle-output register (Table~\ref{tab:cs-qubits}). $P_{g,g'}$ has $2n_{\mathrm{route}}=4$ Fredkins and over a step $c_{\mathrm{route}}=16n_{\mathrm{route}}=32$ Toffolis. On the row shown, $\mathcal G_{(2)}$ is not active, so $\mathcal G_3$ is sent to $W_2$: $d_{3,2}=1$, $d_{3,1}=0$, and $\phi_3$ carries the angle of $\mathcal G_3$ while $\phi_1,\phi_2$ carry those of $\mathcal G_1$. On a row that activates $\mathcal G_2$ and $\mathcal G_3$, $\mathcal G_3$ goes to $W_1$ instead. Only the $3$ window angles are stored, against $4$ in (b) and $7$ in (a).}
\label{fig:cs-givens}
\end{figure*}
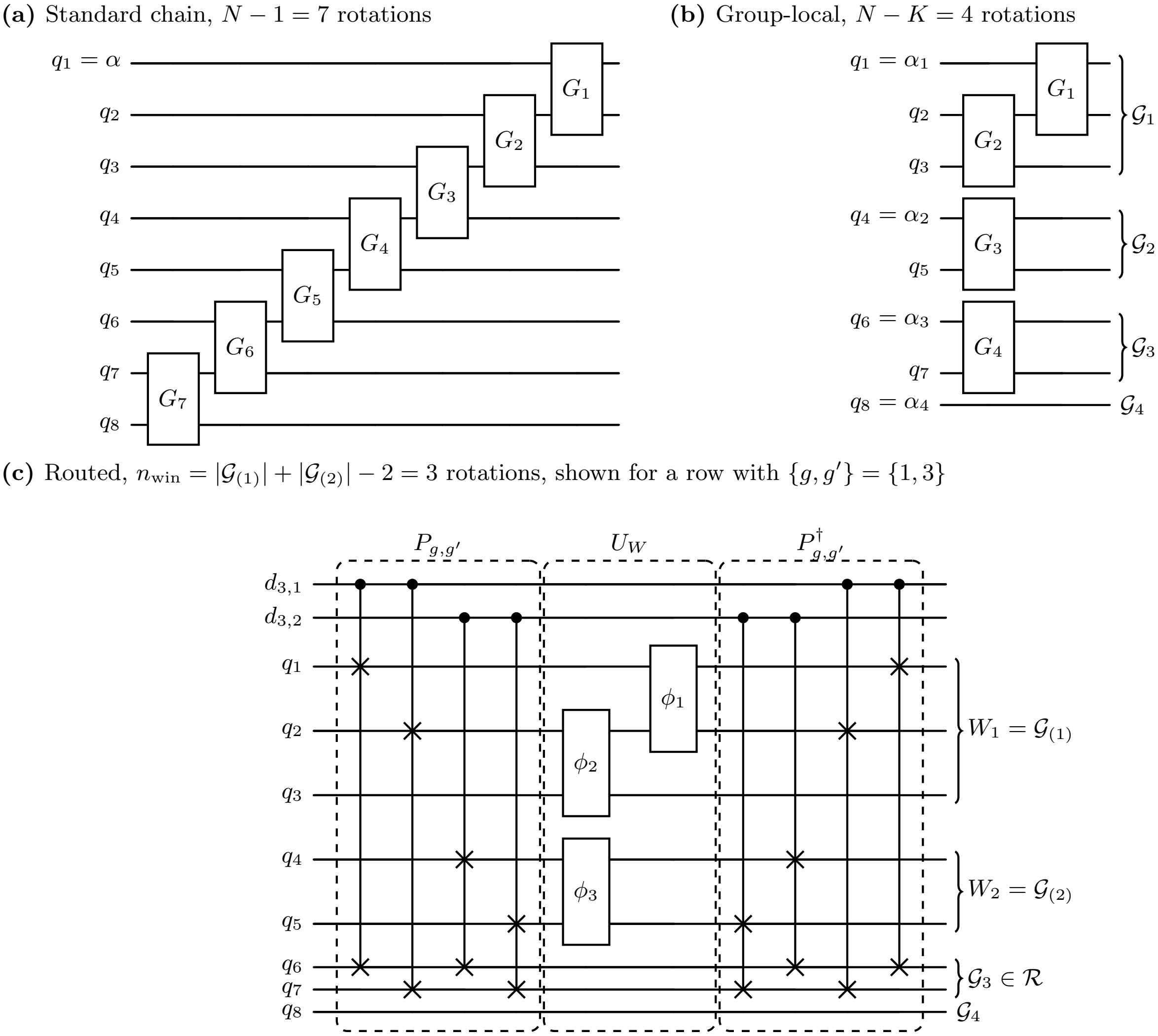

The select of Figure~\ref{fig:cs-B-detail} is based on \cite[Fig 14]{babbush2018encoding} and
runs as follows. The lookup $DD_p$ writes the angle row and the labels $g,g'$; for a type-0 row $g'=g$. The spin swap of Eq.~(66) of Ref.~\cite{von2021quantum} moves the selected spin into $\mathrm{sys}_\uparrow$. The rotation layer $U_\theta$ contains the $n_{\mathrm{Givens}}$ within-group Givens rotations, with angles read from the rot register (Figure~\ref{fig:cs-givens}). Angles outside the active groups are zero, so for a type-1 row the layer is $U_{\vec a_i}U_{\vec b_i}$. The centre follows, and the rotations, the spin swap and the lookup are then undone.

The centre uses the identity
\begin{equation}
    \label{eq:centre-swap}
    (-1)^x\,\gamma_{\alpha_g,x}\gamma_{\alpha_{g'},1-x}
    =
    \begin{cases}
        \gamma_{\alpha_g,0}\,\gamma_{\alpha_{g'},1}, & x=0,\\
        \gamma_{\alpha_{g'},0}\,\gamma_{\alpha_g,1}, & x=1.
    \end{cases}
\end{equation}
A controlled swap of the label registers on $x$ (see Figure \ref{fig:cs-B-detail}) therefore reduces the centre to the fixed product $\mathrm{Sel}_0[g]\,\mathrm{Sel}_1[g']$ and produces the relative sign of Eq.~\eqref{eq:pair-form} at the same time, because the two Majoranas anticommute:
\begin{equation}
    \gamma_{\alpha_{g'},0}\,\gamma_{\alpha_g,1} = -\,\gamma_{\alpha_g,1}\,\gamma_{\alpha_{g'},0}.
\end{equation}
On a type-0 row $g'=g$, so the label swap acts trivially for either value of $x$, and the product is $\gamma_{\alpha_g,0}\gamma_{\alpha_g,1}=iZ_{\alpha_g}$. The sign qubit receives a $Z$, which acts only on type-0 rows. The common factor $i$ is an $S$ gate on the copy control $c$ (Figure~\ref{fig:cs-B-detail}). When $c=\ket{1}$ the centre applied on that row is $-Z_{\alpha_g}$.

\subsubsection{Selected Majorana}
\begin{figure}[h]
\centering
\begin{quantikz}[row sep=0.22cm, column sep=0.25cm]
\lstick{$g$} & \qw & \gate{=1}\vqw{2} & \gate{=1}\vqw{1} & \qw & \gate{=2}\vqw{4} & \gate{=2}\vqw{1} & \qw & \gate{=3}\vqw{6} & \gate{=3}\vqw{1} & \qw \\
\lstick{acc $\lvert0\rangle$} & \gate{X} & \qw & \targ{} & \ctrl{2} & \qw & \targ{} & \ctrl{4} & \qw & \targ{} & \rstick{$\lvert0\rangle$}\qw \\
\lstick{$\alpha_1$} & \qw & \gate{P} & \qw & \gate{Z} & \qw & \qw & \qw & \qw & \qw & \qw \\
\lstick{$\mathcal G_1\setminus\alpha_1$} & \qw & \qw & \qw & \gate{Z} & \qw & \qw & \qw & \qw & \qw & \qw \\
\lstick{$\alpha_2$} & \qw & \qw & \qw & \qw & \gate{P} & \qw & \gate{Z} & \qw & \qw & \qw \\
\lstick{$\mathcal G_2\setminus\alpha_2$} & \qw & \qw & \qw & \qw & \qw & \qw & \gate{Z} & \qw & \qw & \qw \\
\lstick{$\alpha_3$} & \qw & \qw & \qw & \qw & \qw & \qw & \qw & \gate{P} & \qw & \qw \\
\lstick{$\mathcal G_3\setminus\alpha_3$} & \qw & \qw & \qw & \qw & \qw & \qw & \qw & \qw & \qw & \qw
\end{quantikz}
\caption{$\mathrm{Sel}_P$ for $G=3$. A box ``$=\!h$'' is the one-hot leaf of the unary iteration for label $h$, and these leaves are the only non-Clifford part of the circuit. The unary iteration turns the $\lceil\log_2 G\rceil$-bit label into one-hot flags at a cost of $G-1$ Toffolis ($4G-4$ $T$ gates) and $\lceil\log_2 G\rceil$ ancilla qubits \cite[Figs.~7 and~9]{babbush2018encoding}. In this one-hot encoding the controlled $P$, the accumulator CNOT and the $Z$ fan-out are Clifford. The last group needs no $Z$ layer.}
\label{fig:cs-sel}
\end{figure}
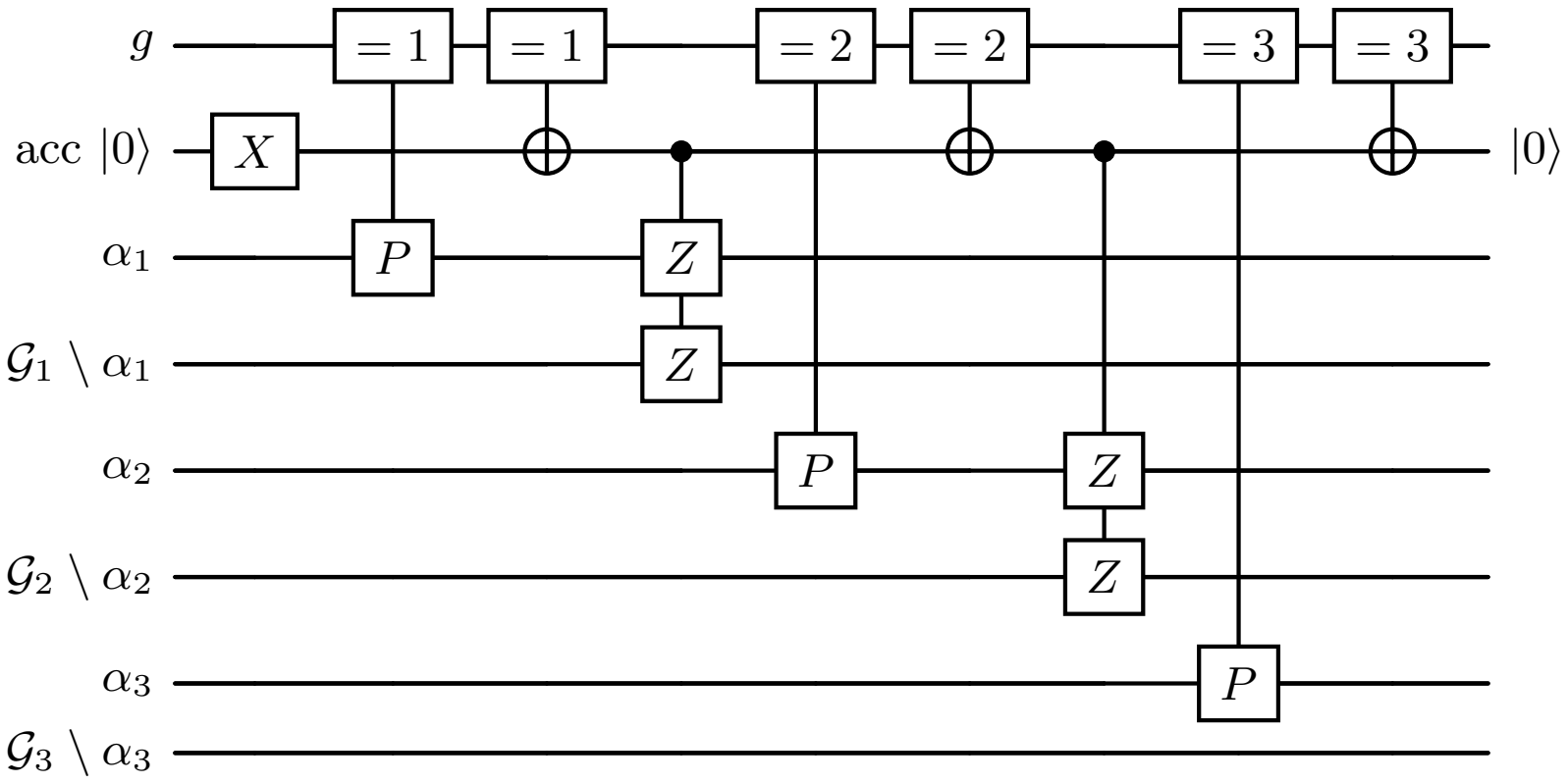

Each selection applies a fixed Pauli $P$ to the anchor of the group named by its label register,
\begin{equation}
    \mathrm{Sel}_P=\sum_{h=1}^{G}\lvert h\rangle\langle h\rvert\otimes
    Z_{<\alpha_h}P_{\alpha_h},
    \qquad
    \mathrm{Sel}_0:\ P=X,\quad \mathrm{Sel}_1:\ P=Y.
\end{equation}
Groups are contiguous, so $Z_{<\alpha_h}$ acts on every qubit of the groups $1,\ldots,h-1$. The circuit is a unary iteration over $h$, as in the selected Majorana operators of Ref.~\cite{babbush2018encoding}, with an accumulator qubit equal to $[g>h]$ after step $h$ (Figure~\ref{fig:cs-sel}). At step $h$, the one-hot leaf for $g=h$ applies a controlled $P$ to $\alpha_h$ and flips the accumulator, and the accumulator then applies $Z$ to every qubit of $\mathcal G_h$. The accumulator returns to $\ket{0}$. All leaf operations are Clifford.

Looking at Figure \ref{fig:cs-sel} in more detail, the accumulator starts in $\ket{1}$ and is on for every group before the selected one; those earlier groups are exactly the qubits of $Z_{<\alpha_g}$. Walking through the groups from the left, at group $h$:
\begin{itemize}
    \item if $g=h$, apply $P$ to the anchor of that group, then flip the accumulator to $\ket{0}$;
    \item then, if the accumulator is still $\ket{1}$, apply $Z$ to every qubit of group $h$.
\end{itemize}
For example, take $g=2$. The leaf $=\!1$ does not fire, the accumulator is still on, and every qubit of group $1$ receives a $Z$. The leaf $=\!2$ fires, so $P$ is applied to the anchor of group $2$ and the accumulator turns off before the $Z$ layer of group $2$. Group $3$ is passed. The result is $Z$ on group $1$ and $P$ on $\alpha_2$, which is $Z_{<\alpha_2}P_{\alpha_2}$. The matching leaf always flips the accumulator, so it ends in $\ket{0}$.

In the full select (Figure~\ref{fig:cs-B-detail}), when $g'=g$ both Majoranas use the same anchor $\alpha_g$. The Jordan--Wigner strings $Z_{<\alpha_g}$ are the same for both and cancel. The circuit applies $\mathrm{Sel}_1$ first and then $\mathrm{Sel}_0$, so the two selections give $X_{\alpha_g}Y_{\alpha_g}=iZ_{\alpha_g}$. The $S$ gate on $c$ multiplies this by $i$ when $c=\ket{1}$, which is $-Z_{\alpha_g}$.

In the previous eight-orbital example, relabel the groups $\mathcal A=\{0,1\}$, $\mathcal B=\{2,3\}$, $\mathcal C=\{4,5\}$ and $\mathcal D=\{6,7\}$ by $g=1,2,3,4$, with anchors $0,2,4,6$. A type-1 row of $L^{(0,1)}$ coupling $\mathcal A\leftrightarrow\mathcal B$ loads $g=1$ and $g'=2$. The unsigned centre $C$ of Eq.~\eqref{eq:centre} is $-iY_0Z_1Y_2$ for $x=0$ and $+iX_0Z_1X_2$ for $x=1$. The circuit applies $(-1)^xC$, so at $x=1$ the operator produced by $\mathrm{Sel}_0\mathrm{Sel}_1$ after the label swap is $-iX_0Z_1X_2$. A row of $L^{(1,1)}$ coupling $\mathcal A\leftrightarrow\mathcal C$ loads $g=1$ and $g'=3$. Its centre is $-iY_0Z_1Z_2Z_3Y_4$ for $x=0$ and $-iX_0Z_1Z_2Z_3X_4$ after the sign for $x=1$, and the $Z$ string on the whole of $\mathcal B$ is the $Z$ fan-out of group 2 in $\mathrm{Sel}_1$ (for $x=0$; in $\mathrm{Sel}_0$ for $x=1$, when the labels are exchanged). On a type-0 row with $g=g'=1$ the two selections give $iZ_0$. The $S$ gate on $c$ multiplies each of these by $i$ when $c=\ket{1}$.

\subsubsection{Routing windows}
\label{sec:cs-routing}

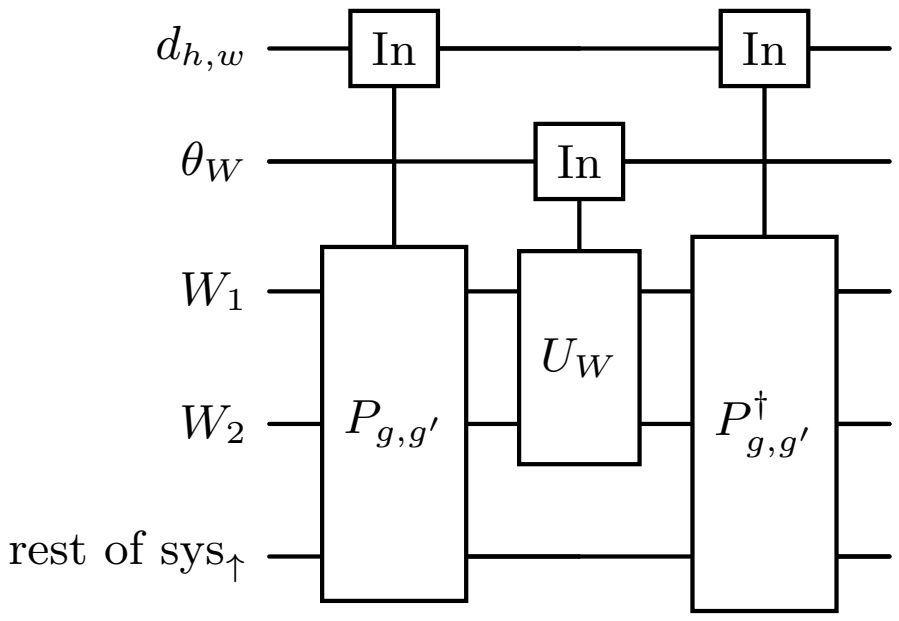
\begin{figure}[t]
\centering
\begin{quantikz}[row sep=0.25cm, column sep=0.35cm]
\lstick{$d_{h,w}$} & \gate{\mathrm{In}}\vqw{2} & \qw & \gate{\mathrm{In}}\vqw{2} & \qw \\
\lstick{$\theta_W$} & \qw & \gate{\mathrm{In}}\vqw{1} & \qw & \qw \\
\lstick{$W_1$} & \gate[3]{P_{g,g'}} & \gate[2]{U_{W}} & \gate[3]{P_{g,g'}^{\dagger}} & \qw \\
\lstick{$W_2$} & & & & \qw \\
\lstick{rest of $\mathrm{sys}_\uparrow$} & & \qw & & \qw
\end{quantikz}
\caption{Windowed rotation layer, Eq.~\eqref{eq:window}. $P_{g,g'}$ acts on all of $\mathrm{sys}_\uparrow$ and, controlled on the destination flags $d_{h,w}$ loaded by $DD_p$, moves the active groups of $\mathcal R$ into $W_1$ and $W_2$. $U_W$ uses the $|\mathcal G_{(1)}|+|\mathcal G_{(2)}|-2$ stored angles $\theta_W$, and $P_{g,g'}^{\dagger}$ returns the groups before the centre. In Figure \ref{fig:cs-B-detail}, $U_\theta$ is replaced by this primitive, $P_{g,g'}^{\dagger}U_WP_{g,g'}$, and $U_\theta^\dagger$ by $P_{g,g'}^{\dagger}U_W^{\dagger}P_{g,g'}$. Figure \ref{fig:cs-givens-c} draws this primitive gate by gate for an eight-orbital example.}
\label{fig:cs-window}
\end{figure}

The zero slots in the angle row can be removed by a conjugation of the same kind as the spin swaps of Eq.~(66) of Ref.~\cite{von2021quantum}. The windows are the qubits of the two largest groups, $W_1=\mathcal G_{(1)}$ and $W_2=\mathcal G_{(2)}$, so these two groups never move. A singleton has no Givens bond, so it is never routed either. Only the groups
\begin{equation}
    \mathcal R=\{h:\ |\mathcal G_h|\ge2,\ h\neq(1),(2)\},
    \qquad
    n_{\mathrm{route}}=\sum_{h\in\mathcal R}|\mathcal G_h|,
\end{equation}
are moved. The active groups of a row are placed by a fixed rule. An active group $h\in\mathcal R$ goes to $W_2$ when $\mathcal G_{(2)}$ is not active, and to $W_1$ otherwise. When both active groups lie in $\mathcal R$, the larger goes to $W_1$ and the other to $W_2$; for a type-1 row the order of the pair is free, because Eq.~\eqref{eq:pair-form} is symmetric under $\vec a_i\leftrightarrow\vec b_i$. Each window is at least as large as any group placed on it. The destination is a classical function of the row, so $DD_p$ also writes one-hot destination flags $d_{h,w}$ for $h\in\mathcal R$ and $w\in\{1,2\}$, at most two of which are set. The permutation $P_{g,g'}$ of the qubits of $\mathrm{sys}_\uparrow$ is the product, over $h\in\mathcal R$, $w\in\{1,2\}$ and orbitals $i$ of $\mathcal G_h$ from the anchor outward, of the Fredkin gates
\begin{equation}
    \mathrm{CSWAP}\bigl(d_{h,w};\, q_i(\mathcal G_h),\, q_i(W_w)\bigr),
\end{equation}
where $q_i(W_w)$ is the $i$th qubit among the first $|\mathcal G_h|$ qubits of window $w$. Each Fredkin is one Toffoli. A flag in $\lvert0\rangle$ still leaves its Fredkin in the circuit, so one permutation contains $2n_{\mathrm{route}}$ of them even though at most two flags are set. Only a destination that no row uses can be removed. The swaps whose flags are set act on disjoint qubits, so the order of the product does not matter.

Each Givens gate is a rotation on two adjacent qubits with no Jordan--Wigner string, and $P_{g,g'}$ maps adjacent qubits of a group onto adjacent qubits of a window. Hence
\begin{equation}
    \label{eq:window}
    P_{g,g'}^{\dagger}\,U_{W}\,P_{g,g'}
    =
    U_{\mathcal G_g}\,U_{\mathcal G_{g'}},
    \qquad
    U_W=U_{W_1}U_{W_2},
\end{equation}
where $U_{W_1}$ and $U_{W_2}$ are the rotation layers on the windows, and $U_{\mathcal G_{g'}}$ is absent on a type-0 row. Window slots not covered by the placed groups, and the whole of a window that receives no group, carry zero angles. Each row therefore stores $|\mathcal G_{(1)}|+|\mathcal G_{(2)}|-2$ angles in place of $n_{\mathrm{Givens}}$.

In Figure~\ref{fig:cs-B-detail}, $U_\theta$ is replaced by $P_{g,g'}^{\dagger}U_WP_{g,g'}$ and $U_\theta^\dagger$ by $P_{g,g'}^{\dagger}U_W^{\dagger}P_{g,g'}$ (Figure~\ref{fig:cs-window}). The centre stays outside the conjugation: its $Z$ strings are defined in the original Jordan--Wigner order, so $P_{g,g'}$ is undone before $\mathrm{Sel}_1$ and $\mathrm{Sel}_0$ are applied. The spin swaps of Eq.~(66) act on whole spin registers and are unaffected. The permutation is built from at most $2n_{\mathrm{route}}$ swaps controlled on the loaded flags; its cost is given in Section~\ref{sec:cs-cost}.

\subsection{Projection onto the contextual subspace}
\label{sec:cs-projection}

The walk of Figure~\ref{fig:cs-walk} block-encodes $H'_{\mathrm{CS}}$. Under Eq.~\eqref{eq:spin-symmetric} this operator commutes with every stabilizer, and a system register prepared in the joint eigenspace stays there. When the equation fails, a kept spatial integral still generates spin sectors that anticommute with some $S_i$. One application of $\mathrm{SELECT}$ can leave the sector. The square in Eq.~\eqref{eq:hcs1} can return, and the contextual Hamiltonian is the projected operator $\Pi H'_{\mathrm{CS}}\Pi$, with $\Pi$ the projector of Section~\ref{sec:cs-survive}.

The projector wraps the product $\mathcal{B}[A_r]\,R_{\mathrm{in}}\,\mathcal{B}[A_r]$, not either factor alone. The centre of a type-0 branch, Eq.~\eqref{eq:type0-select}, is $iZ$ on one anchor, but the branch is that centre conjugated by a Givens chain over the whole group; when Eq.~\eqref{eq:spin-symmetric} fails a group can contain orbitals of different colour for one spin, and the branch then need not commute with every stabilizer. A type-1 branch, Eq.~\eqref{eq:type1-select}, is one hop between two groups. That hop anticommutes with the stabilizers in its syndrome, while the product of two such hops commutes with all of them. Replacing an anticommuting $\mathrm{SELECT}$ by the identity, or projecting inside one copy of $\mathcal{B}[A_r]$, deletes the type-1 square. Checking the syndrome after both copies keeps it. On the one-body branch of Figure~\ref{fig:cs-walk} the bit $f_1$ remains $\ket{0}$, the second copy is the identity, and the same outer check projects the single application.

A stabilizer that commutes with every term generated by the spatial factors is already a symmetry of $H'_{\mathrm{CS}}$, in the same sense as $N_\alpha$ and $N_\beta$. The initial state fixes its eigenvalue, and it is not flagged. Not every remaining stabilizer needs a flag either. Write $H'_{\mathrm{CS}}=\sum_jc_jP_j$ in Pauli strings, and for each $P_j$ let $\chi_j\in\mathrm{GF}(2)^{|\mathcal{S}|}$ be its anticommutation pattern, $(\chi_j)_i=1$ when $S_iP_j=-P_jS_i$. With flags on a set $\mathcal F$ of stabilizers the encoded block is $\sum_{\vec s}\Pi_{\vec s}H'_{\mathrm{CS}}\Pi_{\vec s}$, with $\vec s$ running over the eigenvalues of the stabilizers in $\mathcal F$ (derived below), and $\Pi_{\vec s}P_j\Pi_{\vec s}$ is nonzero only when $P_j$ commutes with every stabilizer in $\mathcal F$. The individual copies of $\mathcal B[A_r]$ may leave the sector; only the terms of $H'_{\mathrm{CS}}$, i.e. the products the pair of copies produces, enter. The flags therefore enforce every stabilizer exactly when $\mathcal F$ meets the support of every nonzero pattern i.e. no term with $\chi_j\neq0$ may commute with all of $\mathcal F$.

One such set comes from row-reducing $\{\chi_j\}$ over GF(2). Its pivot columns are a subset $\mathcal F$ of the original stabilizers, with
\begin{equation}
\label{eq:nF}
    n_F=\lvert\mathcal F\rvert=\mathrm{rank}_{\mathrm{GF}(2)}\{\chi_j\}.
\end{equation}
Every pattern in the span is a combination of the reduced rows, and its entry on the pivot of a row is the coefficient of that row, so a nonzero pattern is nonzero on at least one stabilizer in $\mathcal F$. A term that commutes with every flagged stabilizer therefore commutes with every $S_i$. The flagged stabilizers are original stabilizers, not products, so each flag is still the parity of one support. The stabilizers outside $\mathcal F$ that anticommute with some term are not symmetries of $H'_{\mathrm{CS}}$, but they are symmetries of the projected block below, and the initial state fixes their eigenvalues. The number of stabilizers that anticommute with at least one term is an upper bound on $n_F$. The pivot set is sufficient but not necessarily the smallest, as any set that meets every nonzero pattern works, and a minimum such set can be smaller than the rank.

The mechanism appears already on two spatial orbitals. Order the qubits as $q_{2p}=p\alpha$ and $q_{2p+1}=p\beta$, and take three independent stabilizers,
\begin{equation}
S_1=Z_0Z_1Z_3,\qquad S_2=Z_0Z_1Z_2,\qquad S_3=Z_0Z_1 .
\end{equation}
The colours are $c_{0\alpha}=c_{0\beta}=(1,1,1)$, $c_{1\alpha}=(0,1,0)$ and $c_{1\beta}=(1,0,0)$. The offset $c_{p\alpha}\oplus c_{p\beta}$ is $(0,0,0)$ for orbital 0 and $(1,1,0)$ for orbital 1, so Eq.~\eqref{eq:spin-symmetric} fails. The two hop syndromes are
\begin{equation}
s(0\alpha,1\alpha)=(1,0,1),\qquad s(0\beta,1\beta)=(0,1,1).
\end{equation}
Both are nonzero, so $h_{01}$, $(01|00)$ and $(01|11)$ are removed in every sector. The integral $(01|01)$ is kept, because its $\alpha\alpha$ and $\beta\beta$ sectors have equal syndromes. Through $E_{01}E_{01}$ the spatial tensor also generates the mixed sectors $a_{0\alpha}^\dagger a_{1\alpha}a_{0\beta}^\dagger a_{1\beta}$ and its partners. Their odd support is $\{q_0,q_1,q_2,q_3\}$, and these are the only terms of $H'_{\mathrm{CS}}$ that anticommute with a stabilizer:
\begin{table}[h]
\centering
\begin{tabular}{l|lll}
\hline
terms of $H'_{\mathrm{CS}}$ & $S_{1}$ & $S_{2}$ & $S_{3}$ \\ \hline
$(01|01)$, $\alpha\alpha$ and $\beta\beta$ sectors & $0$ & $0$ & $0$ \\
$(01|01)$, $\alpha\beta$ and $\beta\alpha$ sectors ($XXYY$, $XYYX$, $YXXY$, $YYXX$) & $1$ & $1$ & $0$
\end{tabular}
\end{table}

\noindent $S_3$ commutes with every term, so it is a symmetry of $H'_{\mathrm{CS}}$ and needs no flag. $S_1$ and $S_2$ both anticommute with the mixed sectors, but their columns are equal, the rank is one, and the pivot gives $\mathcal F=\{S_1\}$ and $n_F=1$, against two anticommuting stabilizers. In the circuit this is the type-1 square of the factor with $L_{01}=L_{10}\neq0$: each copy of $\mathcal B[A_r]$ applies one hop, of either spin, and each hop anticommutes with a stabilizer. When both copies pick the same spin the pair returns to the sector (pattern $(1,0,1)\oplus(1,0,1)=0$, and likewise for $\beta$) and the flag on $S_1$ returns to $\ket{0}$. When they pick opposite spins the pattern is $(1,0,1)\oplus(0,1,1)=(1,1,0)$, the flag on $S_1$ ends in $\ket{1}$, and the term is removed. Removing it also restores $S_2$, which was never measured. For this example $n_F=1$ with a flag for $S_1$.

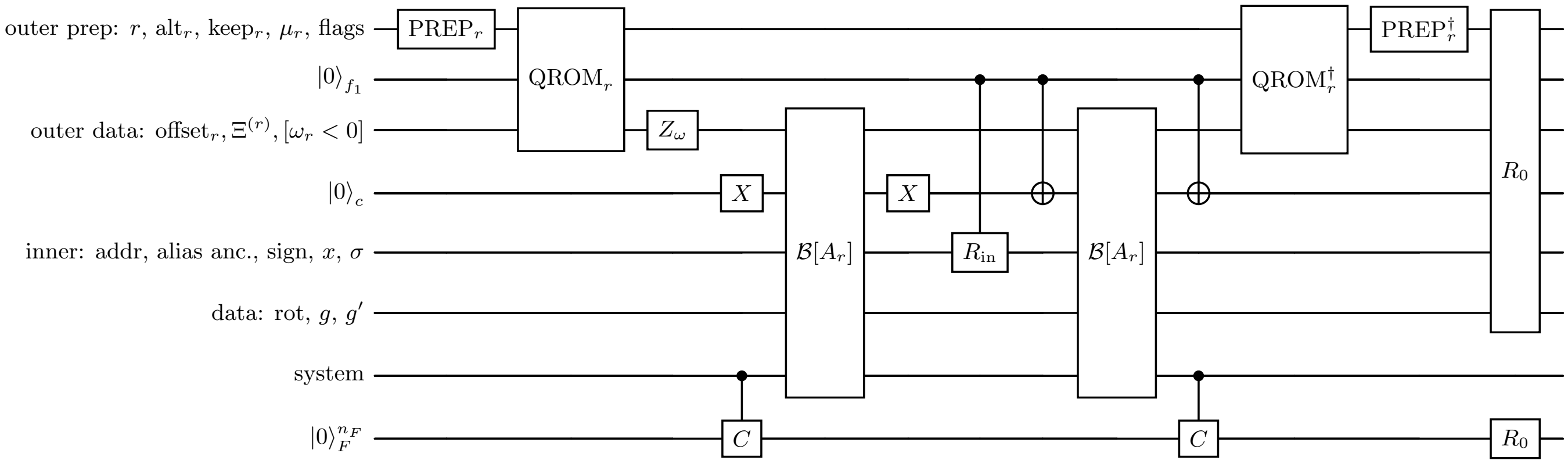
\begin{figure*}[b]
\centering
\begin{adjustbox}{max width=\textwidth}
\begin{quantikz}[row sep=0.3cm, column sep=0.32cm]
\lstick{outer prep: $r$, alt$_{r}$, keep$_{r}$, $\mu_r$, flags} & \gate{\mathrm{PREP}_{r}} & \gate[3]{\mathrm{QROM}_r} & \qw & \qw & \qw & \qw & \qw & \qw & \qw & \qw & \gate[3]{\mathrm{QROM}_r^{\dagger}} & \gate{\mathrm{PREP}_{r}^{\dagger}} & \gate[6]{R_{0}} & \qw \\
\lstick{$\ket{0}_{f_1}$} & \qw & & \qw & \qw & \qw & \qw & \ctrl{3} & \ctrl{2} & \qw & \ctrl{2} & & \qw & & \qw \\
\lstick{outer data: $\mathrm{offset}_r,\Xi^{(r)},[\omega_r<0]$} & \qw & & \gate{Z_{\omega}} & \qw & \gate[5]{\mathcal B[A_r]} & \qw & \qw & \qw & \gate[5]{\mathcal B[A_r]} & \qw & & \qw & & \qw \\
\lstick{$\ket{0}_{c}$} & \qw & \qw & \qw & \gate{X} & & \gate{X} & \qw & \targ{} & & \targ{} & \qw & \qw & & \qw \\
\lstick{inner: addr, alias anc., sign, $x$, $\sigma$} & \qw & \qw & \qw & \qw & & \qw & \gate{R_{\mathrm{in}}} & \qw & & \qw & \qw & \qw & & \qw \\
\lstick{data: rot, $g$, $g'$} & \qw & \qw & \qw & \qw & & \qw & \qw & \qw & & \qw & \qw & \qw & & \qw \\
\lstick{system} & \qw & \qw & \qw & \ctrl{1} & & \qw & \qw & \qw & & \ctrl{1} & \qw & \qw & \qw & \qw \\
\lstick{$\ket{0}^{n_F}_{F}$} & \qw & \qw & \qw & \gate{C} & \qw & \qw & \qw & \qw & \qw & \gate{C} & \qw & \qw & \gate{R_{0}} & \qw
\end{quantikz}
\end{adjustbox}
\caption{The walk step of Figure~\ref{fig:cs-walk} with the stabilizer projection. Every wire above the system is that figure, including $\mathrm{PREP}_r$, $\mathrm{QROM}_r$, $Z_\omega$, the copy control $c$, $f_1$, $R_{\mathrm{in}}$ and the two copies of $\mathcal{B}[A_r]$ (Figure~\ref{fig:cs-B-detail}). $F$ contains $n_F$ qubits, one per flagged stabilizer in $\mathcal F$ (Eq.~\eqref{eq:nF}). $C$ is the parity of Figure~\ref{fig:cs-proj-parity}, applied once for each of those qubits. The first $C$ writes the incoming syndrome into $F$, and the second adds the outgoing syndrome, so a flag returns to $\ket{0}$ when its stabilizer eigenvalue is unchanged by the pair. The two boxes labelled $R_0$ are one reflection, the $R_0$ of Figure~\ref{fig:cs-walk} extended to the flags and not applied to the system. On the one-body branch $f_1$ remains $\ket{0}$, the second copy applies $I$, and the second $C$ reads the system after the single application.}
\label{fig:cs-proj}
\end{figure*}

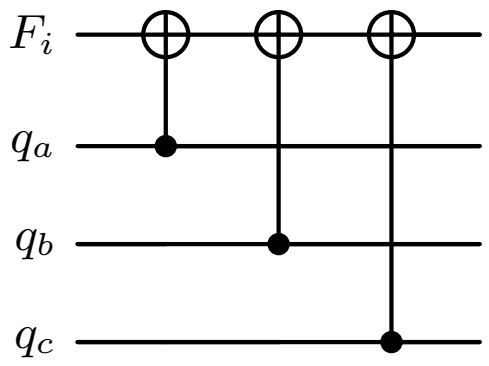
\begin{figure}[t]
\centering
\begin{quantikz}[column sep=0.42cm]
\lstick{$F_i$} & \targ{} & \targ{} & \targ{} & \qw \\
\lstick{$q_a$} & \ctrl{-1} & \qw & \qw & \qw \\
\lstick{$q_b$} & \qw & \ctrl{-2} & \qw & \qw \\
\lstick{$q_c$} & \qw & \qw & \ctrl{-3} & \qw
\end{quantikz}
\caption{One flag of $C$. The qubits $q_a,q_b,q_c$ are the support of $S_i$, and the pattern repeats for every qubit on which $S_i$ acts as $Z$. The same ladder onto the same flag $F_i$ is applied before the first copy and after the second copy of $\mathcal{B}[A_r]$ in Figure~\ref{fig:cs-proj}.}
\label{fig:cs-proj-parity}
\end{figure}

The flag register $F$ holds $n_F$ qubits, one for each stabilizer in $\mathcal F$. A flag is not an ancilla of a system qubit. Every system qubit in the support of $S_i$ controls the same flag, which is the ladder $C$ of Figure~\ref{fig:cs-proj-parity}. Figure~\ref{fig:cs-proj} is the walk step of Figure~\ref{fig:cs-walk} with that register added on the system. $C$ writes the incoming syndrome into $F$ in the column that sets $c=\ket{1}$, immediately before the first $\mathcal{B}[A_r]$. The same $C$ is applied again in the column that clears $c$, immediately after the second copy, and adds the outgoing syndrome to $F$. Each flag therefore ends in $\ket{0}$ exactly when its stabilizer has the same eigenvalue after the pair as before it. $R_{\mathrm{in}}$ is unchanged and still reflects only the inner ancilla. The outer reflection $R_0$ is the same gate as in Figure~\ref{fig:cs-walk}, extended to $F$ and still not acting on the system, so the encoded block is the joint matrix element in which every ancilla and every flag is $\ket{0}$. That matrix element is $\sum_{\vec s}\Pi_{\vec s}H'_{\mathrm{CS}}\Pi_{\vec s}/\lambda$, where $\Pi_{\vec s}$ projects onto the joint eigenspace with eigenvalues $\vec s$ of the flagged stabilizers and $\Pi=\Pi_{\vec\nu}$. The normalization $\lambda$ of Eq.~\eqref{eq:alpha} is unchanged: the extra terms still contribute to $\lambda$.

The encoded operator is block diagonal in the stabilizer sectors and commutes with every $S_i$. A system register prepared in the sector $\vec\nu$ therefore stays in it, and phase estimation returns the eigenvalues of $\Pi H'_{\mathrm{CS}}\Pi=\Pi H\Pi$. This is the same requirement on the initial state as in the spin-symmetric case.

One register is enough, and it keeps the walk a qubitization. The circuit applies $C$ on both sides of the Hermitian product $\mathcal{B}[A_r]R_{\mathrm{in}}\mathcal{B}[A_r]$, and $C^2=I$, so the prepare--select--unprepare $U$ of Figure~\ref{fig:cs-proj} is still Hermitian and $U^2=I$. Recording the incoming syndrome in one register $R$ and the outgoing syndrome in a second register $L$ would give the block $\Pi H'_{\mathrm{CS}}\Pi/\lambda$ directly (for $\nu_i=+1$; otherwise with an $X$ on the corresponding flags), without the other sectors. The product $C_L\,U\,C_R$ is then not Hermitian, because its adjoint applies $C_L$ first, and $R_0$ times that product no longer has the eigenphases $\pm\arccos(E/\lambda)$. Restoring Hermiticity requires a swap of $R$ and $L$ after $C_L$ and doubles the flags. A state inside $\vec\nu$ never reaches the other sectors, so the single register approach is used instead.

For one stabilizer the parity is a ladder of CNOTs. With $S_i=\prod_{q\in\mathrm{supp}(S_i)}Z_q$, each qubit in the support controls the flag. After the first ladder the flag holds the parity of the support, and after the second it holds the change in that parity across the two copies of $\mathcal B[A_r]$. Because the ladder is applied on both sides, $F_i$ records whether the parity of $S_i$ changed, not its value, so the circuit is the same for $\nu_i=+1$ and $\nu_i=-1$. The eigenvalue $\nu_i$ is fixed by the initial state. Figure~\ref{fig:cs-proj-parity} draws a support of three qubits; a general stabilizer has one CNOT per $Z$.

The reflection does not discard amplitude, and the flags are not measured. Write $\ket{0}$ for the joint zero state of every ancilla in Figure~\ref{fig:cs-walk} together with every flag. This is one state of a large ancilla register, not a pair of qubits. Then
\begin{subequations}
\label{eq:proj-block}
\begin{align}
    R_0 &= 2\ket{0}\bra{0} - I, \\
    \bigl(\bra{0}\otimes I\bigr)\, U \,\bigl(\ket{0}\otimes I\bigr)
    &= \sum_{\vec s}\Pi_{\vec s} H'_{\mathrm{CS}}\Pi_{\vec s} / \lambda, \\
    \Pi\,\bigl(\bra{0}\otimes I\bigr)\, U \,\bigl(\ket{0}\otimes I\bigr)\,\Pi
    &= \Pi H'_{\mathrm{CS}}\Pi / \lambda, \\
    U = U^{\dagger} &= \ket{0}\bra{0}\otimes \sum_{\vec s}\frac{\Pi_{\vec s} H'_{\mathrm{CS}}\Pi_{\vec s}}{\lambda}
    + \text{(the other three blocks)},
\end{align}
\end{subequations}
where $U$ is the prepare--select--unprepare of Figure~\ref{fig:cs-proj}. $R_0$ multiplies $\ket{0}$ by $+1$ and every other ancilla basis state by $-1$. Because $U$ is Hermitian and unitary, the walk $R_0U$ maps $\ket{0}\ket{\psi_k}$, for each eigenvector $\ket{\psi_k}$ of the block with eigenvalue $E_k$, into a two-dimensional invariant subspace with eigenphases $\pm\arccos(E_k/\lambda)$, so phase estimation reads only the $\ket{0}$ block. Any of the amplitudes that finish with any flag in $\ket{1}$ simply occupy one of the other three blocks.

A single stabilizer makes the blocks explicit. Take $S=Z_0Z_1$ with eigenvalue $+1$, so the good sector is $\mathrm{span}\{\ket{00},\ket{11}\}$. One application of $X_0$ to $\ket{00}$ leaves the flag at $\ket{0}$ after the first ladder and sends the system to $\ket{10}$, and the second ladder sets the flag to $\ket{1}$. The branch is outside Eq.~\eqref{eq:proj-block}, as a single anticommuting hop must be. The same two qubits with both copies applied, $X_0$ and then $X_1$, run $\ket{00}\to\ket{10}\to\ket{11}$. The system has left the sector between the copies and returned, so the flag ends in $\ket{0}$ and the product lies in Eq.~\eqref{eq:proj-block}. This is the type-1 square: each factor anticommutes with $S$ and the product commutes. An input $\ket{01}$ also returns the flag to $\ket{0}$, through the odd block $\Pi_{-}X_1X_0\Pi_{-}$, with $\Pi_{-}$ the projector onto $S=-1$. That block acts only outside the good sector, and a state prepared inside the sector never reaches it.

Every gate in $C$ is Clifford. The $n_F$ flag qubits are the stabilizer-flag row of Table~\ref{tab:cs-qubits}, and the walk reflection of Table~\ref{tab:cs-toffoli} includes their $n_F$ Toffolis. Extending $R_0$ by one qubit costs one Toffoli, as the pair bit does, and $R_{\mathrm{in}}$ is unchanged. Both entries are zero when Eq.~\eqref{eq:spin-symmetric} holds.

\subsection{Cost}
\label{sec:cs-cost}

The contextual circuit changes the cost of one walk step and leaves the normalization unchanged. Qubitized phase estimation repeats the walk
\begin{equation}
    n_{\mathrm{walk}}
    =
    \Big\lceil \frac{\pi\lambda}{2\varepsilon} \Big\rceil
    \label{eq:n-walk}
\end{equation}
times [Eq~(45) of Ref.~\cite{lee2021even}], where the normalization is the block-encoding scale of Ref.~\cite{von2021quantum},
\begin{equation}
    \lambda
    =
    \lVert L^{(-1)}\rVert_{\mathrm{SC}}
    +
    \frac14\sum_r s_r^{2}.
    \label{eq:alpha}
\end{equation}
Every factor is block-encoded as the same operator with the same norm $s_r$, so
$\lambda$ and $n_{\mathrm{walk}}$ are identical in all variants below. A gauge
lowers $\lambda$ itself; that separate saving is discussed in
Section~\ref{sec:cs-norm}.

\subsubsection{Standard step}
One step of the standard double factorization is the procedure of Fig.~16 of Ref.~\cite{lee2021even}, with Toffoli count given by their Eq.~(C39) and implemented in OpenFermion. Let $N$ be the number of spatial orbitals, $L$ the number of factors, and $M=\sum_\ell \Xi^{(\ell)}$ the number of eigenvectors retained in the second factorization. The register sizes are
\begin{subequations}
    \begin{align}
        n_L&=\lceil\log_2(L+1)\rceil,\\
        n_\Xi&=\lceil\log_2 N\rceil,\\
        n_{L,\Xi}&=\lceil\log_2(M+N)\rceil,\\
        \beta&=\lceil 5.652+\log_2(2N\lambda/\varepsilon)\rceil .
    \end{align}
\end{subequations}
Here $n_\Xi$ indexes the eigenvectors of one factor; the one-body factor has $N$ of them, so this equals $\lceil\log_2\max_r\Xi^{(r)}\rceil$. The register $n_{L,\Xi}$ is the contiguous index over all $M+N$ rows. The integer $\beta$ is Lee et al.'s $\beth$ [Eq.~(C24), with $2N$ spin orbitals], the number of bits per rotation angle; $\varepsilon$ in $\beta$ is the share of the energy-error budget assigned to rotation synthesis. The keep register of coherent alias sampling has $\aleph$ bits. The three QROM outputs of the state preparation are $b_{p1}=n_L+\aleph$ [Eq.~(C27)], $b_o=n_\Xi+n_{L,\Xi}+b_{r,2}+1$ [Eq.~(C29)], and $b_{p2}=n_\Xi+\aleph+2$ [Eq.~(C31)], where the $+1$ in $b_o$ is the temporary bit $[r\neq0]$ ($f_{1}$ qubit) and the final $2$ in $b_{p2}$ is the sign bit and its alternate. Two rotation precisions appear: $b_{r,1}$ for the equal superposition on $\ell$, chosen by minimizing its cost, and $b_{r,2}=7$ for the equal superposition on $p$.

The numerical results (Table~\ref{tab:QPE_results} of the main text and Tables~\ref{tab:qubit_count} and~\ref{tab:toff_count}) do not use the rules above for the precisions. Every column, standard and contextual, uses the fixed values $\beta=20$ and $\aleph=10$ of OpenFermion's double-factorization (and \cite{rocca2024reducing}), in the first block of Table~\ref{tab:QPE_results}, and $\beta=15$ and $\aleph=13$ in its second block (Section~\ref{sec:CS_YZ_numbers_1315}); in both,  $b_{r,2}=7$ \cite[page 15]{lee2021even}, and $b_{r,1}=8$. OpenFermion's \texttt{compute\_cost}\footnote{See:  \texttt{compute\_cost} function in \texttt{openfermion/resource\_estimates/df/compute\_cost\_df.py} in verison 1.8.1 \cite{mcclean2020openfermion}} does not take $b_{r,1}$ as an input. It scans $b_{r,1}=1,\ldots,20$ and keeps the minimizer of an internal objective (\texttt{br = int(np.argmin(oh) + 1)} in \texttt{compute\_cost\_df.py}). We use $b_{r,1}=8$, the value that routine returns for the $6N$ low-rank system of Ref.~\cite{rocca2024reducing}.

\subsubsection{Contextual quantities}
The orbitals split into $K$ groups $\mathcal G_1,\ldots,\mathcal G_K$, the $G$ of the previous circuit section. Of these, $K_1$ are singletons, and $\mathcal G_{(1)}$, $\mathcal G_{(2)}$ are the two largest. Type-1 factors are stored as pair rows, so the two-body table has $M'=M_0+\frac12 M_1$ rows and the contiguous register has $n_{L,\Xi}'=\lceil\log_2(M'+N)\rceil$ bits. The registers $n_L$ and $n_\Xi$ are unchanged. No type bit is loaded, because the Hadamard on the pair bit is uncontrolled. When the masked supermatrix is indefinite the factor-sign bit $[\omega_r<0]$ is one extra output bit of the outer data load, so the output width of that QROM becomes $b_o'=n_\Xi+n_{L,\Xi}'+b_{r,2}+1+n_\omega$, with $n_\omega=1$ when the sign bit is needed and $n_\omega=0$ otherwise. The standard column of the numerical tables loads the same sign bit, so $n_\omega$ is common to all columns.

A group of size $|\mathcal G_g|$ has $|\mathcal G_g|-1$ Givens bonds, and a singleton has none, so the group-local chain and its angle row contain
\begin{equation}
    n_{\mathrm{Givens}}
    =
    \sum_{g=1}^{K}\big(|\mathcal G_g|-1\big)
    =
    N-K
\end{equation}
angles in place of the $N-1$ bonds of the standard chain. The routed layout keeps only the bonds inside the two windows, and moves only the non-singleton groups outside them (Section~\ref{sec:cs-routing}),
\begin{equation}
    n_{\mathrm{win}}
    =
    \lvert\mathcal G_{(1)}\rvert+\lvert\mathcal G_{(2)}\rvert-2,
    \qquad
    n_{\mathrm{route}}
    =
    \sum_{h\in\mathcal R}\lvert\mathcal G_h\rvert,
\end{equation}
where $\mathcal R$ is the set of groups of size at least two other than $\mathcal G_{(1)}$ and $\mathcal G_{(2)}$. Each row also stores two group labels, $2\lceil\log_2 K\rceil$ bits, and a routed row also stores the $2|\mathcal R|$ destination flags. Lee et al.\ charge $N$ slots for a chain of $N-1$ bonds. The same padding, one unused slot on each non-singleton group and none on a singleton, would replace $n_{\mathrm{Givens}}$ by $N-K_1$ and $n_{\mathrm{win}}$ by $n_{\mathrm{win}}+2$. The counts below are the rotations the circuit applies. The standard column uses $N-1$, the same corrected count as the contextual columns, rather than those $N$ slots.

\subsubsection{Group-local variant}
The angle lookup has $M'+N$ rows on both calls. Ref.~\cite{lee2021even} omits the one-body rows on the second call. They are kept here, so the preparation on $r=0$ is a valid lookup and cancels when the centre is off. Each row has width $n_{\mathrm{Givens}}\beta+2\lceil\log_2 K\rceil$, and the rotation layer applies $n_{\mathrm{Givens}}$ angles. The centre $iZ_0$ is replaced by $\mathrm{Sel}_0[g]\,\mathrm{Sel}_1[g']$ ($\mathrm{Sel}_1$ applied first). Each selected Majorana is a unary iteration over the $K$ anchors and costs $K-1$ Toffolis. The label registers are swapped and swapped back under the control of the pair bit, at $\lceil\log_2 K\rceil$ Toffolis in each direction. One select therefore costs $2(K-1)+2\lceil\log_2 K\rceil$ Toffolis for the centre, and $T_2(A_r)$ calls the select twice:
\begin{equation}
    c_{\mathrm{centre}}
    =
    2\bigl[\,2(K-1)+2\lceil\log_2 K\rceil\,\bigr].
\end{equation}
The Hadamard that prepares the pair bit is uncontrolled and therefore Clifford, so it adds no $T$ gates. The pair bit is one further qubit in the inner reflection and in the walk reflection, which adds one Toffoli to each.

\subsubsection{Routed variant}
The windows of Section~\ref{sec:cs-routing} remove the idle angles. The angle row and the rotation layer both shrink to $n_{\mathrm{win}}$ angles, and $c_{\mathrm{centre}}$ is unchanged. The spin swap is applied first, so $P_{g,g'}$ acts only on $\mathrm{sys}_\uparrow$. It is applied and undone on each side of $U_W$ and of $U_W^\dagger$, four times per select. The groups $\mathcal G_{(1)}$ and $\mathcal G_{(2)}$ never move, and singletons are never routed. A group $h\in\mathcal R$ can be sent to either window, so each of its $|\mathcal G_h|$ qubits has one swap into $W_1$ and one into $W_2$, each a Fredkin gate (one Toffoli) controlled on a destination flag loaded by $DD_p$. No label is decoded, so the permutation does not repeat the unary iteration. One permutation therefore costs at most $2n_{\mathrm{route}}$ Toffolis, and over the eight permutations of a step
\begin{equation}
    c_{\mathrm{route}}
    =
    16\,n_{\mathrm{route}}.
\end{equation}
This is an upper bound, as placements that no row uses can be dropped. When at most two groups have size two or more, $n_{\mathrm{route}}=0$ and this term vanishes.

\begin{table}[h]
\centering
\begin{tabular}{llll}
\hline
 & Ref.~\cite{von2021quantum} & Group-local & Routed \\
\hline
Lookup rows & $M$ & $M'+N$ & $M'+N$ \\
Angles per row & $N-1$\footref{note1} & $n_{\mathrm{Givens}}$ & $n_{\mathrm{win}}$ \\
Label bits per row & $0$ & $2\lceil\log_2 K\rceil$ & $2\lceil\log_2 K\rceil+2|\mathcal R|$ \\
Rotations per layer & $N-1$\footref{note1} & $n_{\mathrm{Givens}}$ & $n_{\mathrm{win}}$ \\
Centre Toffolis per step & $0$ & $c_{\mathrm{centre}}$ & $c_{\mathrm{centre}}$ \\
Routing Toffolis per step & -- & -- & $c_{\mathrm{route}}$ \\
Extra reflection qubits & $0$ & $1$ & $1$ \\
Stabilizer flags\footref{note4} & $0$ & $n_F$ & $n_F$ \\
\hline
\end{tabular}
\footnotetext{\label{note1}Corrected from $N$ to $N-1$. Lemma 8 of Ref.~\cite{von2021quantum} puts one Givens rotation on each of the $N-1$ adjacent pairs. Table~XXV was not updated and lists $8N\beta$ arbitrary rotations; this should be $8(N-1)\beta$. Lee \textit{et al.}~\cite{lee2021even} and OpenFermion's \texttt{compute\_cost} still use $N$: lookup width $N\beta$ and $8N(\beta-2)$ Toffolis per step.}
\caption{Quantities that enter one walk step, with $M'=M_0+\frac12 M_1$, $n_{\mathrm{Givens}}=N-K$, and $n_{\mathrm{win}}=\lvert\mathcal G_{(1)}\rvert+\lvert\mathcal G_{(2)}\rvert-2$. The routed row also carries the $2|\mathcal R|$ destination flags of Section \ref{sec:cs-routing}. The reference column counts the $N-1$ bonds of the chain. The contextual columns count bonds in the same way. The number of rows and the row width both enter the lookup cost under a square root, so their reductions multiply. The number of walk steps is the same in all three columns.}
\label{tab:cs-cost}
\end{table}

Table~\ref{tab:cs-cost} collects the quantities above that differ between the three circuits, and Figure \ref{fig:cs-givens} shows the three rotation layers on one example. Table \ref{tab:cs-toffoli} lists the same comparison as Toffoli counts, step by step. A QROM over $D$ words of $W$ bits costs $\lceil D/k\rceil+W(k-1)$ and its inverse $\lceil D/k'\rceil+k'$, with $k,k'$ powers of two chosen to minimize each. The integer $\eta$ is the largest power with $2^\eta$ dividing $L+1$. Step 1(a) of Appendix~C of Ref.~\cite{lee2021even} prepares the equal superposition on $L+1$ values of $\ell$, the extra state being $\ell=0$ for the one-body term, but says that $2^\eta$ divides $L$. The identical step in Appendix~B (step 1(a), below Eq.~(B9)) defines $\eta$ from $L+1$. The counts here use $L+1$, as does OpenFermion's \texttt{compute\_cost}. The state preparation and the angle lookup are each called twice, as in Fig.~16 of Ref \cite{lee2021even} where the first call includes the $N$ one-body rows and the call in step 7 omits them.

Tables \ref{tab:df-toffoli} and~\ref{tab:cs-toffoli} are the analytic model. The Toffoli totals reported in Table~\ref{tab:toff_count} and in the main text are instead taken from Qualtran's call graph of the double-factorization walk (\texttt{OuterPrepareDoubleFactorization}, \texttt{InnerPrepareDoubleFactorization}, \texttt{OutputIndexedData}, \texttt{ReflectionUsingPrepare}), with the rotation and centre pieces replaced by the contextual ones, and the walk reflection and the four outer amplitude-amplification rotations ($4(b_{r,1}-2)=24$ Toffolis per step, item~4 below) added by hand. That call graph differs from the analytic rows in five places (item 3 in the standard column only, the others identically in every column):
\begin{enumerate}
    \item \emph{Inner reflection.} Qualtran reflects only the index register and one flag, $(n_\Xi,1)$, plus the pair bit in the contextual columns, which costs $n_\Xi$ (respectively $n_\Xi+1$) Toffolis. The analytic row, $n_\Xi+\aleph+2$, also reflects the $\aleph$-bit uniform register $\mu$ of the inner alias sampling. That register is left in a superposition by $\mathrm{PREP}_{\mathrm{in}}^\dagger$ on the branches orthogonal to the encoded block, and $\mathcal B[A_r]\,R_{\mathrm{in}}\,\mathcal B[A_r]$ equals $T_2(A_r)$ only when it is included. The Qualtran count is therefore an undercount by $\aleph+2$ Toffolis per step ($12$ at $\aleph=10$, $15$ at $\aleph=13$).
    \item \emph{Walk reflection.} The hand-added $R_0$ costs $n_L+n_\Xi+\aleph+3$ Toffolis (plus the pair bit and $n_F$), where the analytic row is $n_L+n_\Xi+2\aleph+1$: the hand-added count reflects one of the two $\aleph$-bit uniform registers, the analytic row both. The difference is $\aleph-2$ Toffolis per step ($8$ at $\aleph=10$, $11$ at $\aleph=13$).
    \item \emph{Second call of the standard lookups.} Qualtran's standard walk reads $M+N$ rows on both calls of the inner preparation and the angle lookup, where Ref.~\cite{lee2021even} reads $M$ on the second. This overcounts the standard column by a few Toffolis. The contextual columns read $M'+N$ on both calls, as stated above.
    \item \emph{Outer equal superposition.} Qualtran's \texttt{PrepareUniformSuperposition} costs $3n_L-3\eta-1$ Toffolis per call, and the two rotations added by hand cost $2(b_{r,1}-2)$, against Lee's $3n_L-3\eta+2b_{r,1}-9$. The Qualtran count is $8$ Toffolis per step higher. \item \emph{Control of the walk.} The analytic rows include $2$ Toffolis for the control of the walk step by the phase-estimation register, which are not part of Qualtran's step.
\end{enumerate}
The net difference between the Qualtran totals and the analytic rows lies between $-14$ and $+6$ Toffolis per step at $\aleph=10$, and between $-20$ and $0$ at $\aleph=13$, over every factorization and circuit costed. The relative difference is small, so none of the reported totals or ratios change at the quoted precision.

\subsubsection{Logical qubits}
The standard count is Eq.~(C40) of Ref.~\cite{lee2021even}. The phase-estimation register depends only on $n_{\mathrm{walk}}$ and is common to all columns. The angle-output register holds $k_r W$ qubits, where $W$ is the row width of that column and $k_r$ the power of two chosen for the angle QROM, so it shrinks with $W$. The two group labels, and in the routed column the $2|\mathcal R|$ destination flags, are part of the loaded row and are already counted in $W$. Beyond that row the contextual columns add the pair bit, the copy control $c$, the $\lceil\log_2 K\rceil$ ancillas of the unary iteration, the $n_\omega$ outer-data bits in $b_o'$, and, when the projection is needed, the $n_F$ stabilizer flags. The system register remains $2N$ qubits. Table~\ref{tab:cs-qubits} lists every register in that count.

\begin{table*}[t]
\centering
\small
\setlength{\tabcolsep}{4pt}
\begin{tabular}{@{}p{0.26\linewidth}p{0.22\linewidth}p{0.24\linewidth}p{0.24\linewidth}@{}}
\hline
Register & Ref.~\cite{lee2021even} & Group-local & Routed \\
\hline
Phase estimation \cite[below Eq. (45)]{lee2021even}
  & $2\lceil\log_2(n_{\mathrm{walk}}+1)\rceil-1$
  & same
  & same \\[4pt]
System
  & $2N$
  & same
  & same \\[4pt]
$\ell$ register, rotated qubit, flag
  & $n_L+2$
  & same
  & same \\[4pt]
$\ell$ preparation output
  & $n_L+2\aleph+1$
  & same
  & same \\[4pt]
Outer data
  & $b_o$
  & $b_o'$
  & Group-local \\[4pt]
$p$ register, rotated qubit, flag
  & $n_\Xi+2$
  & same
  & same \\[4pt]
Contiguous address
  & $0$
  & $0$
  & $0$ \\[4pt]
Inner preparation output
  & $b_{p2}$
  & same
  & same \\[4pt]
Inner inequality test
  & $\aleph+1$
  & same
  & same \\[4pt]
Angle lookup
  & $k_r(N-1)\beta$
  & $k_r(n_{\mathrm{Givens}}\beta+2\lceil\log_2 K\rceil)$
  & $k_r(n_{\mathrm{win}}\beta+2\lceil\log_2 K\rceil+2|\mathcal R|)$ \\[4pt]
Phase gradient
  & $\beta$
  & same
  & same \\[4pt]
Spin qubit
  & $1$
  & same
  & same \\[4pt]
$T$ state
  & $1$
  & same
  & same \\[4pt]
Pair bit
  & $0$
  & $1$
  & $1$ \\[4pt]
Unary iteration
  & $0$
  & $\lceil\log_2 K\rceil$
  & Group-local \\[4pt]
Copy control $c$
  & $0$
  & $1$
  & $1$ \\[4pt]
Stabilizer flags\footref{note4}
  & $0$
  & $n_F$
  & $n_F$ \\[4pt]
\hline
Total
  & $Q+b_o+k_r(N-1)\beta$
  & $Q+b_o'+k_r W+\lceil\log_2 K\rceil+2+n_F$
  & $Q+b_o'+k_r W_{\mathrm{win}}+\lceil\log_2 K\rceil+2+n_F$ \\
\hline
\end{tabular}
\caption{Logical qubits of one walk, in the order of the list below Eq.~(C40) of Ref.~\cite{lee2021even}. An entry ``same'' repeats the Lee column, and ``Group-local'' repeats the group-local column. The common part of the total is $Q=2\lceil\log_2(n_{\mathrm{walk}}+1)\rceil+2N+2n_L+2n_\Xi+4\aleph+\beta+9$. Here $W=n_{\mathrm{Givens}}\beta+2\lceil\log_2 K\rceil$ and $W_{\mathrm{win}}=n_{\mathrm{win}}\beta+2\lceil\log_2 K\rceil+2|\mathcal R|$, and $k_r$ is chosen separately for each column from that column's row count and row width. The contiguous address has width $n_{L,\Xi}$, or $n_{L,\Xi}'$ in the contextual columns, but it is recomputed when it is used and adds no qubits, as in item 7 of that list. The $+1$ inside $b_o$ is $f_1$. The copy control $c$ is the wire in Figure~\ref{fig:cs-walk}; Eq.~(C40) has no such register. The Lee total is Eq.~(C40) with the published angle register $k_r N\beta$ replaced by $k_r(N-1)\beta$. The $+2$ in the contextual totals is the pair bit and $c$, and $n_F$ is the stabilizer projection.}
\label{tab:cs-qubits}
\end{table*}

\begin{table*}[t]
\centering
\small
\setlength{\tabcolsep}{3pt}
\begin{tabular}{@{}p{0.16\linewidth}p{0.13\linewidth}p{0.14\linewidth}p{0.27\linewidth}p{0.27\linewidth}@{}}
\hline
Piece & \multicolumn{2}{c}{Reference} & \multicolumn{2}{c}{Toffolis} \\
\cline{2-3}\cline{4-5}
 & Ref.~\cite{von2021quantum} & Ref.~\cite{lee2021even}
 & Ref.~\cite{von2021quantum} & Ref.~\cite{lee2021even} \\
\hline
Equal superposition
  & before (C16)
  & step 1(a)
  & $2(3n_{L,\Xi}-3\eta_M+2b_r-9)$
  & $2(3n_L-3\eta_L+2b_{r,1}-9)$ \\[4pt]
Joint state preparation
  & Eq.~(C18)
  & ---
  & $2[\mathrm{QROM}(M,b)+\mathrm{QROM}^{\dagger}(M)]+2b+2\aleph-4$
  & --- \\[4pt]
State preparation on $\ell$
  & ---
  & Eqs.~(C27), (C28), (C38)
  & ---
  & $\mathrm{QROM}(L+1,\,b_{p1})+\mathrm{QROM}^{\dagger}(L+1)$ \\[4pt]
Inequality test and swap on $\ell$
  & ---
  & steps 1(c), 1(d)
  & ---
  & $2(\aleph+n_L)$ \\[4pt]
Offset for the contiguous register
  & Eqs.~(C19-C21)
  & ---
  & $2[\mathrm{QROM}(L,\,n_{L,\Xi})+\mathrm{QROM}^{\dagger}(L)]+4(n_{L,\Xi}-1)$
  & --- \\[4pt]
Data for the superposition on $p$
  & ---
  & Eqs.~(C29), (C30), (C38)
  & ---
  & $\mathrm{QROM}(L+1,\,b_o)+\mathrm{QROM}^{\dagger}(L+1)$ \\[4pt]
Equal superposition on $p$
  & ---
  & step 3(a)
  & ---
  & $4(7n_\Xi+2b_{r,2}-6)$ \\[4pt]
State-preparation offsets
  & ---
  & step 3(b)
  & ---
  & $4(n_{L,\Xi}-1)$ \\[4pt]
State preparation on $p$
  & ---
  & Eqs.~(C31), (C32), (C35), (C36)
  & ---
  & $\mathrm{QROM}(M+N,\,b_{p2})+\mathrm{QROM}^{\dagger}(M+N)$
    $+\,\mathrm{QROM}(M,\,b_{p2})+\mathrm{QROM}^{\dagger}(M)$ \\[4pt]
Inequality test and swap on $p$
  & ---
  & step 3(d)
  & ---
  & $4(n_\Xi+\aleph)$ \\[4pt]
Angle-lookup offsets
  & ---
  & steps 4(a), 4(h)
  & ---
  & $4(n_{L,\Xi}-1)$ \\[4pt]
Angle lookup
  & Eqs.~(C22), (C23), (C25)
  & Eqs.~(C33), (C34), (C37)
  & $2[\mathrm{QROM}(M, (N-1)\beta) + \mathrm{QROM}^{\dagger}(M)]$ \footref{note2}
  & $\mathrm{QROM}(M+N,\,(N-1)\beta)+\mathrm{QROM}^{\dagger}(M+N)$
    $+\,\mathrm{QROM}(M,\,(N-1)\beta)+\mathrm{QROM}^{\dagger}(M)$\footref{note2} \\[4pt]
Spin-controlled swaps
  & Eqs.~(65), (66); Table~XXV
  & steps 4(c), 4(f)
  & \multicolumn{2}{p{0.54\linewidth}}{$4N$} \\[4pt]
Basis rotations
  & Eqs.~(55), (81); Table~XXV
  & steps 4(d), 4(f)
  & \multicolumn{2}{p{0.54\linewidth}}{$8(N-1)(\beta-2)$\footref{note2} } \\[4pt]
Controls on the centre
  & ---
  & steps 4(e), 7
  & ---
  & $2$ \\[4pt]
Inner reflection
  & before (C26)
  & step 6
  & $n_\Xi-1$
  & $n_\Xi+\aleph+2$ \\[4pt]
Walk reflection
  & before (C26)
  & step 9
  & $n_{L,\Xi}-1$
  & $n_L+n_\Xi+2\aleph+1$ \\[4pt]
Control of the walk
  & before (C26)
  & step 10
  & \multicolumn{2}{p{0.54\linewidth}}{$2$} \\
\hline
\end{tabular}
\footnotetext{\label{note2}Corrected from $N$ to $N-1$. Lemma 8 of Ref.~\cite{von2021quantum} puts one Givens rotation on each of the $N-1$ adjacent pairs. Table~XXV was not updated and lists $8N\beta$ arbitrary rotations; however, this should be $8(N-1)\beta$. Lee \textit{et al.}~\cite{lee2021even} kept $N$ in Eq.~(C39), as does OpenFermion's \texttt{compute\_cost}: lookup width $N\beta$ and $8N(\beta-2)$ Toffolis per step. Each rotation is costed by a phase-gradient addition.}
\caption{Toffoli pieces of one standard walk step. The von Burg column sums to Eq.~(C26) of Ref.~\cite{lee2021even}, including the shared rows: the two-body step, with one joint state preparation of width $b=2n_\Xi+2n_L+\aleph+2$ [Eq.~(C13)] over the $M$ two-body rows and no one-body rows. The Lee column follows Eq.~(C39), in which the $\ell$ and $p$ registers are prepared separately and the $N$ one-body rows are included, except the angle-lookup width and the basis rotations. All equations (C$\cdot$) and step numbers refer to Appendix~C of Ref.~\cite{lee2021even}. Eqs.~(55), (65), (66), (81) and Table~XXV are in the supplement of Ref.~\cite{von2021quantum}: Eq.~(55) is the Majorana rotation chain, Eq.~(81) its doubly indexed form, Eqs.~(65)--(66) the spin swaps, and Table~XXV the gate counts of the two-body block encoding. Here $\eta_M$ and $\eta_L$ are the largest powers of two dividing $M$ and $L+1$. A dash in a cost cell marks a piece that this circuit does not have, or a cost already counted in its joint-preparation or offset row. OpenFermion's \texttt{compute\_cost} follows the published Lee column, including that uncorrected factor of $N$, with $3$ centre controls in place of $2$ and walk reflection $n_L+n_\Xi+\aleph+1$.}
\label{tab:df-toffoli}
\end{table*}

\begin{table}[t]
\centering
\small
\begin{tabular}{@{}p{0.27\linewidth}p{0.21\linewidth}p{0.22\linewidth}p{0.22\linewidth}@{}}
\hline
Piece & Ref.~\cite{lee2021even} & Group-local & Routed \\
\hline
Data for the superposition on $p$
  & $b_o$ with $n_{L,\Xi}$
  & $b_o'=b_o+n_\omega$, with $n_{L,\Xi}'$
  & Group-local \\[4pt]
State-preparation offsets
  & $4(n_{L,\Xi}-1)$
  & $4(n_{L,\Xi}'-1)$
  & Group-local \\[4pt]
State preparation on $p$
  & lengths $M+N$ and $M$
  & lengths $M'+N$ and $M'+N$
  & Group-local \\[4pt]
Angle-lookup offsets
  & $4(n_{L,\Xi}-1)$
  & $4(n_{L,\Xi}'-1)$
  & Group-local \\[4pt]
Angle lookup
  & lengths $M+N$ and $M$, width $(N-1)\beta$\footref{note3}
  & lengths $M'+N$ and $M'+N$, width $n_{\mathrm{Givens}}\beta+2\lceil\log_2K\rceil$
  & lengths $M'+N$ and $M'+N$, width $n_{\mathrm{win}}\beta+2\lceil\log_2K\rceil+2|\mathcal R|$ \\[4pt]
Basis rotations
  & $8(N-1)(\beta-2)$\footref{note3}
  & $8n_{\mathrm{Givens}}(\beta-2)$
  & $8n_{\mathrm{win}}(\beta-2)$ \\[4pt]
Selected centre
  & $0$
  & $c_{\mathrm{centre}}$
  & Group-local \\[4pt]
Routing
  & $0$
  & $0$
  & $c_{\mathrm{route}}$ \\[4pt]
Inner reflection
  & $n_\Xi+\aleph+2$
  & $n_\Xi+\aleph+3$
  & Group-local \\[4pt]
Walk reflection
  & $n_L+n_\Xi+2\aleph+1$
  & $n_L+n_\Xi+2\aleph+2+n_F$\footref{note4}
  & Group-local \\
\hline
\end{tabular}
\footnotetext{\label{note3}Corrected from $N$ to $N-1$. Lemma 8 of Ref.~\cite{von2021quantum} puts one Givens rotation on each of the $N-1$ adjacent pairs. Table~XXV was not updated and lists $8N\beta$ arbitrary rotations; this should be $8(N-1)\beta$. Lee \textit{et al.}~\cite{lee2021even} and OpenFermion's \texttt{compute\_cost} still use $N$: lookup width $N\beta$ and $8N(\beta-2)$ Toffolis per step.}
\footnotetext{\label{note4}Present only when $H'_{\mathrm{CS}}$ does not commute with every stabilizer. Then $n_F$ is the GF(2) rank of the anticommutation patterns of the terms of $H'_{\mathrm{CS}}$ (Eq.~\eqref{eq:nF}), and each flagged stabilizer contributes one flag qubit (Figure~\ref{fig:cs-proj}). The parity ladders are Clifford. The walk reflection gains $n_F$ Toffolis and $R_{\mathrm{in}}$ is unchanged. The same $n_F$ is added to the Lee column when that circuit is the walk for such an $H'_{\mathrm{CS}}$. When Eq.~\eqref{eq:spin-symmetric} holds, $n_F=0$.}
\caption{Rows of Table~\ref{tab:df-toffoli} that change in the contextual circuit. Every other row, including the $2$ controls on the centre and the $4N$ spin swaps, is the corrected Lee column. The reference angle lookup and basis rotations use $N-1$ bonds. An entry ``Group-local'' in the routed column is the same quantity as the group-local column. The orbitals form $K$ groups. Here $M'=M_0+\frac12 M_1$, $n_{L,\Xi}'=\lceil\log_2(M'+N)\rceil$, $n_{\mathrm{Givens}}=N-K$, $n_{\mathrm{win}}=\lvert\mathcal G_{(1)}\rvert+\lvert\mathcal G_{(2)}\rvert-2$, $n_{\mathrm{route}}=\sum_{h\in\mathcal R}\lvert\mathcal G_h\rvert$ over the non-singleton groups $\mathcal R$ outside the two windows, $c_{\mathrm{centre}}=2[2(K-1)+2\lceil\log_2K\rceil]$, $c_{\mathrm{route}}=16n_{\mathrm{route}}$ (an upper bound), and $n_\omega$ is the number of new outer-data bits ($1$ for the factor-sign bit $[\omega_r<0]$ of an indefinite supermatrix, else $0$). The extra $1$ in each reflection is the pair bit, and $n_F$ in the walk reflection is the stabilizer projection.}
\label{tab:cs-toffoli}
\end{table}
\clearpage

\subsection{Norm reduction by gauge mixing of the outer factors}
\label{sec:cs-norm}

The circuit just described encodes the same $A_t$. Its normalization is
\begin{equation}
\lambda
=
\lVert L^{(-1)}\rVert_{\mathrm{SC}}
+
\frac14\sum_t s_t^{2},
\end{equation}
with $s_t=\lVert L^{(t)}\rVert_{\mathrm{SC}}$, and the walk is called $\lceil\pi\lambda/(2\varepsilon)\rceil$ times to reach precision $\varepsilon$. Reordering $V$ into $\Phi(V)$ does not change $\lambda$, because $\Phi$ is a permutation of the pair indices and only relabels the entries of each factor. The one-body matrix $L^{(-1)}$ is built from the integrals, so any remixing of the outer factors that leaves those integrals unchanged leaves $L^{(-1)}$ unchanged as well. The number of walk steps is lowered by minimizing the two-body piece
\begin{equation}
\lambda_2=\frac14\sum_t s_t^{2}.
\end{equation}

\subsubsection{Block structure and gauge freedom} 
Write $V_k\equiv V_{C_k}$ and $L_{k,\pm}\equiv L_{\pm}^{(k)}$. The columns $L_{k,\pm}$ in Eq.~\eqref{eq:block-factor} are one square root of the block $V_k$, in the sense $V_k=L_{k,+}L_{k,+}^{\mathsf T}-L_{k,-}L_{k,-}^{\mathsf T}$. Each block is the set of kept entries in one connected component of the masked supermatrix, and it need not be positive semidefinite. Column $t$, written back as a symmetric orbital matrix $L^{(t)}$, has Schatten norm $s_t=\lVert L^{(t)}\rVert_{\mathrm{SC}}$. An orthogonal mixing within a sign class,
\begin{equation}
\label{eq:gauge}
L_{k,+}\mapsto L_{k,+}Q_+,
\qquad
L_{k,-}\mapsto L_{k,-}Q_-,
\qquad
Q_{\pm}\in\mathrm{O}(n_{\pm}),
\end{equation}
satisfies $(L_{k,+}Q_+)(L_{k,+}Q_+)^{\mathsf T}=L_{k,+}L_{k,+}^{\mathsf T}$, and likewise for the negative columns. The block, the zeros between blocks, and every kept integral are unchanged, and so are $L^{(-1)}$ and $\lVert L^{(-1)}\rVert_{\mathrm{SC}}$. The outer rank is unchanged. A rotation that mixes a positive column with a negative column changes the block, so the two signs are rotated separately. A sign class with only one column is already fixed.

Blocks do not interact, so $\lambda_2$ is the sum of the block contributions and each block is minimized on its own. Every mixing \eqref{eq:gauge} preserves
\begin{equation}
\sum_{t\in k}\lVert L^{(t)}\rVert_F^{2}
=
\mathrm{tr}\bigl(L_{k,+}L_{k,+}^{\mathsf T}\bigr)+\mathrm{tr}\bigl(L_{k,-}L_{k,-}^{\mathsf T}\bigr)
=
\lVert V_k\rVert_{\mathrm{SC}}.
\end{equation}
Since $\lVert L\rVert_{\mathrm{SC}}\ge\lVert L\rVert_F$ for every matrix,
\begin{equation}
\label{eq:gauge-bound}
\lambda_2\ge\frac14\sum_k\lVert V_k\rVert_{\mathrm{SC}},
\end{equation}
with equality only when every $L^{(t)}$ has rank at most one. The bound is a floor rather than a target: in general no mixing within the sign classes makes every factor rank one. At $Q_{\pm}=I$ the bound is far from tight, because an eigenvector of the supermatrix, reshaped into an orbital matrix, usually has many nonzero eigenvalues $\theta_a$, and then $\bigl(\sum_a|\theta_a|\bigr)^{2}>\sum_a\theta_a^{2}$.

In practice only the largest blocks $V_{k}$ are searched. The accepted factors are kept only if
\begin{equation}
\max\bigl|L_{k,+}L_{k,+}^{\mathsf T}-L_{k,-}L_{k,-}^{\mathsf T}-V_k\bigr|<10^{-8},
\end{equation}
and only then is the inner eigenfactorization and truncation of each $L^{(t)}$ applied. The factors remain supported on a single block, so they are still type 0 or type 1 and the circuit of Section~\ref{sec:cs-walk} applies without modification. That eigenfactorization is the spectral decomposition
\begin{equation}
L^{(t)}=\sum_a\theta_a\,y_ay_a^{\mathsf T}.
\end{equation}
Each summand is rank one for every orthogonal $Q_{\pm}$, including $Q_{\pm}=I$, so the column remains a linear combination of number operators in a real orbital basis. Compressed double factorization is the case in which this form is lost. Its leaf core $Z^{t}$ is an arbitrary symmetric matrix rather than a rank-one outer product \cite[Eq.~(5)]{oumarou2024accelerating}, so a leaf is no longer the square of one one-body operator. Writing it as a sum of squares requires a further factorization of $Z^{t}$, for example the matrix square root $W^{t}=\sqrt{Z^{t}}$ \cite[Eq.~(12)]{oumarou2024accelerating} or, for indefinite $Z^{t}$, the real signed form
\begin{equation}
\sum_{kl}Z^{t}_{kl}\,n_kn_l=\sum_i\zeta_i\Bigl(\sum_k z_{ki}\,n_k\Bigr)^{2},
\qquad
Z^{t}=\sum_i\zeta_i\,z_iz_i^{\mathsf T}.
\end{equation}
Either way one leaf becomes up to $N$ separate factors, each with eigenvalues given by one column of the factorization. The factor count grows by up to a factor $N$, with two-body weight $\frac14\sum_{t,i}|\zeta_i|\bigl(\sum_k|z_{ki}|\bigr)^{2}$, which complicates the circuit constructions. Rocca \textit{et al.}~\cite{rocca2024reducing} avoid this by constraining their symmetry-compressed double factorization so that every leaf stays rank one throughout the optimization. The contextual-subspace double factorization approach discussed here does not suffer from this issue.

Let $\Xi^{(t)}$ be the number of eigenvalues $\theta_a$ of $L^{(t)}$ kept after truncation, and $\tilde\Xi^{(t)}$ the number for the mixed column $\tilde L^{(t)}$, the orbital matrix of column $t$ of $\tilde L_{k,\pm}=L_{k,\pm}Q_{\pm}$. The mixing preserves the singular values of $L_{k,\pm}$, but not the spectra of the individual orbital matrices, so $\tilde\Xi^{(t)}$ can be smaller or larger than $\Xi^{(t)}$. The bound \eqref{eq:gauge-bound} is saturated only when every factor has rank one, but the search minimizes $\lambda_2$, not $\sum_t\tilde\Xi^{(t)}$, and that total can go up. The row counts $M_0$, $M_1$ and $M'$ are computed from these post-gauge spectra, and the cost per step in Section \ref{sec:cs-cost} uses those counts. The number of steps changes only through $\lambda$, so the gauge trades fewer walk steps against a possibly larger data load per step. The following subsections introduce two techniques to minimize $\lambda_2$.

\subsubsection{Givens search}
The first search is coordinate descent on the mixing \eqref{eq:gauge}. A step rotates two columns $a,b$ of the same sign class and the same block,
\begin{equation}
a'=\cos\theta\, a-\sin\theta\, b,
\qquad
b'=\sin\theta\, a+\cos\theta\, b,
\end{equation}
which preserves $aa^{\mathsf T}+bb^{\mathsf T}$ and changes only $\kappa(a)+\kappa(b)$, where
\begin{equation}
\label{eq:gauge-column-cost}
\kappa(x)
=
\frac14\lVert L(x)\rVert_{\mathrm{SC}}^{2}
=
\frac14\Bigl(\sum_a\lvert\theta_a(x)\rvert\Bigr)^{2},
\end{equation}
$L(x)$ is the symmetric orbital matrix of the column $x$, and $\theta_a(x)$ are its eigenvalues. The angle is taken in $[0,\pi)$: adding $\pi$ flips the sign of both columns and leaves $\lambda_2$ unchanged. The two columns are drawn without replacement, with probability proportional to their costs $\kappa$, so the trials concentrate on the columns that dominate $\lambda_2$. The angle is the minimizer of $\kappa(a')+\kappa(b')$ on a 12-point grid on $[0,\pi)$, refined by the offsets $\pm\pi/24$, $\pm\pi/48$ and $\pm\pi/96$ about the current best, for at most 18 evaluations. If no grid point improves on $\theta=0$, the trial is skipped. The rotation is accepted when it lowers $\kappa(a)+\kappa(b)$ by more than $10^{-6}$. One sweep is 300 trials in each sign class that has at least two columns. The search stops after 10 sweeps, or when a sweep lowers $\lambda_2$ by less than $5\times10^{-3}$. Each evaluation is two $N\times N$ eigendecompositions, so the cost of a trial is independent of the block rank.

\subsubsection{Gradient search}
The second search moves the whole of $Q_{\pm}$ at once. The Schatten norm is not differentiable at a zero eigenvalue, so the search uses
\begin{equation}
\lVert L\rVert_{\mathrm{SC},\delta}
=
\sum_a\sqrt{\theta_a^{2}+\delta^{2}},
\qquad
L=Y\,\mathrm{diag}(\theta)\,Y^{\mathsf T}.
\end{equation}
The gradient of this smoothed norm is defined for every spectrum, including zero eigenvalues,
\begin{equation}
G
=
\frac{\partial\lVert L\rVert_{\mathrm{SC},\delta}}{\partial L}
=
Y\,\mathrm{diag}\!\left(\frac{\theta}{\sqrt{\theta^{2}+\delta^{2}}}\right)Y^{\mathsf T},
\end{equation}
and is symmetric. For $\lambda_{2,\delta}=\frac14\sum_t\lVert L^{(t)}\rVert_{\mathrm{SC},\delta}^{2}$ the chain rule gives
\begin{equation}
\mathrm{d}\lambda_{2,\delta}
=
\frac12\sum_t\lVert L^{(t)}\rVert_{\mathrm{SC},\delta}\,
\mathrm{tr}\!\left(G_t^{\mathsf T}\,\mathrm{d}L^{(t)}\right).
\end{equation}
The orbital matrix of a column is $L^{(t)}=\frac12\bigl(X_t+X_t^{\mathsf T}\bigr)$ with $(X_t)_{pq}=(L_{\pm})_{(pq),t}$, so an off-diagonal entry of the column moves both $L^{(t)}_{pq}$ and $L^{(t)}_{qp}$ with weight $\frac12$. Since $G_t$ is symmetric, the two contributions add to $(G_t)_{pq}$, and the Euclidean gradient of $\lambda_{2,\delta}$ is
\begin{equation}
\label{eq:gauge-gamma}
\Gamma_{(pq),t}
=
\frac12\,\lVert L^{(t)}\rVert_{\mathrm{SC},\delta}\,(G_t)_{pq}.
\end{equation}
On one sign class set $M=L_{\pm}^{\mathsf T}\Gamma_{\pm}$. Right multiplication moves $L_{\pm}$ on the orbit $L_{\pm}Q$, whose tangent directions are $L_{\pm}\Omega$ with $\Omega^{\mathsf T}=-\Omega$, and the first-order change along $\Omega$ is $\mathrm{tr}(M^{\mathsf T}\Omega)$. The steepest-descent direction in the tangent space (the skew-symmetric matrices) is therefore $-\mathrm{skew}(M)=-\frac12(M-M^{\mathsf T})$. The search uses twice that direction:
\begin{equation}
\label{eq:gauge-omega}
\Omega=-(M-M^{\mathsf T}),
\end{equation}
and the step size absorbs the constant factor. The step is the Cayley transform
\begin{equation}
\label{eq:gauge-cayley}
L_{\pm}
\mapsto
L_{\pm}
\left(I-\frac{\tau}{2}\Omega\right)^{-1}
\left(I+\frac{\tau}{2}\Omega\right).
\end{equation}
Because $\Omega$ is skew-symmetric, its eigenvalues are imaginary, so $I-\frac{\tau}{2}\Omega$ is invertible for every $\tau$ and the factor is always orthogonal. To first order the update is $L_{\pm}(I+\tau\Omega)+O(\tau^{2})$, so the step follows $\Omega$. One iteration updates both sign classes with a common step size. The directional derivative along \eqref{eq:gauge-omega} is $-\frac12\lVert\Omega\rVert_F^{2}$, and the sum over the two classes is the derivative of the joint step. The line search starts from a step size $\tau$ and accepts the step when
\begin{equation}
\label{eq:gauge-armijo}
\lambda_{2,\delta}(L^{\mathrm{new}})
\le
\lambda_{2,\delta}(L)
-
10^{-4}\,\tau\,\frac12\sum_{\pm}\lVert\Omega_{\pm}\rVert_F^{2}.
\end{equation}
Otherwise $\tau$ is halved, at most 30 times. After an accepted step the next trial uses $\tau\leftarrow\min(2\tau,\,50)$. The smoothing starts at $\delta=10^{-2}$ and is multiplied by $0.3$ every 50 iterations, and also whenever the line search fails, after which $\tau$ is reset to $1$. It is never reduced below $\delta_{\min}=10^{-5}$. The search stops when the line search fails at $\delta_{\min}$, or after 500 iterations. The value of $\lambda_2$ passed to the cost is the exact norm, $\delta=0$.

\subsubsection{Givens vs Gradient search}
Both searches leave the block-encoded operator, the outer rank, and $\lVert L^{(-1)}\rVert_{\mathrm{SC}}$ unchanged. They change the outer factors and, after truncation, the inner row counts. The Givens search moves one plane at a time and needs no gradients. The gradient search updates every column of a block at once.

\subsubsection{Example}
Let us consider the Givens rotation update case. This is a plane rotation of two columns from the same sign class. It is kept only when the cost falls and $V_k$ is unchanged.

A pair index is an orbital pair $(p,q)$, not a diagonal entry of $V_k$. These are the pairs grouped into the connected component $C_k$. Label the rows and columns of this block by $(p,q)=(0,0)$, $(1,1)$, $(2,2)$ and $(3,3)$, in that order (equation \ref{eq:phi-cs}). The block and one square root of it are
\begin{equation}
V_k = \begin{pmatrix}
7 & 3 & 3 & 3 \\
3 & 7 & 3 & 3 \\
3 & 3 & 7 & 3 \\
3 & 3 & 3 & 7
\end{pmatrix} = L_{k,+} L_{k,+}^{\mathsf T}, \qquad L_{k,+} = \begin{pmatrix}
2 & 1  & 1  & 1  \\
2 & -1 & 1  & -1 \\
2 & 1  & -1 & -1 \\
2 & -1 & -1 & 1
\end{pmatrix},
\end{equation}
whose columns $c_i$ are constructed below. The eigenvalues of $V_k$ are $w_1 = 16$ and $w_2 = w_3 = w_4 = 4$, all positive, so every column sits in $L_{k,+}$ and $L_{k,-}$ is empty. The eigenvalue $16$ has the unique direction $\vec u_1$. The eigenvalue $4$ has a three-dimensional subspace, and $\vec u_2,\vec u_3,\vec u_4$ are one orthonormal frame of it:
\begin{equation}
\vec{u}_1 = \frac12\begin{pmatrix} 1 \\ 1 \\ 1 \\ 1 \end{pmatrix},
\quad
\vec{u}_2 = \frac12\begin{pmatrix} 1 \\ -1 \\ 1 \\ -1 \end{pmatrix},
\quad
\vec{u}_3 = \frac12\begin{pmatrix} 1 \\ 1 \\ -1 \\ -1 \end{pmatrix},
\quad
\vec{u}_4 = \frac12\begin{pmatrix} 1 \\ -1 \\ -1 \\ 1 \end{pmatrix}.
\end{equation}
Each eigenpair gives a column $c_i = \sqrt{|w_i|}\,\vec{u}_i$ with sign $\sigma_i = \mathrm{sgn}(w_i)$. Here every $\sigma_i = +1$, so
\begin{equation}
c_1 = \begin{pmatrix} 2 \\ 2 \\ 2 \\ 2 \end{pmatrix},
\quad
c_2 = \begin{pmatrix} 1 \\ -1 \\ 1 \\ -1 \end{pmatrix},
\quad
c_3 = \begin{pmatrix} 1 \\ 1 \\ -1 \\ -1 \end{pmatrix},
\quad
c_4 = \begin{pmatrix} 1 \\ -1 \\ -1 \\ 1 \end{pmatrix}.
\end{equation}
The square root is chosen so that $\sigma_i c_i c_i^{\mathsf T} = w_i \vec{u}_i\vec{u}_i^{\mathsf T}$, and therefore
\begin{equation}
V_k = \sum_i \sigma_i\, c_i c_i^{\mathsf T}.
\end{equation}
Row $0$ of a column is the entry on the pair $(0,0)$, and rows $1,2,3$ are the entries on $(1,1)$, $(2,2)$ and $(3,3)$. The orbital matrices are diagonal,
\begin{equation}
L(c_1) = \mathrm{diag}(2,2,2,2),
\qquad
L(c_2) = \mathrm{diag}(1,-1,1,-1),
\end{equation}
and $L(c_3) = \mathrm{diag}(1,1,-1,-1)$, $L(c_4) = \mathrm{diag}(1,-1,-1,1)$. The absolute eigenvalues of $L(c_1)$ sum to $8$, so by Eq.~\eqref{eq:gauge-column-cost} its cost is $\kappa(c_1)=\frac14 \cdot 8^2 = 16$. Each of the other three sums to $4$, so each costs $\frac14 \cdot 4^2 = 4$. The block costs $16+4+4+4 = 28$, against the floor $\frac14\lVert V_k\rVert_{\mathrm{SC}} = 7$ of Eq.~\eqref{eq:gauge-bound}.

Rotate $c_1$ and $c_2$ by $\theta = \pi/4$. The columns $c_3$ and $c_4$ stay as they are.
\begin{equation}
a' = \cos\theta\, c_1 - \sin\theta\, c_2
= \frac{1}{\sqrt{2}}\begin{pmatrix} 1 \\ 3 \\ 1 \\ 3 \end{pmatrix},
\qquad
b' = \sin\theta\, c_1 + \cos\theta\, c_2
= \frac{1}{\sqrt{2}}\begin{pmatrix} 3 \\ 1 \\ 3 \\ 1 \end{pmatrix}.
\end{equation}
The rotated pair rebuilds the same piece of $V_k$:
\begin{equation}
a'a'^{\mathsf T} + b'b'^{\mathsf T}
= \begin{pmatrix}
5 & 3 & 5 & 3 \\
3 & 5 & 3 & 5 \\
5 & 3 & 5 & 3 \\
3 & 5 & 3 & 5
\end{pmatrix}
= c_1 c_1^{\mathsf T} + c_2 c_2^{\mathsf T}.
\end{equation}
Adding the untouched outer products $c_3 c_3^{\mathsf T}$ and $c_4 c_4^{\mathsf T}$ returns $V_k$.

The new orbital matrices are
\begin{equation}
L(a') = \mathrm{diag}\!\left(\frac{1}{\sqrt{2}},\frac{3}{\sqrt{2}},\frac{1}{\sqrt{2}},\frac{3}{\sqrt{2}}\right),
\qquad
L(b') = \mathrm{diag}\!\left(\frac{3}{\sqrt{2}},\frac{1}{\sqrt{2}},\frac{3}{\sqrt{2}},\frac{1}{\sqrt{2}}\right).
\end{equation}
Each has absolute-eigenvalue sum $4\sqrt{2}$, so each costs $\frac14(4\sqrt{2})^2 = 8$. The block cost falls from $28$ to $8+8+4+4 = 24$, and the step is kept. For this pair
\begin{equation}
\kappa(a')+\kappa(b')
=
\bigl(|2\cos\theta-\sin\theta|+|2\cos\theta+\sin\theta|\bigr)^{2}
+
\bigl(|2\sin\theta+\cos\theta|+|2\sin\theta-\cos\theta|\bigr)^{2},
\end{equation}
which equals $16$ for every $\theta$ with $\frac12\le\tan\theta\le2$ and $20$ at $\theta=0$, so $\theta=\pi/4$ is one of a range of minimizers.

The sum of squared column norms does not move: $\lVert c_1\rVert^2+\lVert c_2\rVert^2 = 16+4 = 20$ and $\lVert a'\rVert^2+\lVert b'\rVert^2 = 10+10 = 20$, with $c_3$ and $c_4$ still contributing $4+4$. What falls is the sum of squared Schatten norms of the rotated pair, from $64+16 = 80$ to $32+32 = 64$. Dividing by four gives the drop of $4$ in the block cost. No other block of $\Phi(V)$ enters the rotation. Overall,
\begin{equation}
\begin{aligned}
L_{k,+} = \begin{pmatrix}
2 & 1  & 1  & 1  \\
2 & -1 & 1  & -1 \\
2 & 1  & -1 & -1 \\
2 & -1 & -1 & 1
\end{pmatrix} &\mapsto L_{k,+} Q_{+} = \begin{pmatrix}
\frac{1}{\sqrt{2}} & \frac{3}{\sqrt{2}} & 1  & 1  \\
\frac{3}{\sqrt{2}} & \frac{1}{\sqrt{2}} & 1  & -1 \\
\frac{1}{\sqrt{2}} & \frac{3}{\sqrt{2}} & -1 & -1 \\
\frac{3}{\sqrt{2}} & \frac{1}{\sqrt{2}} & -1 & 1
\end{pmatrix}, \\
Q_{+} &= \begin{pmatrix}
\frac{1}{\sqrt{2}} & \frac{1}{\sqrt{2}}  & 0  & 0  \\
-\frac{1}{\sqrt{2}} & \frac{1}{\sqrt{2}} & 0  & 0 \\
0 & 0  & 1 & 0 \\
0 & 0 & 0 & 1
\end{pmatrix},
\end{aligned}
\end{equation}
where
\begin{equation}
V_{k} = L_{k,+} L_{k,+}^{\mathsf T} = (L_{k,+}Q_+)(L_{k,+}Q_+)^{\mathsf T}.
\end{equation}
The singular values of $L_{k,+}$ are unchanged. The block cost changes because the columns, reshaped into orbital matrices, have different eigenvalues. The orbital matrix of the first column goes from eigenvalues $(2,2,2,2)$ to $(1,3,1,3)/\sqrt{2}$, and that of the second from $(1,-1,1,-1)$ to $(3,1,3,1)/\sqrt{2}$. Their Schatten norms go from $8$ and $4$ to $4\sqrt{2}$ and $4\sqrt{2}$.

The choice of square root is made classically: writing $\tilde{L}_{k,+}=L_{k,+}Q_{+}$, the circuit is built from the precomputed columns of $\tilde L_{k,+}$ in exactly the same way as from $L_{k,+}$, with only the loaded data changed.

\newpage
\section{CS-DF Block-invariant symmetry-shift (BLISS)} \label{sec:DF_CS_BLISS}
In the main text, BLISS \cite{loaiza2023block} is set up to reduce the Pauli 1-norm of the projected contextual subspace operator. For double factorization the relevant normalization is instead the double-factorization 1-norm:

\begin{equation}
    \lambda_{\mathrm{DF}}
= \lVert T'\rVert_{SC}
+ \frac{1}{4}\sum_{t}\lVert L^{(t)}\rVert_{SC}^{2},
\end{equation}
with $\lVert\,\cdot\,\rVert_{SC}$ the Schatten 1-norm. The same symmetry shift is used:

\begin{subequations}
    \begin{equation}
        h^{(\mathrm{BI})}_{pq}
= h_{pq} - \alpha_1\delta_{pq} - \frac{1}{2}\alpha_2\delta_{pq}
   + \frac{1}{2} \eta\,\beta_{pq} - \frac{1}{2} \beta_{pq},
    \end{equation}
    \begin{equation}
        g^{(\mathrm{BI})}_{pqrs}
= g_{pqrs} - \alpha_2\delta_{pq}\delta_{rs}
   - \frac12\bigl(\beta_{pq}\delta_{rs} + \delta_{pq}\beta_{rs}\bigr),
    \end{equation}
\end{subequations}
where $\beta$ is symmetric and $\eta$ is the target electron number. In the contextual subspace the integrals, a spatial integral is kept if any of its spin blocks (aa,bb,ab,ba) commutes with every stabilizer. Any that anticommute are dropped, and $\beta$ is restricted to one-body operators that commute with the stabilizers.

The two pieces of $\lambda_{\mathrm{DF}}$ are minimized separately, and neither step requires factorization of the ERI supermatrix. The parameters $(\alpha_2,\beta)$ are fixed by the two-body \emph{surrogate} below. Of these, $\beta$ also changes the traceless part of $T'$ ($\frac12(\eta-N)\beta_{pq}$), and that change is left as it is; $\alpha_2$ only shifts $T'$ uniformly. Only the uniform shift of $T'$ is removed afterwards, by $\alpha_1$.

With $\beta=0$, $\alpha_2$ enters the two-electron tensor only through $(pp|rr)$ and

\begin{equation}
    \sum_{p,r}\bigl|(pp|rr)-\alpha_2\bigr|
\end{equation}
is minimized by the median of those entries \cite{rocca2024reducing}. The same $\alpha_2$ also shifts $T'$ uniformly, by $-N \alpha_2\delta_{pq}$. With $\beta$ free, the two-body cost is the entrywise 1-norm of the shifted tensor:
\begin{equation}
\sum_{pqrs}\bigl|g^{(\mathrm{BI})}_{pqrs}(\alpha_2,\beta)\bigr|.
\end{equation}
Entries with $p\neq q$ and $r\neq s$ do not depend on $(\alpha_2,\beta)$. Every other entry is an affine function of those parameters, so the minimum is a linear program. This entrywise 1-norm is a surrogate for the two-body term $\frac{1}{4}\sum_t\lVert L^{(t)}\rVert_{SC}^{2}$. The Schatten norms of the factors are not an affine function of $(\alpha_2,\beta)$ and are not the objective of the program.

For the one-body term, let $f_k$ be the eigenvalues of
\begin{equation}
T'_{pq}
= h^{(\mathrm{BI})}_{pq}
- \frac12\sum_{r}(pr|rq)^{(\mathrm{BI})}
+ \sum_{r}(pq|rr)^{(\mathrm{BI})},
\end{equation}
built at $\alpha_1=0$ from the integrals returned by the linear program. Because $\alpha_1$ enters $T'$ only as $-\alpha_1 I$, the eigenvalues at a general $\alpha_1$ are $f_k-\alpha_1$. The one-body Schatten 1-norm $\sum_k|f_k-\alpha_1|$ is therefore minimized by $\alpha_1=\mathrm{median}\{f_k\}$ \cite{rocca2024reducing}.

Each absolute value is represented by a nonnegative slack variable, so the minimization is the linear program below. Only integrals with $p=q$ or $r=s$ depend on $(\alpha_2,\beta)$. On that set
\begin{align}
g^{(\mathrm{BI})}_{pqrr}
&= g_{pqrr}-\frac12\beta_{pq}-\delta_{pq}\bigl(\alpha_2+\frac12\beta_{rr}\bigr),\\
g^{(\mathrm{BI})}_{pprs}
&= g_{pprs}-\frac12\beta_{rs},
\qquad r\neq s.
\end{align}
Let $\mathcal{A}=\{(p,q,r,s):p=q\text{ or }r=s\}$ and introduce a variable $t_{pqrs}$ for each entry in $\mathcal{A}$. The program is
\begin{equation}
\begin{aligned}
\underset{\alpha_2,\,\beta,\,t}{\operatorname{minimize}}\quad
& \sum_{(p,q,r,s)\in\mathcal{A}} t_{pqrs} \\
\text{subject to}\quad
& -t_{pqrs}\le g^{(\mathrm{BI})}_{pqrs}(\alpha_2,\beta)\le t_{pqrs},
&& (p,q,r,s)\in\mathcal{A}, \\
& t_{pqrs}\ge 0, \\
& \beta=\beta^{\mathsf T}, \\
& \beta_{pq}=0 \text{ unless $(p,q)$ is an allowed pair.}
\end{aligned}
\end{equation}
The inequalities enforce $t_{pqrs}\ge\bigl|g^{(\mathrm{BI})}_{pqrs}(\alpha_2,\beta)\bigr|$. Minimizing $\sum t_{pqrs}$ places each slack on that bound, so the optimal value is the entrywise 1-norm of the shifted integrals over $\mathcal{A}$, and the parameters that attain it are $(\alpha_2,\beta)$. The variable $\alpha_2$ and the allowed entries of $\beta$ are free. In the full space every pair is allowed; in the contextual subspace the allowed pairs are the one-body operators that commute with the stabilizers. Each stored index order is a separate term, so $(pq|rr)$ and $(rr|pq)$ each have their own slack. Entries with $p\neq q$ and $r\neq s$ add a constant to $\sum_{pqrs}|g^{(\mathrm{BI})}_{pqrs}|$ and are omitted.

\section{Contextual Subspace circuit breakdown \label{sec:CS_YZ_numbers}}

In this section we break down the cost of one walk step for P450-X with explicit double factorization and for P450-Y and P450-Z with the contextual block encoding, with and without routing. The contextual columns use BLISS and the gradient gauge; the X column is XDF without BLISS (the XDF row of Table~\ref{tab:QPE_results} of the main text). Table~\ref{tab:toff_count} gives the Toffoli count of each part of the step and Table~\ref{tab:qubit_count} the number of logical qubits. All columns use the same precisions, $\aleph=10$ and $\beta=20$; Section~\ref{sec:CS_YZ_numbers_1315} repeats the breakdown at the precisions of the BLISS-THC estimate, $\aleph=13$ and $\beta=15$.

The reductions follow from the circuit construction of Section~\ref{sec:cs-cost}. In particular, the rotation layer dominates the standard step: \texttt{SIProgRot} and its inverse account for $31968$ of the $37112$ Toffolis. With the shorter chain of $n_{\mathrm{Givens}}$ rotations and the table of $M'$ rows, \texttt{GroupLocalGivens} and its inverse cost $16038$ (Y) and $12272$ (Z). Routing removes the idle (zero) angles. The rotations fall to $14010$ and $9476$, and after the window permutation ($240$ and $320$ Toffolis) the step is cheaper by $1788$ (Y) and $2476$ (Z). The inner preparation and its inverse also decrease, from $4210$ to $2758$ (Y) and $2404$ (Z), consistent with the smaller inner table.

Some parts of the contextual circuit cost more. These are the outer data load and its inverse ($573$ for Y, $575$ for Z), the centre controls (\texttt{SelectCentre} and \texttt{Toffoli}), and the $n_F$ stabilizer flags in the walk reflection. The outer preparation is also larger, mainly because there are more factors $R$. These additions are small compared with the savings in the rotation layer. Overall, one step costs about $55\%$ (Y) and $44\%$ (Z) of the standard step with group-local rotations, and about $50\%$ and $38\%$ with routing. 

The qubit count shows a similar trend, since it is dominated by the angle QROM output. That output falls from $4560$ to $2840$ and $2256$ (Y) and to $2288$ and $1480$ (Z). The contextual circuit needs a few extra registers (the pair bit, the copy control, the unary ancillas and the $n_F$ flags: $27$ for Y and $31$ for Z) and $130$ system qubits rather than $116$. The totals are $3177$ and $2593$ (Y) and $2630$ and $1822$ (Z), compared with $4846$.

These per-step savings combine with the smaller number of walk steps. The contextual block encodings have $\lambda=123.61$ (Y) and $125.49$ (Z), compared with $290.25$ for XDF with BLISS and a low-rank approximation, so they need fewer than half the walk steps ($194172$ and $197116$ against $455923$). BLISS changes the step of X only slightly ($37902$ against $37112$ Toffolis), so the per-step comparison above also holds against it. Together with the cheaper step, the total Toffoli count falls from $1.728\times10^{10}$ to $3.630\times10^{9}$ (Y) and $2.747\times10^{9}$ (Z) with routing, a reduction by factors of about $4.8$ and $6.3$. The norm and the cheaper step contribute comparably where each gives a factor of about two for Y, while for Z the cheaper step gives a factor of nearly three.

\begin{table*}[t]
\centering
\begin{tabular}{lrrrrr}
\toprule
 & XDF & \multicolumn{2}{r}{Y72 BLISS gradient} & \multicolumn{2}{r}{Z65 BLISS gradient} \\
scheme & standard & group-local CS-DF & routed CS-DF & group-local CS-DF & routed CS-DF \\
term &  &  &  &  &  \\
\midrule
phase estimation & 39 & 35 & 35 & 35 & 35 \\
system & 116 & 130 & 130 & 130 & 130 \\
$\ell/r$ register & 12 & 14 & 14 & 14 & 14 \\
$\ell/r$ QROM output & 31 & 33 & 33 & 33 & 33 \\
outer data & 29 & 30 & 30 & 30 & 30 \\
p register & 8 & 9 & 9 & 9 & 9 \\
inner QROM output & 18 & 19 & 19 & 19 & 19 \\
equal superposition & 11 & 11 & 11 & 11 & 11 \\
 angle QROM output & 4560 & 2840 & 2256 & 2288 & 1480 \\
 phase gradient & 20 & 20 & 20 & 20 & 20 \\
 spin control & 1 & 1 & 1 & 1 & 1 \\
 T state & 1 & 1 & 1 & 1 & 1 \\
pair bit & 0 & 1 & 1 & 1 & 1 \\
copy control & 0 & 1 & 1 & 1 & 1 \\
unary ancillas & 0 & 5 & 5 & 6 & 6 \\
stabilizer flags & 0 & 27 & 27 & 31 & 31 \\
total & 4846 & 3177 & 2593 & 2630 & 1822 \\
\bottomrule
\end{tabular}
\caption{Breakdown of the number of logical qubits for phase estimation obtained from one walk circuit. All columns use $\beta=20$, $\aleph=10$, $b_{r,1}=8$, $b_{r,2}=7$ and $\varepsilon=10^{-3}$~Ha.}
\label{tab:qubit_count}
\end{table*}

\begin{table*}[t]
\centering
\begin{adjustbox}{width=0.95\textwidth}
\begin{tabular}{lrrrrr}
\toprule
 & XDF & Y72 BLISS gradient, group-local & Y72 BLISS gradient, routed & Z65 BLISS gradient, group-local & Z65 BLISS gradient, routed \\
\midrule
OuterPrep & 256 & 473 & 473 & 478 & 478 \\
In${}_{\ell}$-data${}_{\ell}$ & 234 & 0 & 0 & 0 & 0 \\
In-Prep & 3290 & 2132 & 2132 & 1836 & 1836 \\
In-Prep${}^{\dagger}$ & 920 & 626 & 626 & 568 & 568 \\
CSwap & 232 & 260 & 260 & 260 & 260 \\
H & 0 & 0 & 0 & 0 & 0 \\
ApplyControlledZs & 2 & 0 & 0 & 0 & 0 \\
SIProgRot & 27076 & 0 & 0 & 0 & 0 \\
SIProgRot${}^{\dagger}$ & 4892 & 0 & 0 & 0 & 0 \\
ReflectionUsingPrepare & 6 & 8 & 8 & 8 & 8 \\
In${}_{\ell}$-data${}_{\ell}^{\dagger}$ & 51 & 0 & 0 & 0 & 0 \\
OuterPrep${}^{\dagger}$ & 100 & 152 & 152 & 155 & 155 \\
walk reflection (hand) & 29 & 60 & 60 & 64 & 64 \\
outer rotations (hand) & 24 & 24 & 24 & 24 & 24 \\
OuterData & 0 & 475 & 475 & 477 & 477 \\
SelectCentre & 0 & 136 & 136 & 168 & 168 \\
Toffoli & 0 & 2 & 2 & 2 & 2 \\
GroupLocalGivens & 0 & 13040 & 11588 & 9836 & 7832 \\
GroupLocalGivens${}^{\dagger}$ & 0 & 2998 & 2422 & 2436 & 1644 \\
OuterData${}^{\dagger}$ & 0 & 98 & 98 & 98 & 98 \\
WindowPermutation & 0 & 0 & 240 & 0 & 320 \\
total & 37112 & 20484 & 18696 & 16410 & 13934 \\
\bottomrule
\end{tabular}
\end{adjustbox}
\caption{Breakdown of the number of Toffoli gates per single walk step. \texttt{SIProgRot} is Qualtran's \texttt{ProgRotGateArray} with $N-1$ bonds: the angle QROM, the row address, and the phase-gradient rotations at $\beta-2$ Toffolis each. The contextual columns use \texttt{GroupLocalGivens} for those rotations. The row \texttt{Toffoli} is the two controls on the centre. \texttt{ReflectionUsingPrepare} is Qualtran's inner reflection $R_{\mathrm{in}}$ on the index register and one flag (and the pair bit), without the $\aleph$-bit uniform register; \texttt{walk reflection (hand)} is the outer reflection $R_0$, $n_L+n_\Xi+\aleph+3$ plus the pair bit and $n_F$. Both are below the analytic rows of Table~\ref{tab:cs-toffoli} by $12$ and $8$ Toffolis. \texttt{outer rotations (hand)} are the four arbitrary-angle rotations of Qualtran's outer equal superposition, costed as phase-gradient additions of $b_{r,1}$ bits, $4(b_{r,1}-2)$; see the end of Section~\ref{sec:cs-cost}. All columns use $\beta=20$, $\aleph=10$, $b_{r,1}=8$, $b_{r,2}=7$ and $\varepsilon=10^{-3}$~Ha.}
\label{tab:toff_count}
\end{table*}

\subsection{Precisions of the BLISS-THC estimate \label{sec:CS_YZ_numbers_1315}}

The second block of Table \ref{tab:QPE_results} of the main text uses the precisions of the BLISS-THC estimate of Ref. \cite{caesura2025faster}, $(\aleph,\beth)=(13,13)$. That work stores each Givens angle with its leading bit set to zero and defines $\beth_{\text{Lee}}=\beth+2$ \cite[Appendix B]{caesura2025faster}, so in the convention used here $\beta=15$. Tables \ref{tab:toff_count_1315} and \ref{tab:qubit_count_1315} repeat the breakdown of Tables~\ref{tab:toff_count} and \ref{tab:qubit_count} at $\aleph=13$, $\beta=15$, with $b_{r,1}=8$ and $b_{r,2}=7$ unchanged. The factorizations, and therefore $L$, $M'$ and $\lambda$, are the same as above. The Toffolis per step do not depend on $\varepsilon$; only the phase-estimation register does. As in the main text, $\varepsilon=1.6$~mHa is used here entirely for phase estimation, $n_{\mathrm{walk}}=\lceil\pi\lambda/2\varepsilon\rceil$, whereas in Ref. \cite{caesura2025faster} it is the total error budget, which also covers the THC approximation \cite[Eq. (B1)]{caesura2025faster}. The error of truncating the double factorization is controlled separately here, by the rank threshold on the CCSD energy.

Fewer bits per angle make the rotation layer cheaper, since each Givens rotation costs $\beta-2$ Toffolis. \texttt{SIProgRot} and its inverse fall from $31968$ to $26766$ Toffolis, \texttt{GroupLocalGivens} and its inverse from $16038$ to $13588$ (Y) and from $12272$ to $10312$ (Z), and the routed rotations from $14010$ to $12120$ (Y) and from $9476$ to $8286$ (Z). The three extra bits of $\aleph$ widen the alias-sampling registers, so the outer preparation, the inner preparation and the walk reflection each cost a little more: the inner preparation and its inverse go from $4210$ to $4408$ (X), $2758$ to $2956$ (Y) and $2404$ to $2506$ (Z). The window permutation, the selected centre and the outer data load are unchanged. The step falls from $37112$ to $32126$ Toffolis for XDF, and to $18262$ and $17034$ (Y) and $14582$ and $12876$ (Z) for the group-local and routed circuits. The rotation layer is a smaller share of the contextual steps, so the contextual steps fall by less ($7$-$11\%$) than the standard step ($13\%$): one contextual step is about $57\%$ (Y) and $45\%$ (Z) of the standard step with group-local rotations and about $53\%$ and $40\%$ with routing, against $55\%$, $44\%$, $50\%$ and $38\%$ at $\beta=20$. The walk count is unchanged at fixed $\varepsilon$, so with routing the total Toffoli count is still about $4.5$ (Y) and $5.9$ (Z) times lower than for XDF with BLISS and a low-rank approximation, at either $\varepsilon$.

The angle QROM output still dominates the qubit count. For the contextual circuits it narrows with $\beta$, from $2840$ and $2256$ to $2140$ and $1716$ (Y) and from $2288$ and $1480$ to $1728$ and $1140$ (Z), with the same blocking $k_r=4$. For XDF the row narrows from $(N-1)\beta=1140$ to $855$ bits, and the Toffoli-optimal QROAM blocking doubles from $k_r=4$ to $k_r=8$; the output register $k_rW$ therefore grows from $4560$ to $6840$ qubits. With $\varepsilon=1.6\times10^{-3}$~Ha the totals are $2482$ and $2058$ (Y) and $2075$ and $1487$ (Z), against $7131$ for XDF; at $\varepsilon=10^{-3}$~Ha the phase-estimation register has two more qubits and each total is two higher.

\begin{table*}[t]
\centering
\begin{tabular}{lrrrrr}
\toprule
 & XDF & \multicolumn{2}{r}{Y72 BLISS gradient} & \multicolumn{2}{r}{Z65 BLISS gradient} \\
scheme & standard & group-local CS-DF & routed CS-DF & group-local CS-DF & routed CS-DF \\
term &  &  &  &  &  \\
\midrule
phase estimation & 37 & 33 & 33 & 33 & 33 \\
system & 116 & 130 & 130 & 130 & 130 \\
$\ell/r$ register & 12 & 14 & 14 & 14 & 14 \\
$\ell/r$ QROM output & 37 & 39 & 39 & 39 & 39 \\
outer data & 29 & 30 & 30 & 30 & 30 \\
p register & 8 & 9 & 9 & 9 & 9 \\
inner QROM output & 21 & 22 & 22 & 22 & 22 \\
equal superposition & 14 & 14 & 14 & 14 & 14 \\
 angle QROM output & 6840 & 2140 & 1716 & 1728 & 1140 \\
 phase gradient & 15 & 15 & 15 & 15 & 15 \\
 spin control & 1 & 1 & 1 & 1 & 1 \\
 T state & 1 & 1 & 1 & 1 & 1 \\
pair bit & 0 & 1 & 1 & 1 & 1 \\
copy control & 0 & 1 & 1 & 1 & 1 \\
unary ancillas & 0 & 5 & 5 & 6 & 6 \\
stabilizer flags & 0 & 27 & 27 & 31 & 31 \\
total & 7131 & 2482 & 2058 & 2075 & 1487 \\
\bottomrule
\end{tabular}
\caption{As Table~\ref{tab:qubit_count}, at $\beta=15$, $\aleph=13$, $b_{r,1}=8$, $b_{r,2}=7$ and $\varepsilon=1.6\times10^{-3}$~Ha. At $\varepsilon=10^{-3}$~Ha the phase-estimation register is $39$ (X) and $35$ (Y, Z) qubits and each total is two higher.}
\label{tab:qubit_count_1315}
\end{table*}

\begin{table*}[t]
\centering
\begin{adjustbox}{width=0.95\textwidth}
\begin{tabular}{lrrrrr}
\toprule
 & XDF & Y72 BLISS gradient, group-local & Y72 BLISS gradient, routed & Z65 BLISS gradient, group-local & Z65 BLISS gradient, routed \\
\midrule
OuterPrep & 268 & 497 & 497 & 502 & 502 \\
In${}_{\ell}$-data${}_{\ell}$ & 234 & 0 & 0 & 0 & 0 \\
In-Prep & 3482 & 2324 & 2324 & 1932 & 1932 \\
In-Prep${}^{\dagger}$ & 926 & 632 & 632 & 574 & 574 \\
CSwap & 232 & 260 & 260 & 260 & 260 \\
H & 0 & 0 & 0 & 0 & 0 \\
ApplyControlledZs & 2 & 0 & 0 & 0 & 0 \\
SIProgRot & 23014 & 0 & 0 & 0 & 0 \\
SIProgRot${}^{\dagger}$ & 3752 & 0 & 0 & 0 & 0 \\
ReflectionUsingPrepare & 6 & 8 & 8 & 8 & 8 \\
In${}_{\ell}$-data${}_{\ell}^{\dagger}$ & 51 & 0 & 0 & 0 & 0 \\
OuterPrep${}^{\dagger}$ & 103 & 155 & 155 & 158 & 158 \\
walk reflection (hand) & 32 & 63 & 63 & 67 & 67 \\
outer rotations (hand) & 24 & 24 & 24 & 24 & 24 \\
OuterData & 0 & 475 & 475 & 477 & 477 \\
SelectCentre & 0 & 136 & 136 & 168 & 168 \\
Toffoli & 0 & 2 & 2 & 2 & 2 \\
GroupLocalGivens & 0 & 11290 & 10238 & 8436 & 6982 \\
GroupLocalGivens${}^{\dagger}$ & 0 & 2298 & 1882 & 1876 & 1304 \\
OuterData${}^{\dagger}$ & 0 & 98 & 98 & 98 & 98 \\
WindowPermutation & 0 & 0 & 240 & 0 & 320 \\
total & 32126 & 18262 & 17034 & 14582 & 12876 \\
\bottomrule
\end{tabular}
\end{adjustbox}
\caption{As Table~\ref{tab:toff_count}, at $\beta=15$, $\aleph=13$, $b_{r,1}=8$ and $b_{r,2}=7$. The Toffolis per step do not depend on $\varepsilon$, so the table holds at both $\varepsilon=10^{-3}$~Ha and $\varepsilon=1.6\times10^{-3}$~Ha.}
\label{tab:toff_count_1315}
\end{table*}

\end{document}